\pdfoutput=1
\documentclass[%
reprint,
superscriptaddress,
amsmath,
amssymb,
aps,
rmp,
floatfix,
]{revtex4-2}

\usepackage{graphicx}%
\usepackage{dcolumn}%
\usepackage{bm}%
\usepackage{hyperref}%
\usepackage[mathlines]{lineno}%
\usepackage{pifont} %

\usepackage{stmaryrd} %
\usepackage{xcolor, soul}%
\usepackage{placeins} %
\usepackage{subcaption} %
\usepackage{enumerate} %
\usepackage{yhmath} %

\begin{document}

\title{Field theory and intrinsic metric of the implied volatility surface}

\author{Victor Le Coz}
\email{victor.lecoz@cfm.com}
\affiliation{Capital Fund Management, 23 Rue de l'Universit\'e, 75007 Paris, France}

\author{Pavel Ioselevich}
\email{pavel.ioselevich@cfm.com}
\affiliation{Capital Fund Management, 23 Rue de l'Universit\'e, 75007 Paris, France}

\author{Jean-Philippe Bouchaud}
\email{jean-philippe.bouchaud@cfm.com}
\affiliation{Capital Fund Management, 23 Rue de l'Universit\'e, 75007 Paris, France}
\affiliation{Acad\'emie des Sciences, Quai de Conti, 75006 Paris, France}

\date{\today}

\begin{abstract}
The options written on one underlying move together. The structure of these comovements is a
rank-four object, the correlation tensor of the implied-volatility surface, with a maturity and a
strike on each of its two legs. Factor models reduce it to a few risk factors, and so leave
combinations of options that carry no risk. We model instead the daily moves of the surface as a
Gaussian field driven by white noise, whose stiffness penalizes its deformations along maturity
and along strike. No combination of options is riskless in the model, and the whole tensor
follows from a local operator with five parameters: two stiffnesses, a time-distortion scale, a
deformation of the strike coordinate and the angle between the maturity and strike axes. The field lives on a grid in maturity and
volatility-normalized log-moneyness, its increments are those of the listed contracts, and, unlike a forward curve, whose short end is the spot rate,
it carries no boundary condition at the short end. Calibrated on fourteen liquid underlyings over
2012--2026, it reproduces, natural gas aside, the $11\,628$ distinct pairwise correlations of the
$153$-node surface with a typical error of $1.3\%$, close to the sampling noise of the data:
$1.0\%$ on the six equity indices and ETFs,
$1.6\%$ on the currency pairs and $1.5\%$ on the other commodities. The seasonality of the natural gas curve raises its error to $3.6\%$, and the mean
over the fourteen to $1.5\%$. Without further adjustment, the same five numbers reproduce the three stylized facts
of the surface: principal modes resembling those of an elastic membrane, eigenvalues decaying as a
power law of their rank, and a curvature of the diagonal ridge that is a power law of maturity and
of strike. Natural gas aside, the parameters are stable in time, to $17$--$25\%$ across three-year
windows, and nearly universal: the number of correlation lengths that the surface spans varies across
underlyings by a factor of $1.8$ along maturity and $1.5$ along strike.
\end{abstract}

\keywords{option surface, implied volatility, volatility dynamics, random field theory,
elastic membrane, correlation matrix, stylized facts, portfolio risk}

\maketitle

\section{Introduction}

A European call option gives its holder the right, but not the obligation, to buy an underlying
asset $S(t)$ at a maturity $T$ for a strike price $K$. Across maturities and strikes, these
contracts form a surface that deforms over time, an elastic sheet, much as the futures prices
$F(t,T)$ on one underlying form an elastic string. We ask how this sheet deforms: not what an
option is worth, but how the whole surface moves, and how much of its motion is shared between
neighbouring maturities and neighbouring strikes.

The question matters in practice, options and futures being the building blocks of most
risk-management and hedging strategies, and it is theoretically appealing. The dynamics of a
single asset, a point-like object, have been studied extensively
\citep[see, e.g.,][]{Bachelier-1900,Osborne-1959,BlackScholes-1973,Heston-1993,BacryEtAl-2001,GatheralEtAl-2018,Zumbach-2010,DandapaniEtAl-2021,WuEtAl-2022,morelEtAl-2023};
those of higher-dimensional objects, such as the yield curve (a collection of futures on the
short rate) or the option surface, are substantially harder. Most approaches reduce the dimension
to a finite number of risk factors while excluding arbitrage, through parameterizations of the
yield curve \citep{AiharaBagchi-2005,CarmonaTehranchi-2006,EkelandTaflin-2005,Filipovic-2001}
or of the option surface
\citep{Hull-2018,Gatheral-2004,Gatheral-2008,GatheralJacquier-2014,CarrMadan-2005},
including recent generative models of its dynamics
\citep{ContVuletic-2023,VuleticCont-2024,WieseEtAl-2026}.
A finite number of factors, however, implies risk-free portfolio directions: such models suit
pricing and quoting but are often insufficient for portfolio risk, which depends on the
covariances of daily price variations across many assets.

Random field theories go beyond a finite number of driving Brownian motions
\citep{Kennedy-1994,Kennedy-1997,BouchaudEtAl-1999,Goldstein-2000,Santa-ClaraSornette-2001,Baaquie-2001,Baaquie-2002,Baaquie-2004,BaaquieBouchaud-2004,Cont-2005a,LeCozEtAl-2024,LeCozBouchaud-2024a},
and have been applied to the pricing of interest-rate derivatives
\citep{Bueno-GuerreroEtAl-2015,Bueno-GuerreroEtAl-2016,Bueno-GuerreroEtAl-2020,Bueno-GuerreroEtAl-2022,Baaquie-2007,Baaquie-2009,Baaquie-2010,Baaquie-2018,BaaquieTang-2012,BaaquieLiang-2007,WuXu-2014}.
To our knowledge, none has been designed for the comovements of the implied-volatility surface,
beyond simple principal-component analyses
\citep[see, e.g.,][]{ContDaFonseca-2002,FenglerEtAl-2003,Gatheral-2008}.

This paper proposes such a theory and tests it. The object modelled is the covariance of the daily
variations of the Black--Scholes implied volatilities of the listed options,
read on a grid in time-to-maturity and in a volatility-normalized log-moneyness. The field obeys a Langevin equation whose stationary state
penalizes the deformations of the surface along both axes, each measured in a deformed
coordinate. Its five parameters are fitted per underlying to the whole correlation matrix at
once, with no factor decomposition.

Three modelling choices shape what follows. First, we model implied volatilities rather than
prices. Options are quoted, traded and hedged in implied volatility, so it is the variable in
which market participants read the surface; it is also free of the deterministic dependence of a
price on its maturity and strike, which would dominate any correlation matrix of prices. Second, the
increment follows the contracts: it is the change of the implied volatility of each listed option,
read at the nodes of a fixed grid so that the field lives on
a fixed domain. The change at a fixed node would add the move of the forward read through the skew,
a factor common to the whole surface that makes most of the equity increments
(Sec.~\ref{sec:snapshot_vs_flow}). Third, and this is the main departure from the
elastic-string literature on interest rates \citep{BaaquieBouchaud-2004,LeCozEtAl-2024}, we
impose \emph{no} boundary condition at the short end. The short end of a forward curve
\emph{is} the spot rate, set by the central bank, so the shortest maturities move together and a
Neumann condition there is natural. An implied-volatility surface has no such anchor: its loading
profile is a free function.

The model is calibrated on fourteen liquid underlyings --- six equity-index instruments, three
currency pairs and five commodities --- over 2012--2026 and over five disjoint three-year
windows, $84$ fits in all. On the full sample the typical error on the correlations is $1.5\%$
($1.3\%$ without natural gas). Natural gas aside, the parameters
are stable in time: the width of the observed domain, counted in correlation lengths, has a
median temporal dispersion across three-year windows of $17\%$ along maturity and $25\%$ along
strike. Across underlyings they are nearly universal: that width varies by a factor of $1.8$
along maturity and $1.5$ along strike. The asset class accounts for $70\%$ of the variance of the
strike stiffness and for half of that of the width along maturity.

Section~\ref{sec:stylized} presents the three empirical facts the model must account for.
Section~\ref{sec:field_theory} sets up the field theory in the continuum, with the changes of
variable that make it usable; Sec.~\ref{sec:discretization} discretizes it on a lattice in the
latent coordinates $(z,y)$, the form in which it is fitted; Sec.~\ref{sec:iv} connects the field
to the observed implied volatilities, on a grid fixed in $(\theta,x)$.
Section~\ref{sec:data} describes the data, the scope criterion that selects the fourteen
underlyings and the estimation; Sec.~\ref{sec:results} presents the fits and the stability of
the parameters across underlyings and over time. The appendices collect the analytics, the
notation and the numerical study of the discretization.

\subsection{Definitions and notations}
\label{sec:notations}

Table~\ref{tab:notations} in Appendix~\ref{app:notations} lists the notations.

\subsubsection{The implied-volatility surface}

Let $S(t)$ be the spot price of the underlying at time $t$ and, for $t<T$ and $K>0$, let
$p(t,T,K)$ be the time-$t$ price of the European call of maturity $T$ and strike $K$, which pays
$(S(T)-K)^+$ at $T$. We parameterize the surface by the time-to-maturity (or \emph{tenor})
\begin{align}
\theta=T-t,
\end{align}
and the \emph{moneyness ratio}
\begin{align}
k=\frac{K}{F(t,T)},
\end{align}
where $F(t,T)$ is the time-$t$ price of the future delivering $S(T)$ at $T$; $(\theta,k)\mapsto
p(t,\theta,k)$ is the option-price surface at time $t$.

We do not model that surface but the \emph{Black--Scholes--Merton implied volatility}
$\sigma(t,\theta,k)$, the unique volatility that reproduces the quoted price,
\begin{align}
p(t,\theta,k)
=
p^{\rm BSM}\bigl(\theta,k;\sigma(t,\theta,k)\bigr),
\label{eq:iv_def}
\end{align}
with $p^{\rm BSM}$ the Black--Scholes--Merton call price at tenor $\theta$ and
forward moneyness $k$, strictly increasing in its volatility argument. As for the yield curve
\citep{LeCozBouchaud-2024a}, $\theta$ plays the role of a \emph{space} variable, distinct from
calendar time $t$; the moneyness is the second one.

Most of the paper uses, in place of $k$, the \emph{volatility-normalized log-moneyness}
\begin{align}
x(t,\theta,k)=\frac{\ln k}{\Sigma_{\rm var}(t,\theta)},
\label{eq:x_def}
\end{align}
where $\Sigma_{\rm var}(t,\theta):=\sigma_{\rm var}(t,\theta)\sqrt{\theta/12}$ and
$\sigma_{\rm var}(t,\theta)$ is the variance-swap level of the expiry on date $t$, an
annualized volatility that carries the term structure, and $\theta$ is in months. That level is
model-free \citep{DemeterfiEtAl-1999},
$\sigma_{\rm var}^2\,T=2e^{rT}\int P_{\rm OTM}(K)\,K^{-2}\,{\rm d}K$, with $T=\theta/12$ in
years, $r$ the interest rate and $P_{\rm OTM}(K)$ the mid price of the out-of-the-money put or
call of strike $K$: a trapezoidal integral over the quotes of absolute delta at least $0.01$ and
spread no larger than the mid, replaced by the at-the-money volatility where fewer than two
quotes qualify.
$\Sigma_{\rm var}(t,\theta)$ is thus the implied move of the underlying over the life of the
option, a total and not an annualized volatility, read every day (Sec.~\ref{sec:stylized}
measures it, Sec.~\ref{sec:logmoneyness} motivates the coordinate). This relation is a
definition, not the assumption of a flat $\sigma_{\rm var}$: it holds whatever the term
structure. The argument $t$ is dropped where it plays no role.

With a slight abuse of notation, we write $\sigma(t,\theta,x)$ for the implied volatility read at
normalized log-moneyness $x$. Its variation over the time scale $\Delta t$ is taken along the
contracts. With $(\theta^c_t,x^c_t)$ the position on date $t$ of a listed contract $c$ and
$(\theta^c_{t-\Delta t},x^c_{t-\Delta t})$ its position on the previous date,
\begin{align}
\Delta\sigma^c(t):=\sigma(t,\theta^c_t,x^c_t)-\sigma(t-\Delta t,\theta^c_{t-\Delta t},x^c_{t-\Delta t}),
\label{eq:surface_increment}
\end{align}
the change of the contract's implied volatility, and not the change
$\sigma(t,\theta,x)-\sigma(t-\Delta t,\theta,x)$ of the surface at a fixed point
(Sec.~\ref{sec:snapshot_vs_flow}), is the quantity whose covariance across the nodes of the
surface the field theory describes. Over the day the contract also loses a day of maturity,
$\theta^c_{t-\Delta t}=\theta^c_t+\Delta t$, and its change includes its roll-down along the term structure, its ageing; we neglect
it, as it carries a median $0.13\%$ of the variance of the increment
(Sec.~\ref{sec:snapshot_vs_flow}, Appendix~\ref{app:spot_vs_option_flow_snapshot}).

\subsubsection{Listed options and discrete grid}

Option prices are observed on a discrete set of maturities and strikes. We consider a set of
fixed tenors $\theta_i$ and, at each $\theta_i$, a set of fixed levels $x_j$ of the normalized
log-moneyness: $\theta=1,\dots,9$ months of $21$ business days and $x=-0.8,\dots,+0.8$ in steps
of $0.1$, $153$ nodes in all (Sec.~\ref{sec:obs_lattice}). The rectangle they span,
$1\le\theta\le9$ and $|x|\le0.8$, is the \emph{observed domain}. A process $f(t)$ on this grid is a matrix
$(f_{\theta_i,x_j}(t))$, or, once the pairs $(\theta_i,x_j)$ are ordered, a vector in
$\mathbb{R}^{n}$, with $n$ the number of nodes.

We use \emph{closing} quotes over an interval $[t-\Delta t,t]$ of $\Delta t=1$ day, and denote by
$\sigma_{\theta_i,x_j}(t)$ the implied volatility of the closing call price at node
$(\theta_i,x_j)$ and by
\begin{align}
\sigma(t)=\bigl(\sigma_{\theta_i,x_j}(t)\bigr)
\end{align}
the matrix of implied volatilities on the grid. Section~\ref{sec:gridding} describes how the
listed contracts are assigned to its nodes.

\section{Stylized facts}
\label{sec:stylized}

We form the empirical correlation matrix of the daily changes of implied volatility at the
$153$ nodes of the grid (Sec.~\ref{sec:data}) over 2012--2026. The quotes carry a level noise
that reverts from one day to the next, and we remove it at the level of the matrix: the
correlation matrix is that of $C_0+C_1+C_1^{\top}$, with $C_0$ the covariance of the daily
changes and $C_1$ their lag-one covariance (Sec.~\ref{sec:estimation},
Appendix~\ref{app:sampling_interval}). It is the matrix the model is fitted to. The figures of
this section are for the S\&P~500 index, the reference underlying of the paper;
Sec.~\ref{sec:results} shows the thirteen others.

\begin{figure*}[t]
\centering
\includegraphics[width=\linewidth]{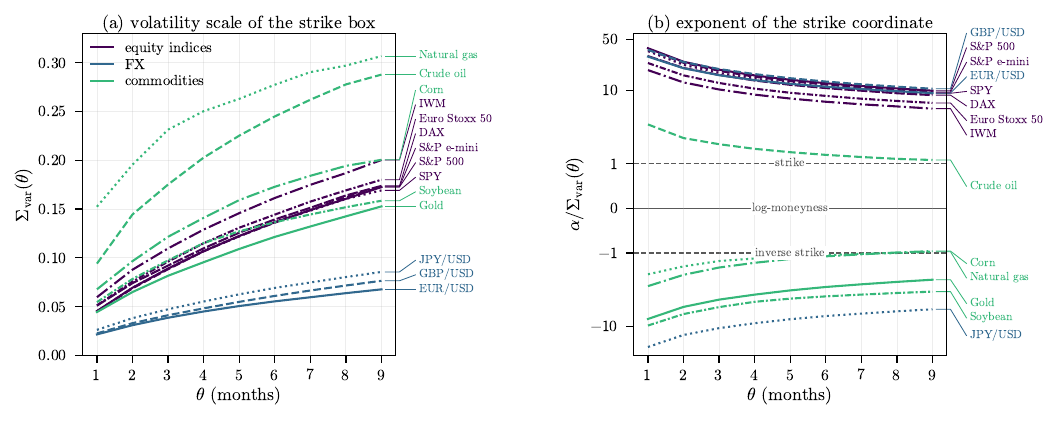}
\caption{Volatility scale of the strike coordinate and the exponent it sets. (a) The scale
$\Sigma_{\rm var}(\theta)$ in $x=\ln(K/F)/\Sigma_{\rm var}(\theta)$ for the fourteen
underlyings of Sec.~\ref{sec:scope}: median over about $180$ dates of 2012--2026, one per month, of a
scale read every day, which moves with the level of volatility
(Appendix~\ref{app:vol_scale_time}). $\Sigma_{\rm var}(\theta)=\sigma_{\rm var}(\theta)
\sqrt{\theta/12}$ is the implied move over the option's whole life, $\sigma_{\rm var}$ the
annualized variance-swap level of the expiry and $\theta$ in months, hence a few per cent at
one month. (b) The exponent $\alpha/\Sigma_{\rm var}(\theta)$ of the strike coordinate of
Eq.~\eqref{eq:y_strike_moneyness}, $y+1/\alpha\propto(K/F)^{\alpha/\Sigma_{\rm var}(\theta)}$, with $\alpha$ from
the fits of Sec.~\ref{sec:results}. The reference lines are the coordinates the family
interpolates between: $0$ the log-moneyness, $+1$ the strike, $-1$ its inverse.}
\label{fig:vol_scale}
\end{figure*}

All the facts below are stated in the coordinate $x$ of Eq.~\eqref{eq:x_def}, whose scale we
measure first [Fig.~\ref{fig:vol_scale}(a)]. Its term structure is close to $\sqrt\theta$, that
of a flat $\sigma_{\rm var}$: a fit of $\Sigma_{\rm var}\propto\theta^{\,\zeta}$ to the median
curve of each underlying gives a median $\zeta=0.554$, natural gas being the outlier at $0.316$.
At fixed maturity the cross-section spans a factor of four, from $\Sigma_{\rm var}=0.068$ at nine
months on EUR/USD to $0.307$ on natural gas (medians over dates). On the reference underlying, at
nine months, $|x|=0.8$ lies at $-13\%$ to $+15\%$ of the forward; the observed domain narrows to
$-11\%$ to $+12\%$ in a low-volatility regime, at the $10\%$ quantile of the dates, and widens to
$-17\%$ to $+20\%$ in a high-volatility one, at the $90\%$ quantile.

With the scale in hand, three facts organize what follows.

\begin{figure*}[t]
\centering
\includegraphics[width=\linewidth]{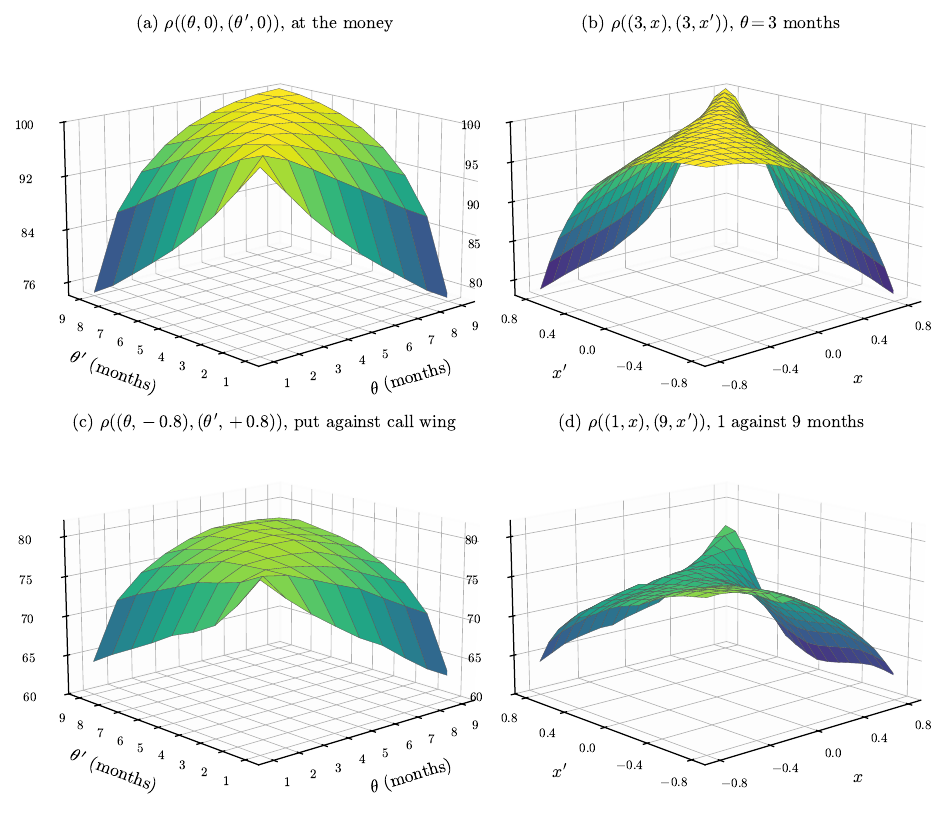}
\caption{Empirical correlation matrix of daily implied-volatility changes, corrected for the
one-day level noise (Sec.~\ref{sec:estimation}), S\&P~500 index, 2012--2026, shown as four blocks: (a) the maturity block at the money,
$\rho\bigl((\theta,0),(\theta',0)\bigr)$; (b) the moneyness block at $\theta=3$ months,
$\rho\bigl((3,x),(3,x')\bigr)$; (c) the maturity block between the two wings,
$\rho\bigl((\theta,-0.8),(\theta',+0.8)\bigr)$; (d) the moneyness block between the shortest and
the longest maturity, $\rho\bigl((1,x),(9,x')\bigr)$. In (c) and (d) the two legs share neither
maturity nor strike, and the block is not symmetric about its diagonal. Correlations in per cent;
the vertical scales of (a) and (b) differ, (c) and (d) share one.}
\label{fig:stylized_3d}
\end{figure*}

\begin{figure*}[t]
\centering
\includegraphics[width=\linewidth]{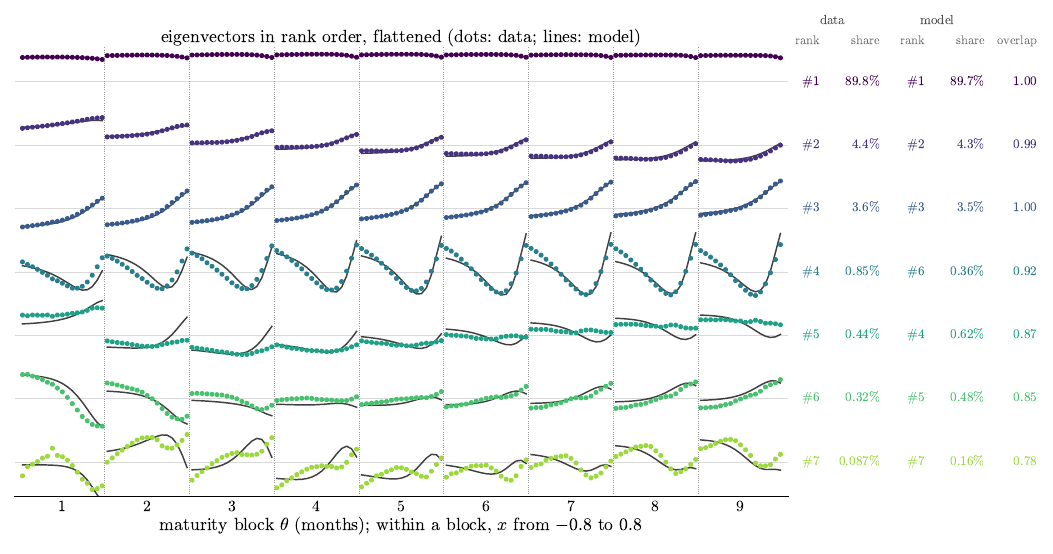}
\caption{Principal modes of the correlation matrix, S\&P~500 index, 2012--2026. The first seven
eigenvectors of the $153\times153$ matrix in rank order, each drawn as its $153$ components, in
nine blocks of seventeen strikes, one per maturity; each is scaled to its largest component and
offset vertically, the thin horizontal line marking its zero. Dots: data; lines: the eigenvector
of the fitted reference model matched to it one to one by overlap, which need not have the same
rank. On the
right, the rank and the share of the trace of the data eigenvector, then those of the matched
model eigenvector --- both traces are $153$, so that the shares compare the eigenvalues --- and
the overlap of the two.}
\label{fig:modes_spectrum}
\end{figure*}

\subsection{The surface moves like an elastic membrane}

First, the surface moves as one piece, and its principal modes resemble the vibration modes of
an elastic membrane. Figure~\ref{fig:stylized_3d} shows the two central blocks of the matrix,
(a) and (b), and two blocks whose legs share neither maturity nor strike, (c) and (d).
Off the diagonal the correlation never falls below $74\%$ in the maturity block (extreme pair:
one month against nine months) nor below $78\%$ in the moneyness block (extreme pair: $x=-0.8$
against $x=+0.8$). Neither block splits into weakly coupled regions: there is a single smooth
ridge along the diagonal. The amplitude of the decorrelation depends on the underlying
--- the same extreme maturity pair is correlated at only $48\%$ for natural gas --- so what the
cross-section shares is the shape of the ridge, not its height.

The eigenvectors of the whole matrix make this precise (Fig.~\ref{fig:modes_spectrum}). The
first, nearly uniform over the $153$ nodes, is a level and carries $89.8\%$ of the trace. The
next two, at $4.4\%$ and $3.6\%$, are two combinations of a tilt in maturity and a tilt in strike, each tilt
with one sign change. Then come three modes between $0.32\%$ and $0.85\%$ with two sign changes, along
strike, along maturity, or one along each, and a seventh of higher order at $0.09\%$. This is the
structure behind the elastic-string description of the forward curve, whose eigenvectors
resemble the vibration modes of a string and are indexed by their number of zeroes
\citep{BouchaudEtAl-1999}. On the surface the modes interleave the two axes, and a label by axis
is not always meaningful: the sixth mode changes sign along both axes at once. Nor are the sign
changes where a standing wave in $\theta$ or in $x$ would put them: the maturity tilt crosses zero
at $\theta\simeq4.3$ in the data and $4.2$ in the model rather than at the centre of the observed domain,
$\theta=5$, the two zeros of the maturity curvature sit at $1.7$ and $6.3$ rather than at $3$ and
$7$, and the strike tilt crosses zero at $x\simeq0.2$ rather than at the money. All are shifted
towards the short end or towards the calls, in the direction of a wave in the psychological time
$z$ of Sec.~\ref{sec:logtime} and in the coordinate $y$ of Eq.~\eqref{eq:y_strike}. The reference model of
Sec.~\ref{sec:field_theory}, diagonalized like the data, reproduces the first three modes with
overlaps above $0.98$ and the next three above $0.85$,
although none of its five parameters is adjusted to the modes. Its ranks are those of the data on
the first three modes. The next three come in another order: the fourth of the data, a curvature
in strike, carries $0.85\%$ of the trace against $0.36\%$ for the sixth of the model, its match.
The seventh is the seventh of the model, with an overlap of $0.78$, although its eigenvalue lies
within a quarter of the next two, among which the order of the modes is no longer determined.

\subsection{A power-law spectrum, once the level noise is removed}
\label{sec:spectrum}

\begin{figure*}[t]
\centering
\includegraphics[width=\linewidth]{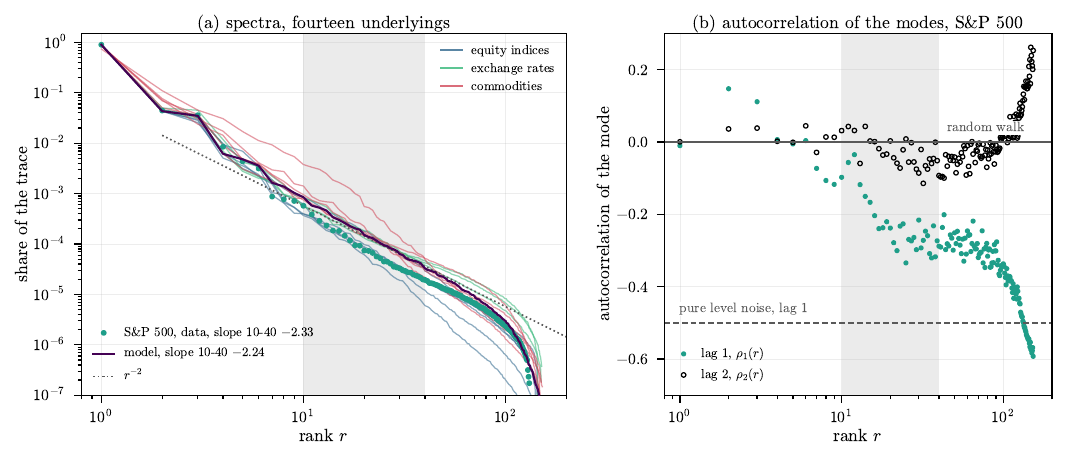}
\caption{Eigenvalue spectra of the daily correlation matrices corrected for the one-day level
noise, those to which the model is fitted, 2012--2026, and autocorrelation of their modes. (a) Eigenvalues as a share of the trace
against rank, on logarithmic axes: one thin line per underlying, coloured by asset class; for the
S\&P~500 index, the data (dots) and the fitted reference model (line), with their local slopes on
ranks $10$ to $40$. The corrected matrix is not positive semi-definite, and its negative
eigenvalues, at the end of the spectrum, are not drawn. The guide $r^{-2}$, anchored on the
S\&P~500 data at rank ten, is the model's slope without the boundary of the observed domain
(Sec.~\ref{sec:weyl}). The shaded band marks ranks $10$ to $40$. (b) Lag-one and lag-two
autocorrelations, $\rho_1(r)$ (dots) and $\rho_2(r)$ (circles), of the daily projection of the
winsorized increments~\eqref{eq:rs_increment}, standardized node by node, on the $r$-th eigenvector of the
corrected matrix, S\&P~500 index.}
\label{fig:spectrum_noise}
\end{figure*}

Second, the eigenvalues decay as a power law of their rank [Fig.~\ref{fig:spectrum_noise}(a)].
Beyond the first ten ranks, which fall faster in the data and in the model alike, the data of the
reference underlying follow $r^{-2.33}$ on ranks $10$ to $40$; past rank $40$ they no longer
measure the field (below), and past rank $80$ little of them is left once the noise is removed,
$20$ of the $153$ corrected eigenvalues being negative, while the model, which has no noise, falls
faster as its modes reach the lattice step. The fourteen underlyings share the
power law but not a single exponent: the local slope on ranks $10$ to $40$ is $-2.4$ on average,
with a standard deviation of $0.4$ across underlyings, and ranges from $-1.8$ to $-3.4$, the
latter on natural gas. On the forward curve, the eigenvalues fall between $r^{-2}$ and $r^{-4}$ in their rank $r$
\citep{BouchaudEtAl-1999}; \citet{BaaquieBouchaud-2004} read this as $(a+br^2)^{-1}$, the mark
of a line tension, crossing over to $r^{-4}$, which they attribute to a fourth-derivative term in the action. In the present model that term
comes from the dynamics (Sec.~\ref{sec:dynamics}) and accounts for the same decay
(Sec.~\ref{sec:weyl}).

Figure~\ref{fig:spectrum_noise}(a) is drawn on the matrix corrected for the level noise, and the correction matters for the tail. A level noise $\bm{e}$
that reverts within a day adds to every mode a variance that does not accumulate with the
horizon, and gives the daily increments of each mode a negative lag-one autocorrelation $\rho_1$, between $0$ for a pure random walk and
$-1/2$ for a pure level noise (Appendix~\ref{app:sampling_interval}). That noise weighs more as
the rank grows [Fig.~\ref{fig:spectrum_noise}(b)]: the draw $\bm e(t-\Delta t)$ enters the
increments of two consecutive days with opposite signs, so that a noise of variance $n$ on a mode
adds $2n$ to its daily variance and $-n$ to its lag-one autocovariance, while the walk adds to the
variance only. A noise that carries a share $f$ of the daily variance of a mode thus gives
$\rho_1=-f/2$ (Appendix~\ref{app:sampling_interval}), and the correction keeps the share $1-f$ of
that variance. The noise carries $1\%$ of that variance on the first nine
modes, about half on ranks $10$ to $40$, $57\%$ on $40$ to $80$ and $86\%$ beyond. It is not the
noise that grows with the rank but the field that falls faster: from ranks $10$--$20$ to ranks
$40$--$80$ the variance the noise adds to a mode falls sixfold, that of the field twentyfold. Past
rank $40$ the corrected eigenvalue is the small remainder of a large subtraction, and the data
flatten, $r^{-1.96}$ on ranks $40$ to $80$ against $r^{-2.43}$ for the model: the spectrum
measures the field up to rank $40$. Left in the matrix, the noise flattens the spectrum: without the correction the slope
on ranks $10$ to $40$ is $-1.75$ on the reference underlying and $-2.32$ on average over the
fourteen. The correction removes only the part of the noise that reverts within a day. For such
a noise the lag-two autocorrelation is zero, since the increment $\bm{e}(t)-\bm{e}(t-\Delta t)$
shares a draw only with those of the adjacent days; in the data it is $-0.03$ on ranks $10$
to $40$.

On ranks $10$ to $40$ the corrected spectrum of the reference underlying follows the model,
$-2.33$ against $-2.24$, within the bootstrap standard deviation of the data's slope, $0.23$; the
model's slope is set by the shape of the observed domain in correlation lengths and not by the
data (Sec.~\ref{sec:weyl}). The data lie below the model at rank ten and carry $0.30\%$ of the
trace beyond it against $0.54\%$ for the model. Across the fourteen the data are steeper on
average, $-2.42$ against $-2.28$, and the model does not follow their scatter: across underlyings
the standard deviation of its slope is $0.06$, that of the data $0.40$.
The spectra are those of the matrices the model is fitted to, after the per-node winsorization of
Sec.~\ref{sec:estimation}. Without it the local slope on ranks $10$ to $40$ is steeper, by $0.21$
at the median over the fourteen underlyings and by $0.32$ on the reference one. The clipped
points fall on a few large days, $93\%$ of them on the $6.5\%$ of days where at least a fifth of
the nodes are clipped, and the large moves are collective: on those days the first mode carries
$93\%$ of the trace against $88\%$ on the others, and the small eigenvalues fall faster. Weighed in
the matrix as the square of their amplitude, they steepen its tail; the winsorization lowers their
weight on the small modes and leaves the first one unchanged.

\subsection{The ridge sharpens as a power law, asymmetrically in strike}

\begin{figure*}[t]
\centering
\includegraphics[width=\linewidth]{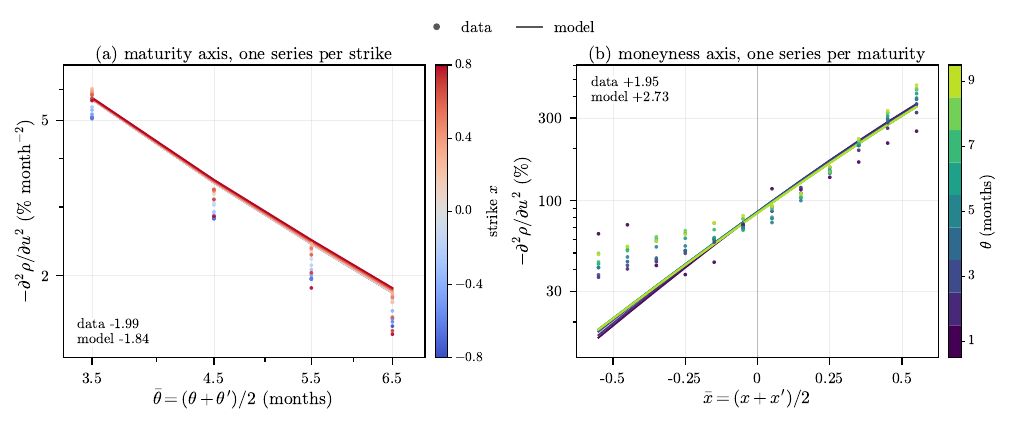}
\caption{Sharpness of the correlation ridge, S\&P~500 index, 2012--2026: curvature at the centre
of each anti-diagonal of the blocks of Fig.~\ref{fig:stylized_3d}(a) and (b), labelled by its
centre, the mean of its two coordinates. (a) Maturity axis, against
$\bar\theta=(\theta+\theta')/2$ on logarithmic axes, one series per strike from $x=-0.8$ to $+0.8$;
(b) moneyness axis, against the signed $\bar x=(x+x')/2$ on a linear abscissa and a logarithmic
ordinate, one series per maturity from
$\theta=1$ to $9$ months. The ordinate is the curvature \emph{along} the anti-diagonal,
$-\partial^2\rho/\partial u^2$ at $u=0$, with $u$ half the separation of the two legs,
$u=(\theta-\theta')/2$ in (a) and $u=(x-x')/2$ in (b). Dots: data, corrected for the level
noise (Sec.~\ref{sec:estimation}); lines:
Eq.~\eqref{eq:iv_corr} with the strike coordinate of Sec.~\ref{sec:logmoneyness}, fitted to the
whole matrix (Sec.~\ref{sec:results}). The curvature is read on six points, on
the anti-diagonals centred between two nodes (Appendix~\ref{app:antidiag_estimator}). The two
numbers are the data and model exponents of the power law (a) and slopes of the logarithm (b),
fitted series by series and averaged over the series.}
\label{fig:curvature_antidiag}
\end{figure*}

Third, the sharpness of the diagonal ridge is a power law along maturity and along strike. As on
the forward curve \citep{BaaquieBouchaud-2004,LeCozBouchaud-2024a}, we measure it by the
curvature $-\partial^2\rho/\partial u^2|_{u=0}$ at the centre of each anti-diagonal of the
maturity block, the pairs of fixed centre $\bar\theta=(\theta+\theta')/2$ along which
$u=(\theta-\theta')/2$ separates the two legs. On the nine-maturity lattice it falls as
$\bar\theta^{-1.99}$ on
average over the seventeen observed strikes [Fig.~\ref{fig:curvature_antidiag}(a)], with an
exponent between $-1.87$ and $-2.24$ from one strike to the next. This is steeper than on the
forward curve, $-1.32$ \citep{BaaquieBouchaud-2004} and $-1.75$ \citep[App.~K]{LeCozBouchaud-2024a}.
A correlation depending on $\theta-\theta'$ alone would give the same curvature on every
anti-diagonal, an exponent of $0$; one depending on $(\theta-\theta')/(\theta+\theta')=u/\bar\theta$
sharpens as $\bar\theta^{-2}$. The data therefore call for a variable in which a ratio of maturities
becomes a difference, the logarithmic psychological time of Sec.~\ref{sec:logtime}, whose
prediction, read with the same six-point estimator, is the line of the figure,
$\bar\theta^{-1.84}$ on the reference underlying: its continuum law,
$-2\bar\theta/(\psi+\bar\theta)\simeq-1.98$, is moved by the estimator, not by the model
(Appendix~\ref{app:antidiag_estimator}). The exponent is not common to the fourteen underlyings;
Appendix~\ref{app:antidiag_estimator} compares data and model on each
(Fig.~\ref{fig:curvature_assets}).

Along strike the sharpness is also a power law, and it appears as an asymmetry between the two
wings. Label each anti-diagonal of the moneyness block by its signed centre $\bar x=(x+x')/2$,
negative below the money and positive above. Across the observed strikes, from $\bar x=-0.55$ to $+0.55$, the
curvature grows nearly tenfold [Fig.~\ref{fig:curvature_antidiag}(b)], and it grows
\emph{exponentially} in $\bar x$: on a logarithmic ordinate the anti-diagonals fall on a straight
line, of slope $+1.95$ on average over the nine maturities.
Since $x=\ln(K/F)/\Sigma_{\rm var}$, with $\Sigma_{\rm var}$ the implied move
to the maturity (Sec.~\ref{sec:logmoneyness}), this is a power law in the strike-to-forward
ratio, panel (b) being a log--log plot in that variable as panel (a) is in maturity. In
$\ln(K/F)$ its exponent, $1.95/\Sigma_{\rm var}$, would change with maturity, since
$\Sigma_{\rm var}$ grows roughly as $\sqrt{\theta}$; counted in $x$ it does not, the slope
staying between $+1.55$ and $+2.12$ from $\theta=1$ to $9$ months.
Neighbouring strikes on the higher-strike wing thus decorrelate some three times faster than on
the lower-strike wing, at every maturity. Its sign is not universal --- positive on nine of the
fourteen underlyings, the six equity instruments among them, negative on the other five
(Fig.~\ref{fig:curvature_assets}) --- but the asymmetry is never absent.

The sign follows the skew. On each of the fourteen underlyings the slope has the sign opposite to
that of the smile itself, and on twelve the sign opposite to that of the leverage correlation, the
correlation between the daily return of the underlying and the daily change of its at-the-money
implied volatility at three months: negative on the equity indices and crude oil, where volatility
rises when the price falls, positive on natural gas and the grains, where it rises with the price,
within $0.05$ of zero on the currencies and gold; JPY/USD and gold, where slope and leverage share
their sign, are the two exceptions.
Across the fourteen the slope is correlated at $-0.90$ with that of the smile and at $-0.87$
(Spearman $-0.83$) with the leverage correlation; the link with the smile holds without the equity
indices, at $-0.62$ (Spearman $-0.76$) on the other eight. The more rigid wing is thus the one
toward which the smile rises, the high-volatility side of the skew that the leverage effect
produces \citep{CilibertiEtAl-2008}. For two neighbouring strikes $i$ and $j$,
$1-\rho_{ij}\simeq V_{ij}/(2s_is_j)$, with $s_is_j$ the product of the standard deviations of
their daily increments, in volatility points, and $V_{ij}$ the variance of their difference.
Daily changes of implied volatility are proportional to its level, so the shared part of the
move, $s_is_j$, scales with the level of the smile while the differential part, $V_{ij}$, need
not: the larger moves of the high wing are the more correlated. On the S\&P~500 the slope of
$\ln(1-\rho_{ij})$ against $x_i+x_j$ is $0.69$, of which this amplitude term accounts for $0.09$;
the rest is a roughness $V_{ij}$ that grows toward the calls.

A field stationary in $x$ would give the \emph{same} curvature on every anti-diagonal, hence a
flat line in Fig.~\ref{fig:curvature_antidiag}(b), whatever its parameters; a zero-range noise
term cannot change this, since the measurement excludes the diagonal. The asymmetry therefore
calls for a strike coordinate in which the field is again stationary, that of
Sec.~\ref{sec:logmoneyness}, whose prediction is the line of the figure.

\section{A field theory of the option surface}
\label{sec:field_theory}

\subsection{Stationary formulation}
\label{sec:stationary}

We write the variation~\eqref{eq:surface_increment} of the implied volatility at a node of the surface as a
deterministic, node-dependent amplitude times a correlated field of unit variance per
unit time \citep{BaaquieBouchaud-2004,LeCozBouchaud-2024a,LeCozEtAl-2024},
\begin{align}
\frac{{\rm d}\sigma}{{\rm d}t}(t,\theta,x)
&=
\gamma(\theta,x)\,\widetilde{A}(t,\theta,x),
\label{eq:options-prices-diffusion}
\\
\widetilde{A}(t,\theta,x)&:=\frac{A(t,\theta,x)}{\sigma_A(\theta,x)},
\notag
\end{align}
where ${\rm d}\sigma$ is the increment~\eqref{eq:surface_increment} over ${\rm d}t$ of the
contracts at $(\theta,x)$, not the change of the surface at that fixed point, and $A$ is the
correlated field defined below. The field $A$ is a rate: what a sampling interval
$\Delta t$ observes is the increment
\begin{align}
\Delta B(t,\theta,x)&:=B(t,\theta,x)-B(t-\Delta t,\theta,x)
\notag\\
&\phantom{:}=\int_{t-\Delta t}^tA(t',\theta,x)\,{\rm d}t'
\notag
\end{align}
of the cumulated field $B(t,\theta,x):=\int_0^tA(t',\theta,x)\,{\rm d}t'$, over the
interval $[t-\Delta t,t]$ of the increment~\eqref{eq:surface_increment}, and
Eq.~\eqref{eq:options-prices-diffusion} gives
$\Delta\sigma=\gamma\,\Delta B/\sigma_A$ at each node. As in \citet{LeCozBouchaud-2024a},
$\sigma_A(\theta,x)^2:=\langle\Delta B(t,\theta,x)^2\rangle/\Delta t$ is the variance per unit
time of $\Delta B$ at that node; at $\Delta t\gg\tau$, the relaxation time of Eq.~\eqref{eq:master}, it is the diagonal of the
kernel $\mathcal{D}$ of Eq.~\eqref{eq:D_stencil}. Then $\gamma(\theta,x)^2$ is the variance per unit time of the
implied-volatility increment there. The amplitude $\gamma$ cancels in every correlation; what the theory specifies, and what
we fit, is the correlation structure of $A$.

Working at fixed $(\theta,x)$ is a rolling parametrization of the surface, the analogue of the
Musiela parametrization of the forward curve \citep{Filipovic-2001}. As in the
\citet{HeathEtAl-1992} framework for forward rates, absence of arbitrage yields a drift
condition for implied volatilities \citep{Schonbucher-1999}; it involves the joint dynamics of
the underlying and of the surface, and it constrains the drift of $\sigma$, not the covariance
of its increments, which is all we model. The static constraints on the surface are collected in
Appendix~\ref{app:no_arb}. The drift condition is written along a contract, of fixed expiry and strike, the path of the increment~\eqref{eq:surface_increment}; that drift, the ageing included, is neglected at the daily time scale (Sec.~\ref{sec:snapshot_vs_flow}).

In the field-theory formulation, $\theta\in\mathbb{R}_+$ and $x\in\mathbb{R}$ are continuous and,
at a given time $t$, the correlated field $\{A(t,\theta,x)\}_{(\theta,x)\in\mathbb{R}_{+}\times\mathbb{R}}$
is Gaussian, with a log-density proportional to an action defined on $\mathbb{R}_{+}\times\mathbb{R}$
(Sec.~\ref{sec:dynamics}),
\begin{align}
\mathcal{S}[A]
&:=
-\frac{1}{2}
\iint_{\mathbb{R}_+\times\mathbb{R}} {\rm d}\theta\,{\rm d}x
\Bigg[
A^2
+
\frac{1}{1-\chi^2}
\bigg(
\frac{1}{\mu^2}
\left(\frac{\partial A}{\partial\theta}\right)^2
\notag\\
&\quad
+
\frac{2\chi}{\mu\nu}\,
\frac{\partial A}{\partial\theta}\,
\frac{\partial A}{\partial x}
+
\frac{1}{\nu^2}
\left(\frac{\partial A}{\partial x}\right)^2
\bigg)
\Bigg],
\label{eq:action}
\end{align}
with $A$ and its derivatives taken at $(t,\theta,x)$, $t$ fixed. At $\chi=0$, $\mu^{-2}$ and $\nu^{-2}$ are
the line tensions in the maturity and strike directions: small $\mu$ and $\nu$ penalize large
local slopes of $A(t,\theta,x)$ along each axis. The cross term couples the two axes. It is the
only other term at this order: a term linear in the derivatives, $A\,\partial A=\partial(A^2)/2$,
would only add an edge term at $\theta=0$, i.e.\ a boundary condition. The quadratic form
is positive definite only for $|\chi|<1$. With the factor $(1-\chi^2)^{-1}$, $1/\mu$ and $1/\nu$ remain the
correlation lengths along each axis whatever $\chi$ [Eq.~\eqref{eq:bessel_main}]. With $\theta$
in months and $x$ dimensionless [Eq.~\eqref{eq:x_def}], $\mu$ is in month$^{-1}$, while $\nu$,
$\chi$ and the $\alpha$ of Eq.~\eqref{eq:y_strike} are dimensionless. We call $\mu$
and $\nu$ the stiffnesses along the two axes, once these are written in the coordinates $(z,y)$
of Sec.~\ref{sec:final_form}; being inverse correlation lengths, a large stiffness means a
short correlation. Unlike the action of \citet{LeCozBouchaud-2024a},
Eq.~\eqref{eq:action} has no fourth-derivative term in maturity (the square of a second
derivative), such terms having been shown unnecessary after discretization; the daily increments carry one nonetheless
(Sec.~\ref{sec:dynamics}).

The action \eqref{eq:action} is defined on the half-domain $\theta\ge0$, and on a half-domain a
boundary condition at $\theta=0$ is needed for the theory to be complete. For the forward curve,
\citet{BaaquieBouchaud-2004} and \citet{LeCozBouchaud-2024a} postulate a Neumann condition,
$\partial A/\partial\theta=0$ at $\theta=0$: the short end of the curve is the spot rate, set by
the central bank, so the shortest maturities move together and carry little additional risk. An
implied-volatility surface has no such anchor. Its short end is not set from outside, and nothing
says how a shock should load on it: a Neumann or a Dirichlet condition, or a source
$A(t,0,x)\propto\epsilon(t)$ with a strike profile of its own, would each impose a profile that
the data do not supply. A closure at $\theta=0$ also has a cost that a single-axis string does
not show: the field couples the two axes, even at $\chi=0$, so a condition on the maturity axis makes the strike
correlations, hence $\nu$, depend on the maturity at which they are measured
(Sec.~\ref{sec:latent_lattice}). We therefore impose \emph{no} boundary condition: the field is
left free at the short end, and Sec.~\ref{sec:final_form} extends its domain to the whole plane
once the coordinates are changed.

\subsection{Dynamical formulation}
\label{sec:dynamics}

The action \eqref{eq:action} describes the field at one time and does not say how it evolves.
Taken white in time, as for the forward curve \citep{BaaquieBouchaud-2004}, it would give the
increments the same correlation structure at every sampling interval, in contradiction with the
Epps effect, the dependence of correlations on the sampling interval
\citep{Epps-1979,Reno-2003,TothKertesz-2009}. We therefore postulate a linear Langevin equation
whose stationary distribution at a fixed time is given by the action above:
\begin{equation}
\label{eq:master}
\frac{\partial A}{\partial t}(t,\theta,x)
=
\frac{1}{\tau}\left[-\mathcal{L}[A](t,\theta,x)+\eta(t,\theta,x)\right],
\end{equation}
where the stiffness operator reads
\begin{align}
\mathcal{L}[A]
&:=
A
-\frac{1}{1-\chi^2}
\bigg(
\frac{1}{\mu^2}\frac{\partial^2 A}{\partial\theta^2}
\notag\\
&\quad
+\frac{2\chi}{\mu\nu}\frac{\partial^2 A}{\partial\theta\,\partial x}
+\frac{1}{\nu^2}\frac{\partial^2 A}{\partial x^2}
\bigg),
\end{align}
and $\eta(t,\theta,x)$ is a white noise, the Langevin noise,
\begin{align}
\langle \eta(t,\theta,x)\,\eta(t',\theta',x')\rangle
=
\delta(t-t')\,\delta(\theta-\theta')\,\delta(x-x'),
\label{eq:noise_white}
\end{align}
with $\delta(\cdot)$ the Dirac distribution.

Equation~\eqref{eq:master} specifies how the correlated field $A(t,\theta,x)$ is driven by the
white-noise shocks $\eta(t,\theta,x)$, which may be interpreted as the market order flow
\citep{LeCozEtAl-2024}. We take Eq.~\eqref{eq:master} on the whole time axis, $t\in\mathbb{R}$,
so that it needs no initial condition: its stationary solution is the sum of the past shocks, each
damped since its arrival (Appendix~\ref{app:increment_covariance}). Each eigenmode of
$\mathcal{L}$, of eigenvalue $\lambda\ge1$, is an Ornstein--Uhlenbeck process that forgets its
shocks in a time $\tau/\lambda\le\tau$, so that a field started at a date $t_0$ from any value
reaches this solution after a few $\tau$. At every date, the field then has the law
\begin{equation}
\label{eq:stationary_law}
\mathbb{P}[\{A(t)\}]\propto e^{2\tau\mathcal{S}[A(t)]},
\end{equation}
By an integration by parts, $\mathcal{S}[A]=-\tfrac12\int{\rm d}\theta\,{\rm d}x\,A\,\mathcal{L}[A]$,
the edge term at $\theta=0$ vanishing for the free edge (Sec.~\ref{sec:free_boundary}). The
law~\eqref{eq:stationary_law} is thus Gaussian, of density
$\exp[-\tfrac12\int A\,(2\tau\mathcal{L})[A]]$, and, as a Gaussian vector of density
$\exp(-\tfrac12X^{\top}MX)$ has the covariance matrix $M^{-1}$, the values of the field at two
nodes at the same date have the covariance kernel of $\mathcal{L}^{-1}/(2\tau)$. Aggregated over a sampling
interval $\Delta t\gg\tau$, the regime of daily data (Sec.~\ref{sec:iv}), the increments
$\Delta B=\int_{t-\Delta t}^tA\,{\rm d}t'$ of the cumulated field (Sec.~\ref{sec:stationary}) of
successive intervals are independent, each with the law
$\mathbb{P}[\{\Delta B\}]\propto e^{\mathcal{S}_{\Delta t}[\Delta B]}$, where
\begin{equation}
\label{eq:action_increments}
\mathcal{S}_{\Delta t}[\Delta B]:=-\frac{1}{2\Delta t}\int{\rm d}\theta\,{\rm d}x\,
\big(\mathcal{L}[\Delta B]\big)^2.
\end{equation}
In the same way, since $\int(\mathcal{L}[\Delta B])^2=\int\Delta B\,\mathcal{L}^2[\Delta B]$,
daily increments have the covariance kernel of $\Delta t\,\mathcal{L}^{-2}$, that of the
discrete model~\eqref{eq:D_stencil} and of its continuum limit~\eqref{eq:bessel_main}, not of
$\Delta t\,\mathcal{L}^{-1}$. Appendix~\ref{app:increment_covariance} computes the covariance of
the increments from Eq.~\eqref{eq:master} alone, for any $\Delta t$, and
Appendix~\ref{app:three_actions} derives the two laws above, and the action of a path of the
field, on a single strike axis. Over $\Delta t\ll\tau$ the increments have instead the kernel $\mathcal{L}^{-1}$ of the
field, and their correlations vanish as $\Delta t\to0$: this is the Epps effect of the model.

The square $\mathcal{L}^2$ contains fourth derivatives: the term that
\citet{BaaquieBouchaud-2004} added to the action of the forward curve is generated here by the
dynamics, through the aggregation of the field over the sampling interval, with no parameter of
its own. On a single
axis, $\mathcal{L}^2=1-2\mu^{-2}\partial_\theta^2+\mu^{-4}\partial_\theta^4$, and the
action~\eqref{eq:action_increments} is their action with a line tension $2/\mu^2$ and a
fourth-derivative coefficient $1/\mu^4$, a one-parameter member of their two-parameter family. Its kernel,
$(1+r)e^{-r}$ with $r=\mu|\theta-\theta'|$, has zero slope at $r=0$, where the equal-time kernel
$e^{-r}$ of $\mathcal{L}^{-1}$ has a cusp; reading the daily correlations with the latter is what
called for a fourth derivative. In two dimensions the pair is $K_0(R)$ and $R\,K_1(R)$.

\subsection{Changes of variables}

Written in $\theta$ and $x$, the field theory \eqref{eq:master} contradicts the observations: the
third fact of Sec.~\ref{sec:stylized} excludes a field stationary in $\theta$, and one stationary
in $x$. Our main assumption is that the natural coordinates defining the operator
$\mathcal{L}[A]$ should not be $(\theta,x)$ but some transformed variables $z(\theta),y(x)$. In
other words, the intrinsic geometry describing the dynamics of the vol surface is that of the
$(z,y)$ plane, in which the field is stationary: one change of variable on each axis repairs
this. Our final model is thus \eqref{eq:master} with constant coefficients in $(z,y)$, i.e.
\begin{align}
\mathcal{L}[A]
&=
A
-\frac{1}{1-\chi^2}
\bigg(
\frac{1}{\mu^2}\frac{\partial^2 A}{\partial z^2}
\notag\\
&\quad
+\frac{2\chi}{\mu\nu}\frac{\partial^2 A}{\partial z\,\partial y}
+\frac{1}{\nu^2}\frac{\partial^2 A}{\partial y^2}
\bigg),
\label{eq:L_zy}
\end{align}
with $z(\theta)$ and $y(x)$ defined in the following sections.

\subsubsection{Psychological time}
\label{sec:logtime}

Following \citet{LeCozBouchaud-2024a}, we measure maturity in a psychological time
\begin{equation}
z(\theta)=\psi\log\left(1+\frac{\theta}{\psi}\right).
\end{equation}
It is the time in which the hyperbolic discounting documented in neuroscience, behavioural
economics and finance \citep[see, e.g.,][]{FarmerGeanakoplos-2009} becomes exponential, $e^{-rz(\theta)}=(1+\theta/\psi)^{-r\psi}$. Below the
scale $\psi$ it is calendar time, $z\approx\theta$; beyond it, it is logarithmic,
${\rm d}z\approx\psi\,{\rm d}\theta/\theta$, so that equal ratios of maturities are equal
distances in $z$. A psychological time was first introduced for the forward-rate curve by
\citet{BaaquieBouchaud-2004}.

If the correlation of two maturities depends only on their distance
in $z$, the ridge has the same curvature everywhere in $z$. Measured in $\theta$, at the centre
$\bar\theta$ of an anti-diagonal, that curvature is multiplied by
$({\rm d}z/{\rm d}\theta)^2=(1+\bar\theta/\psi)^{-2}$, one factor for each derivative. Beyond
$\psi$ this is a power law, $\bar\theta^{-2}$, whose exponent is set by the logarithm and depends
on no parameter: the exponent measured in Sec.~\ref{sec:stylized} tests the choice of $z$ rather
than fits it.

Written in $\theta$ rather than $z$, the maturity term of the operator $\mathcal{L}$ of
Eq.~\eqref{eq:L_zy} acquires non-constant coefficients,
\begin{equation}
\partial^2_z=\left(1+\frac{\theta}{\psi}\right)^2\partial^2_\theta
+\frac{1}{\psi}\left(1+\frac{\theta}{\psi}\right)\partial_\theta,
\end{equation}
the two maturity terms of the operator $\mathcal{P}$ of Eq.~\eqref{eq:P_general} below.

The change of variable applies to the white noise $\eta$ as well, and changes its variance:
since $\delta(z-z')=(1+\theta/\psi)\,\delta(\theta-\theta')$, the noise written in $\theta$ is
\begin{align}
&\langle\eta(t,\theta,x)\,\eta(t',\theta',x')\rangle
\notag\\
&\qquad=
\delta(t-t')\left(1+\frac{\theta}{\psi}\right)
\delta(\theta-\theta')\,\delta(x-x').
\label{eq:eta_jacobian_main}
\end{align}
A noise white in $z$ is the choice of \citet{BaaquieBouchaud-2004}, whose action in psychological time, their
Eq.~(13), is written entirely in $z$, measure included. More recent work
\citep{LeCozBouchaud-2024a,LeCozEtAl-2024} made the other modelling choice, a noise white in
$\theta$ rather than in $z$. The two choices differ by the factor $(1+\theta/\psi)$,
which is not small --- at the fitted S\&P~500 value $\psi=0.052$ months it reaches about $175$ at
the longest observed maturity --- and they differ on translation invariance. A noise white in
$\theta$ breaks the invariance under
translations in $z$, so that the moneyness correlation length depends on the maturity at which it
is measured. With a noise white in $z$ the field is invariant, and any departure from that
invariance is a lattice effect, of its step or its truncation
(Appendix~\ref{app:curvature}).

For $\theta\gg\psi$ the two maturity terms depend on $\mu$ and $\psi$ only
through the product $\kappa:=\mu\psi$, which suggests the limit $\psi\to0$ at fixed $\kappa$
taken in the earlier papers. In the continuum that limit is regular. On the observed maturities,
$\theta\ge1$ month, $z\to\psi\ln\theta+{\rm const}$, so $\mu\,\Delta z=\kappa\,\Delta\ln\theta$ and the kernel
\eqref{eq:bessel_main} below keeps its form in the coordinate $\tilde z=\ln\theta$, with $\kappa$ in
place of $\mu$. The amplitude $(1+\theta/\psi)\simeq\theta/\psi$ of \eqref{eq:eta_jacobian_main}
diverges, but only through the constant $1/\psi$, which cancels from every correlation; the
factor $\theta$ that remains is the Jacobian of $\ln\theta$, so that the noise is white in
$\tilde z$. The limit is a model with one parameter fewer, $(\kappa,\nu,\alpha,\chi)$, invariant
under a common rescaling of all maturities; Sec.~\ref{sec:estimation} fits it. On the lattice of
Sec.~\ref{sec:latent_lattice} the limit is regular as well: the nodes start at the first observed
maturity and the buffers are laid in correlation lengths, so that every interval $\mu\,\Delta z$
tends to $\kappa\,\Delta\ln\theta$. The model keeps $(\mu,\psi)$ because the data resolve $\psi$
on part of the surfaces, where the limit fits worse (Sec.~\ref{sec:estimation}), $\kappa$ being
the combination best constrained by the covariance (Sec.~\ref{sec:results_stability}).

\subsubsection{Strike coordinate}
\label{sec:logmoneyness}

The coordinate $x$ of Eq.~\eqref{eq:x_def} is itself a change of variable from the moneyness
$k$. Strikes are naturally compared in \emph{relative} terms, a move from $k$ to
$k(1+\varepsilon)$ being more meaningful than a fixed amount of currency, so $\log k$ is the
canonical scale, $\Delta\log k\approx\Delta k/k$, as in the standard practice of parametrizing
smiles in log-moneyness
\citep{BlackScholes-1973,Heston-1993,Bergomi-2015,Hull-2018,Gatheral-2004,Gatheral-2008,GatheralJacquier-2014}.
We further normalize by the typical size of the log-increments of the underlying until expiry.
This size follows the volatility regime, by a factor of five at one month on the S\&P~500 index
(Appendix~\ref{app:vol_scale_time}), so it is read every day from the market, the variance-swap
level being that reading: a node at fixed $x$ is always the same number of implied moves away
from the forward. Read expiry by expiry, the scale also
carries its own term structure, so that no $\sqrt{\theta}$ scaling has to be imposed, from which
the measured one departs [Fig.~\ref{fig:vol_scale}(a)]. This gives the $x$ of Eq.~\eqref{eq:x_def}.

The strike asymmetry of the ridge (Sec.~\ref{sec:stylized}) says that the field is not stationary in $x$ either.
Since nothing forces market participants to interpolate option prices in log-moneyness, we let
the strike geometry interpolate between a logarithmic and a linear scale through the
one-parameter family
\begin{align}
y(x)=\frac{1}{\alpha}\left(e^{\alpha x}-1\right),
\label{eq:y_strike}
\end{align}
which, with $x=\ln(k)/\Sigma_{\rm var}(\theta)$, reads in moneyness
\begin{align}
y(k)=\frac{1}{\alpha}\left(k^{\alpha/\Sigma_{\rm var}(\theta)}-1\right).
\label{eq:y_strike_moneyness}
\end{align}
The normalization $y=0$ and $\mathrm{d}y/\mathrm{d}x=1$ at the money keeps the meaning of $\nu$,
an inverse length in $x$ at the money, independent of $\alpha$. As $\alpha\to0$, $y\to x$, the
log-moneyness; for $\alpha/\Sigma_{\rm var}(\theta)\approx1$, $y$ is approximately affine in $k$.

The whole strike dependence of the field passes through $y$, which makes the family testable.
The correlation depends on two strikes only through their separation \emph{in $y$}, so a
curvature measured in $x$ is the curvature in $y$ times $(\mathrm{d}y/\mathrm{d}x)^2=e^{2\alpha
x}$, i.e.\ $e^{2\alpha\bar x}$ at the centre $\bar x$ of an anti-diagonal: on the semi-log axes
of Fig.~\ref{fig:curvature_antidiag}(b) the model is a straight line of slope $2\alpha$, flat at
$\alpha=0$. Read with the same estimator as the data, the fitted model gives $2.73$ on the
S\&P~500 index against $1.95$ for the data, the estimator compressing the slope $2\alpha=3.42$
(Appendix~\ref{app:antidiag_estimator}). Removing from the flow increments the part of the
forward's move they carry (Sec.~\ref{sec:snapshot_vs_flow}) brings the data to $2.02$ and the
model to $2.25$, through a smaller $\alpha$, $0.50$ instead of $0.81$ at the median
(Appendix~\ref{app:spot_vs_option_flow_snapshot}). The asymmetry of Fig.~\ref{fig:curvature_antidiag}(b)
is thus a direct, if compressed, reading of $\alpha$ that the fit does not see: $\alpha$ is
estimated on the full correlation tensor, of which that panel is a one-dimensional cut. Across
the fourteen underlyings the two slopes have the same sign on all fourteen
(Appendix~\ref{app:antidiag_estimator}).

Like the asymmetry it reproduces, the sign of $\alpha$ follows the skew (Sec.~\ref{sec:stylized});
its size is to be read against the scale
$\Sigma_{\rm var}(\theta)$, since the exponent $\alpha/\Sigma_{\rm var}(\theta)$ of
\eqref{eq:y_strike_moneyness} measures how far $y$ is from the affine-in-$k$ point. That scale is
a total volatility over the life of the option, hence small --- on the S\&P~500 index its median
runs from $0.045$ at one month to $0.173$ at nine --- so $\alpha=1.71$ means an exponent
$\simeq38$ at the short end and $10$ at the long end: these surfaces decorrelate in a coordinate
far \emph{more} convex than the strike itself,
the more so at short maturity.

\subsubsection{Final form of the theory}
\label{sec:final_form}

Our theory in the observable coordinates is the image of Eq.~\eqref{eq:L_zy} under $z\mapsto\theta$ and
$y\mapsto x$, i.e.\ a random field $A(t,\theta,x)$ on $\mathbb{R}_{+}^2\times\mathbb{R}$ solving
\begin{equation}
\label{eq:master_general}
\frac{\partial A}{\partial t}(t,\theta,x)
=
\frac{1}{\tau}\left[-\mathcal{P}[A](t,\theta,x)+\eta(t,\theta,x)\right].
\end{equation}
With the maturity part of that map from Sec.~\ref{sec:logtime} and its strike part from
$\mathrm{d}y/\mathrm{d}x=e^{\alpha x}$,
\begin{align}
\mathcal{P}[A](t,\theta,x)
&:=
A(t,\theta,x)
-\frac{1}{1-\chi^2}
\Bigg[
\frac{1}{\psi\mu^2}\left(1+\frac{\theta}{\psi}\right)
\frac{\partial A}{\partial\theta}
\notag\\
&\quad
+\frac{1}{\mu^2}\left(1+\frac{\theta}{\psi}\right)^2
\frac{\partial^2 A}{\partial\theta^2}
\notag\\
&\quad
+\frac{2\chi}{\mu\nu}\left(1+\frac{\theta}{\psi}\right)e^{-\alpha x}
\frac{\partial^2 A}{\partial\theta\,\partial x}
\notag\\
&\quad
+\frac{e^{-2\alpha x}}{\nu^2}
\left(
\frac{\partial^2 A}{\partial x^2}
-\alpha\,\frac{\partial A}{\partial x}
\right)
\Bigg],
\label{eq:P_general}
\end{align}
with the derivatives taken at fixed $x$ in the maturity terms and at fixed $\theta$ in the
strike term. The mixed term has no first-derivative part, since
$\partial_z\partial_y=(1+\theta/\psi)\,e^{-\alpha x}\,\partial_\theta\partial_x$. The driving
field carries both Jacobians,
\begin{align}
&\langle\eta(t,\theta,x)\,\eta(t',\theta',x')\rangle
\notag\\
&\quad=
\delta(t-t')
\left(1+\frac{\theta}{\psi}\right)\delta(\theta-\theta')\;
e^{-\alpha x}\,\delta(x-x'),
\label{eq:eta_jacobian_full}
\end{align}
the maturity factor of \eqref{eq:eta_jacobian_main} times the strike factor
$(\mathrm{d}y/\mathrm{d}x)^{-1}=e^{-\alpha x}$.

Fitting with a white noise in $(\theta,x)$, that is without the extra factors
$(1+\theta/\psi)\,e^{-\alpha x}$, raises the correlation error on thirteen of the fourteen
underlyings, by $21\%$ at the median and by up to $52\%$ ($+24\%$ on the S\&P~500): the option
data favour the noise white in $(z,y)$.\footnote{On the forward
curve of \citet{LeCozBouchaud-2024a}, from $3$ to $117$ months over 1994--2023, the same maturity
terms fit less well with a noise white in $z$ than with one white in $\theta$: the correlation
error is $1.27\%$ against $0.98\%$, and it is larger on eight of ten three-year windows, by $3\%$
at the median. A noise white in $z$ is
weaker at short maturities than at long ones, which may suit the forward curve less than the
option surface: its short end follows the policy rate, which has a noise of its own.} We keep
it henceforth: under it the field is invariant under translations in $(z,y)$.

For $\alpha>0$ the image of $x\in\mathbb{R}$ under \eqref{eq:y_strike} is the half-line
$y>-1/\alpha$, $y$ being essentially a power of the strike, which cannot be negative; likewise
$\theta=\psi(e^{z/\psi}-1)$ is negative for $z<0$. Part of the $(z,y)$ plane thus has no market
counterpart. Rather than invent a boundary condition where the coordinates run out, we take the
field free on the whole of $\mathbb{R}^2$ and leave unobserved the nodes that carry no strike or
no maturity: \eqref{eq:L_zy}--\eqref{eq:eta_jacobian_full} involve the nodes only through their
separations in $z$ and $y$.

\section{Discretization on the latent \texorpdfstring{$(z,y)$}{(z,y)} lattice}
\label{sec:discretization}

The formulation above presumes a continuum of tenors and strikes, whereas listed options are
quoted at few maturities and strikes. Two reasons, both inherited from previous work on the
forward curve, make the discrete operator the primitive object rather than an approximation of
the continuous one. First, a market that quotes a handful of maturities has no derivative
$\partial_\theta A$: a participant compares a quoted node with the interpolation of its
neighbours, which is equivalent to a second discrete difference \citep{LeCozBouchaud-2024a}.
Second, the continuum correlation $R\,K_1(R)$ of \eqref{eq:bessel_main} behaves as
$1+\tfrac12R^2\log(R/2)$ at small $R$: its curvature diverges at zero separation, so the
sharpness of the anti-diagonal ridge (Sec.~\ref{sec:stylized}) is finite only on a lattice.

We discretize in the coordinates $(z,y)$, in which the operator has constant coefficients, and
return to $(\theta,x)$ only to match a node to a quoted option.

\subsection{The observed lattice}
\label{sec:obs_lattice}

Throughout, $m_{\theta,j}$ denotes a quantity on the discrete grid of tenors and strikes and
$m(t)$ the corresponding array. The surface is observed at
\begin{align}
\theta=1,\dots,N_\theta,
\qquad
j=-N_x,\dots,N_x,
\end{align}
with $N_\theta=9$ and $N_x=8$, where $\theta$ counts months of $21$ business days and $j$
indexes the volatility-normalized log-moneyness in steps of $\delta_x=0.1$, so that
$x=j\,\delta_x$ spans $[-0.8,+0.8]$: $153$ nodes and $153^2=23\,409$ correlation entries per
fit, $11\,628$ of them distinct once symmetry and the unit diagonal are accounted
for. The interpolation onto this grid is described in Sec.~\ref{sec:gridding}.

The two steps belong to the model; they are not a resolution to be refined. Since the lattice is
the set of prices between which a participant interpolates, its spacing should be that of the
listed contracts, and it is: on $300$ dates drawn at random from 2012 to 2026, consecutive listed
strikes inside the observed domain, $|x|\le0.8$, lie $0.1$ apart in $x$ at one month, at the median of the
fourteen underlyings of Sec.~\ref{sec:scope}, the step $\delta_x$ of the lattice. In maturity,
consecutive listed expiries beyond three months are one month apart, the step of the lattice, or
closer on eleven of the fourteen (the four US equity underlyings also list weekly and daily
series); they are two to three months apart on the DAX and corn, and $1.6$ months on soybean.

\subsection{The latent lattice in \texorpdfstring{$(z,y)$}{(z,y)}}
\label{sec:latent_lattice}

The maturity nodes sit at
\begin{align}
z_n=\psi\log\!\left(1+\frac{\theta_n}{\psi}\right),
\qquad \theta_n=n,\quad n=1,\dots,N_\theta,
\label{eq:z_nodes}
\end{align}
the nine observed maturities; no node is laid at the short end $\theta=0$, which carries no
option. They form a \emph{non-uniform} set: with $\psi=0.052$ on the S\&P~500 index, the
interval $z_2-z_1$ between the first two maturities is $5.7$ times wider than the last. The
lattice on which we solve is the set of these nodes extended by buffer nodes, which reach a
depth $L_z^-$ in $z$ below the first maturity and $L_z^+$ beyond the last,
\begin{align}
z\in\{z_1-L_z^-,\dots\}\cup\{z_1,\dots,z_{N_\theta}\}\cup\{\dots,z_{N_\theta}+L_z^+\},
\end{align}
and likewise on the strike axis: observed nodes at $y(x_j)$ and buffers reaching a depth $L_y$ in
$y$ beyond each end. Each depth is measured in the \emph{metric} coordinate of its axis. Laid out in $x$, the strike buffer could not even be built:
on $80$ of the $84$ fits it reaches beyond $y=-1/\alpha$, the image of $x=-\infty$ for
$\alpha>0$ (of $x=+\infty$ for $\alpha<0$). Every buffer has the
same number of nodes, $N_{\rm buf}=64$, and reaches at least the same number of correlation
lengths, $D=5$, measured perpendicular to the edge (Sec.~\ref{sec:free_boundary}):
$L_z^\pm\ge D/(\mu\sqrt{1-\chi^2})$ and $L_y\ge D/(\nu\sqrt{1-\chi^2})$. Its first step is the observed interval at
that end of the axis, and the following steps grow as a geometric sequence whose ratio is chosen
so that the last node lies at that depth; where $N_{\rm buf}$ equal steps already go beyond it,
the steps stay equal. The lattice spacing thus has no jump at the edge of the data, where a unit
step in $z$ would be about $165$ times the last observed maturity interval on the
S\&P~500 index. We write $\mathbb{L}$ for the full latent lattice, of
$N_z\times N_j$ nodes, and $\mathbb{O}$ for the observed subset.

Working in $z$ also lets the maturity buffer extend arbitrarily far towards the short end, since
$z\to-\infty$ corresponds to $\theta\to-\psi$; in $\theta$ the buffer is bounded by
$\theta>-\psi$, a fraction of a month at the fitted values except on natural gas, and the closure cannot be pushed away
from the data. A boundary condition at $\theta=0$ would make the fitted $\nu$ depend on the maturity (Sec.~\ref{sec:field_theory}); Appendix~\ref{app:bc_breaks_x} proves this in the continuum and quantifies it: at the fitted values and the shortest observed
maturity, a Dirichlet condition at $\theta=0$ lowers the correlation between two strikes nine
steps apart from $0.935$ to $0.909$, and a homogeneous Neumann condition raises it to $0.948$.

\subsection{Stiffness operator on a non-uniform lattice}
\label{sec:stiffness_operator}

The nodes of $\mathbb{L}$ are numbered $i=0,\dots,N_z-1$ in maturity from the deepest buffer
node, so that $z_i$ here is a lattice node, not the observed $z_n$ of Eq.~\eqref{eq:z_nodes}.
Write $h$ for the spacing between consecutive nodes on either axis: $h_i^+=z_{i+1}-z_i$ and
$h_i^-=z_i-z_{i-1}$ in maturity, and the same differences of the $y_j$ in strike. Both are
non-uniform (Sec.~\ref{sec:latent_lattice}); in strike the map compresses the put wing for
$\alpha>0$, the call wing for $\alpha<0$. At an interior node the three-point second difference on a non-uniform
lattice reads
\begin{align}
(\partial_{zz}A)_i
\simeq
\frac{2A_{i+1}}{(h_i^++h_i^-)h_i^+}
+\frac{2A_{i-1}}{(h_i^++h_i^-)h_i^-}
-\frac{2A_i}{h_i^+h_i^-},
\label{eq:nonuniform_laplacian}
\end{align}
which reduces to the uniform form when $h^+=h^-$. The discrete stiffness operator on
$\mathbb{L}$ is
\begin{align}
\mathcal{T}
&=
I-\frac{1}{1-\chi^2}
\left(
\frac{\Delta_z}{\mu^2}
+\frac{2\chi\,\Delta_{zy}}{\mu\nu}
+\frac{\Delta_y}{\nu^2}
\right),
\label{eq:T_stencil}
\end{align}
with $\Delta_z$ and $\Delta_y$ assembled from \eqref{eq:nonuniform_laplacian} with the exact node
distances on their own axis, and $\Delta_{zy}$ the centred four-corner difference
\begin{align}
(\Delta_{zy}A)_{i,j}
=
\frac{A_{i+1,j+1}-A_{i+1,j-1}-A_{i-1,j+1}+A_{i-1,j-1}}{(h_i^++h_i^-)(h_j^++h_j^-)}.
\label{eq:mixed_stencil}
\end{align}
Equation~\eqref{eq:T_stencil} has no first-derivative term on
either axis: the $\partial_\theta$ drift, the squared Jacobian $(1+\theta/\psi)^2$, the
prefactor $e^{-2\alpha x}$ and the $\alpha\,\partial_x$ term of $\mathcal{P}$
[Eq.~\eqref{eq:P_general}] are artefacts of the observable coordinates and vanish identically in
$(z,y)$: in a stencil model the change of variable \emph{is} the change of the node positions.

\subsection{The noise measure}
\label{sec:noise_measure}

As explained above, we choose the specification in which the driving field is white in $z$ and
$y$, $\langle\eta\eta\rangle\propto\delta(z-z')\,\delta(y-y')$.
On a lattice a Dirac delta becomes a Kronecker delta divided by the area of the node's cell, the
rectangle that runs, along each axis, from the midpoint with the previous node to the midpoint
with the next one; on a non-uniform lattice these areas vary from node to node. With the
trapezoidal widths
\begin{align}
w^z_i=\frac{h_i^++h_i^-}{2},
\qquad
w^y_j=\frac{h_j^++h_j^-}{2},
\label{eq:dual_cells}
\end{align}
the noise covariance is diagonal but \emph{not} proportional to the identity,
\begin{align}
Q:={\rm diag}\!\left(\frac{1}{w^z_i\,w^y_j}\right).
\label{eq:Q_stencil}
\end{align}
Both factors are the Jacobians of Secs.~\ref{sec:logtime} and \ref{sec:logmoneyness} on the
lattice: to leading order in the step, $1/w^z_i$ is $(1+\theta/\psi)$ per unit of $\theta$, the
factor of \eqref{eq:eta_jacobian_main}, and $1/w^y_j$ is $e^{-\alpha x}$ per unit of $x$, the
factor of \eqref{eq:eta_jacobian_full}. Discretizing in $(z,y)$ carries both Jacobians with no
further step.

\subsection{A free boundary}
\label{sec:free_boundary}

We impose \emph{no} boundary condition. The operator
\eqref{eq:T_stencil} is closed at the extreme nodes of $\mathbb{L}$ by the only device a finite
lattice admits, the one-sided two-point form of the second difference,
\begin{align}
(\partial_{zz}A)_0&\simeq\frac{A_1-A_0}{(h_0^+)^2},
\notag\\
(\partial_{zz}A)_{N_z-1}&\simeq\frac{A_{N_z-2}-A_{N_z-1}}{(h^-_{N_z-1})^2},
\label{eq:one_sided}
\end{align}
and likewise in $y$. The mixed difference \eqref{eq:mixed_stencil} is closed the same way, by
keeping at an edge node only the lattice rectangles that have it as a corner. On a maturity edge these
closures are the discrete form of $\partial_zA=0$ at $\chi=0$, and of the conormal condition
$\partial_zA+\chi(\mu/\nu)\,\partial_yA=0$ otherwise (Appendix~\ref{app:bc_breaks_x}).

A free boundary has a numerical price: the one-sided closure \eqref{eq:one_sided} is
itself a constraint, innocuous only far outside the correlated region. The free-plane kernel
$R\,K_1(R)$ of Eq.~\eqref{eq:bessel_main} decays as $e^{-R}$. The closure acts as a mirror
(Appendix~\ref{app:curvature}): the image of a node at a distance $L_z$ from a line of constant
$z$ lies $2L_z$ away, at $R\ge2\mu\sqrt{1-\chi^2}\,L_z$, so the influence of the closure decays as
$e^{-2\mu\sqrt{1-\chi^2}L_z}$, and as $e^{-2\nu\sqrt{1-\chi^2}L_y}$ in strike: what must be
large is the buffer depth in correlation lengths measured perpendicular to the edge,
$\mu\sqrt{1-\chi^2}\,L_z^\pm$ and $\nu\sqrt{1-\chi^2}\,L_y$. The factor
$e^{-2\mu\sqrt{1-\chi^2}L_z}$ is the weight of the closure's image relative to the source, not a
distance; it sets how the buffer residual scales across underlyings. Since $\mu$ and $\nu$
vary widely from one underlying to another, a common depth does not serve them all. Every buffer is therefore set in the correlation lengths of the fit
itself (Sec.~\ref{sec:latent_lattice}). The positions of the buffer nodes follow
the parameters during the fit, their number does not: every fit has a lattice of the
same size, its correlations are smooth functions of the parameters, and the sparse
system is solved by a direct factorization. Appendix~\ref{app:curvature} checks that this depth
is enough: deeper buffers leave the fitted parameters and correlations practically unchanged.

The steps, by contrast, are part of the model (Sec.~\ref{sec:obs_lattice}). The lattice is therefore
close to its continuum limit \eqref{eq:bessel_main} but not equal to it. The gap is set mostly by
the maturity step, the coarser one in correlation lengths: at equal parameters the lattice decorrelates
faster, by $0.6\%$ at the median of the $84$ fits on the most separated maturity
pair and by $0.2\%$ on the most separated strike pair (Appendix~\ref{app:production_lattice}). The stiffnesses we report are lattice values. All
fits share the observed steps, so they compare with one another as they stand; only a
comparison with a continuum model calls for the conversion given in the appendix.

\subsection{Stationary covariance}

The discretized Langevin equation is
\begin{align}
\frac{{\rm d}A}{{\rm d}t}(t)
&=\frac{1}{\tau}\left[-\mathcal{T}A(t)+\eta(t)\right],
\notag\\
\langle\eta(t)\eta(t')^\top\rangle
&=\delta(t-t')\,Q,
\label{eq:discret_master_stencil}
\end{align}
on the whole of $\mathbb{L}$, with no separate boundary block. Integrated over a sampling
interval $[t-\Delta t,t]$, it gives the increment $\Delta B(t)=\int_{t-\Delta t}^tA\,{\rm d}t'$
of the cumulated field (Sec.~\ref{sec:stationary}),
\begin{align}
\tau\left[A(t)-A(t-\Delta t)\right]=-\mathcal{T}\,\Delta B(t)+\Delta W(t),
\notag
\end{align}
where $\Delta W(t):=\int_{t-\Delta t}^t\eta(t')\,{\rm d}t'$ has the covariance $\Delta t\,Q$.
The field has a stationary covariance of order $1/\tau$, so the left-hand side is of order
$\sqrt{\tau}$, against $\sqrt{\Delta t}$ for $\Delta W$: at the daily scale, $\Delta t\gg\tau$, it
is negligible (Sec.~\ref{sec:dynamics} and Appendix~\ref{app:increment_covariance}). With no
constraint to eliminate, the solution is then immediate, $\Delta B(t)\simeq\mathcal{T}^{-1}\Delta W(t)$,
whence $\langle\Delta B(t)\,\Delta B(t)^\top\rangle\simeq\Delta t\,\mathcal{D}$ with
\begin{align}
\mathcal{D}
:=
\mathcal{T}^{-1}Q\,\mathcal{T}^{-\top},
\label{eq:D_stencil}
\end{align}
the covariance per unit time of the increments, up to terms of relative order $\tau/\Delta t$, those
of successive intervals being independent to the same order. The object compared with the data is
its restriction to the observed nodes,
\begin{align}
\mathcal{D}^{\mathbb{O}}:=\left[\mathcal{D}\right]_{\mathbb{O}\times\mathbb{O}}.
\label{eq:D_obs}
\end{align}
The continuum limit of \eqref{eq:D_stencil} on the whole plane is known in closed form
\citep{Whittle-1954,Matern-1986},
\begin{align}
\mathcal{D}_\infty(\Delta z,\Delta y)
&=\frac{\mu\nu\sqrt{1-\chi^2}}{4\pi}R\,K_1(R),
\notag\\
R^2&=\mu^2\Delta z^2-2\chi\mu\nu\,\Delta z\,\Delta y+\nu^2\Delta y^2,
\label{eq:bessel_main}
\end{align}
derived in Appendix~\ref{app:continuous_fourier}. Depending on the separations only, it is the
benchmark of the lattice effects of Appendix~\ref{app:curvature}.

$R$ is the distance in the flat metric ${\rm d}s^2=\mu^2{\rm d}z^2-2\chi\mu\nu\,{\rm d}z\,{\rm
d}y+\nu^2{\rm d}y^2$, in which the lines of constant maturity and of constant strike cross at
the angle $\varphi$, with $\cos\varphi=-\chi$: $R$ is the diagonal of the parallelogram of sides
$\mu|\Delta z|$ and $\nu|\Delta y|$ at that angle. Pairs at equal strike or at equal maturity do
not see $\chi$, $R=\mu|\Delta z|$ or $\nu|\Delta y|$. Mixed pairs do: $R^2$ is not even in $\Delta y$ at fixed $\Delta z$, so
the correlation of $(\theta,x)$ with $(\theta',x')$ differs from that of $(\theta,x')$ with
$(\theta',x)$, the larger being that of the pair with $\chi\,\Delta z\,\Delta y>0$.

\subsection{The spectrum of the daily increments}
\label{sec:weyl}

The eigenvalues of the daily increments decay as a power law of their rank
[Sec.~\ref{sec:spectrum}, Fig.~\ref{fig:spectrum_noise}(a)]. In the model, the slope of that
decay follows from the kernel and from the shape of the observed domain.
A decay in rank composes two laws. Each mode oscillates at a wave number $q$, and its eigenvalue
is the Fourier transform of the correlation kernel at $q$: in the coordinates where both
correlation lengths are one, $\Lambda(q)\propto(1+q^2)^{-2}$ for the model, the transform of
Eq.~\eqref{eq:bessel_main} (Appendix~\ref{app:continuous_fourier}). The rank of a mode counts the modes of lower wave number, which on
a domain $\Omega$ of area $|\Omega|$ and perimeter $|\partial\Omega|$ is given by Weyl's
law~\citep{Weyl-1912,Ivrii-1980}, with a boundary term set by the kernel at the edge
of the domain. We take the Neumann count, $r=|\Omega|q^2/4\pi+|\partial\Omega|q/4\pi+c$, with $c$
a constant of order one; the field extending beyond the observed domain, the boundary coefficient at high
$q$ is that of a half-plane, $\pi/4$ instead of $1$, which would flatten the slopes below by
$0.05$.
Differentiating both through $q$,
\begin{equation}
\frac{{\rm d}\ln\Lambda}{{\rm d}\ln r}
=-\frac{4q^2}{1+q^2}\,\frac{1+\varepsilon}{2+\varepsilon},
\qquad\varepsilon=\frac{|\partial\Omega|}{|\Omega|\,q}:
\label{eq:weyl_slope}
\end{equation}
the first factor is the decay in wave number, the second turns it into a decay in rank, and
$\varepsilon$ compares the inverse width of the domain, $|\partial\Omega|/|\Omega|$, with the wave number of the mode.

The slope has three regimes. At high rank, $q\gg |\partial\Omega|/|\Omega|$, the area term counts the modes,
$r\propto q^2$, and the slope is $-2$. Where the boundary dominates, $1\ll q\ll |\partial\Omega|/|\Omega|$, the count $r$ grows
as $q$, as on a line, and the slope doubles to $-4$. On a domain several correlation lengths
wide, $|\Omega|>4\pi$, the first mode has $q\le\sqrt{4\pi/|\Omega|}<1$, on the plateau of $\Lambda(q)$, and the
slope is flatter than $-2$.
The observed domain of the reference underlying is about $0.6$ by $0.6$ correlation lengths,
$|\partial\Omega|/|\Omega|\approx6$: ranks $10$ to $40$ have $q$ from $14$ to $30$, in the first regime with a
boundary correction, and only the first three ranks lean towards the second, with local slopes
from $-2.7$ to $-2.6$. A domain sixteen times
wider would reach the third, with $q\approx0.9$ at rank ten. The forward curve, a line of length
$L$ free at both ends (a segment cut from the longer lattice of \citet{LeCozBouchaud-2024a} behaves
the same way), has its modes at $q=\pi(r-1)/L$, the first one being the uniform level, and the same differentiation gives
${\rm d}\ln\Lambda/{\rm d}\ln r=-[4q^2/(1+q^2)]\,r/(r-1)$. The two ends steepen only the first ranks,
through the factor $r/(r-1)$, and the slope runs from the plateau of the first modes, $q\ll1$, to $-4$ at high rank, $q=1$
falling near rank $L/\pi+1$. On the daily returns of the forward curve \citep{LeCozBouchaud-2024a}, the observed maturities span about $3.4$ correlation lengths in
log-maturity, so that $q=1$ falls near rank two: the slope is about $-4$ on average up to rank ten,
where the measurement noise takes over. There is no stretch at $-2$: a line tension applied
twice accounts for the decay, with no fourth-derivative term in the action (Sec.~\ref{sec:dynamics}); the
lattice model of \citet{LeCozBouchaud-2024a}, calibrated on these data, gives the same slopes.

For the model, daily increments are sampled over much longer than the relaxation time $\tau$ of
the field, so that their covariance, Eq.~\eqref{eq:D_stencil}, is the inverse stiffness operator
applied twice (Sec.~\ref{sec:dynamics}), and in an infinite domain its slope
is $-2$. On the observed domain, Eq.~\eqref{eq:weyl_slope} gives about $-2.24$ on ranks $10$ to
$40$, a value that depends on the parameters only through the shape of the domain in correlation
lengths, nearly the same on the fourteen underlyings. The model gives between $-2.2$ and $-2.4$ on
all fourteen, $-2.24$ on the reference underlying, within $0.12$ of
Weyl's value on thirteen, with no parameter fitted to the spectrum; the rest comes from the uneven
spacing of the observed nodes, with which the continuum kernel matches the model to within $0.13$
on all fourteen. That slope, not $-2$, is the benchmark for the data.

\section{From the field to implied volatilities}
\label{sec:iv}

This section links the field to the quoted implied volatilities. It rests on the first two
choices of the Introduction, which are separate (Sec.~\ref{sec:snapshot_vs_flow}).

\subsection{The observable}

With $\sigma_{\theta,j}(t)$ the implied volatility \eqref{eq:iv_def} at the grid node
$(\theta,j)$ and ${\rm d}\sigma_{\theta,j}$ its change along the contracts at the node, the
postulate \eqref{eq:options-prices-diffusion} reads on the lattice
\begin{align}
\frac{{\rm d}\sigma_{\theta,j}}{{\rm d}t}(t)
=
\frac{\gamma_{\theta,j}}{\sqrt{\mathcal{D}_{\theta,j,\theta,j}}}\,A_{\theta,j}(t),
\label{eq:iv_diffusion}
\end{align}
with $A$ the correlated field of Sec.~\ref{sec:discretization}, normalized by the diagonal entry
$\mathcal{D}_{\theta,j,\theta,j}$ of \eqref{eq:D_stencil} at the node, so that its increments have unit
variance per unit time. Only the
correlation of \eqref{eq:iv_diffusion} is used, so the amplitude $\gamma_{\theta,j}$, which
carries all the level information, drops out of the fit: the theory is tested on the
\emph{shape} of the comovement, not on its scale.

\subsection{Contract-following increments rather than the static grid}
\label{sec:snapshot_vs_flow}

An increment of the surface at a fixed $(\theta,x)$ node is not the change of the implied
volatility of a traded contract. A contract $c$ has a fixed strike $K$ and a fixed expiry: from one
day to the next its maturity falls by $\Delta t$ and its forward moneyness $k^c_t=K/F_t$ moves by
$\delta\!\ln k^c_t=-\delta\!\ln F_t$, minus the log-return of the forward $F_t$ of its expiry. Two objects can
therefore be correlated: the \emph{snapshot} increment
$\Delta^{\rm snap}\sigma:=\sigma(t,\theta,x)-\sigma(t-\Delta t,\theta,x)$, the change of the
surface at a fixed point, and the \emph{flow} increment $\Delta^{\rm flow}\sigma$, the increment
$\Delta\sigma^c$ of Eq.~\eqref{eq:surface_increment}, the change of the implied volatility of one
contract. The two differ by the moves of the contract on the surface of
the previous date (Appendix~\ref{app:spot_vs_option_flow_snapshot}), exactly,
\begin{align}
\Delta^{\rm snap}\sigma
=
\Delta^{\rm flow}\sigma
-\Delta^{\rm slide}\sigma
-\Delta^{\rm age}\sigma,
\label{eq:drift_roll_down}
\end{align}
where the slide $\Delta^{\rm slide}\sigma=-\mathcal{S}_t\,\delta\!\ln F_t$ is the move of the
contract along the previous smile, with $\mathcal{S}_t\simeq\partial\sigma/\partial\ln k$ the
skew, and the age $\Delta^{\rm age}\sigma\simeq-\Delta t\,\partial_\theta\sigma$, its roll-down
along the term structure. The identity holds at a fixed $(\theta,k)$; at a node of fixed $x$
the moneyness also moves with $\Sigma_{\rm var}$, which adds a scale part that vanishes at the
money. The skew stickiness ratio $\mathcal{R}$ \citep{Bergomi-2015}, the slope of the snapshot
increment on $\mathcal{S}_t\,\delta\!\ln F_t$, then sets the part of the forward's move in each
increment,
\begin{align}
\Delta^{\rm snap}\sigma&=\mathcal{R}\,\mathcal{S}_t\,\delta\!\ln F_t+\varepsilon_t,
\nonumber\\
\Delta^{\rm flow}\sigma&=(\mathcal{R}-1)\,\mathcal{S}_t\,\delta\!\ln F_t+\Delta^{\rm age}\sigma+\varepsilon_t,
\label{eq:ssr_split}
\end{align}
with the same $\varepsilon_t$, the part of the change that the forward does not explain. Each
increment is free of the forward's move only in one limit: the snapshot for a smile sticky in
moneyness, $\mathcal{R}=0$, the flow, up to its age, for a smile sticky in strike, $\mathcal{R}=1$.
At the money $\mathcal{R}$ lies between $1.01$ and $1.74$ on the fourteen underlyings
(Table~\ref{tab:ssr_14}), so both
increments carry part of the forward's move: $\mathcal{R}$ times $\mathcal{S}_t\,\delta\!\ln F_t$
for the snapshot, $\mathcal{R}-1$ times for the flow. On the S\&P~500 index the forward's move read
through the skew explains $75\%$ of the variance of the at-the-money snapshot increment
and $18\%$ of that of the flow, on the same data and lattice (Table~\ref{tab:ssr_14}). On the
forward curve of \citet{LeCozBouchaud-2024a} the share of the short rate falls with maturity: the
three-month rate explains $89\%$ of the variance of the daily increments of the six-month forward
rate, $40\%$ at two years and $12\%$ at ten years (1994--2023). On the surface, where each maturity
is compared with its own forward, the share is flat in maturity, from $16\%$ to $24\%$ of the flow
of the S\&P~500 index between one and nine months (Fig.~\ref{fig:spot_share}). We therefore use the flow,
Eq.~\eqref{eq:surface_increment}, throughout, and neglect its age, for two reasons. Removing the
age does not perturb the correlations: it carries $0.13\%$ of the variance of the flow at the
median node, and on the same days it moves the correlation matrix by $0.40$ times the sampling
noise of that matrix at the median of the underlyings other than natural gas, and by $0.62$ times
at most (Appendix~\ref{app:spot_vs_option_flow_snapshot}). The age can be measured, but only by
comparing contracts of different expiries, those that cross the maturity nodes from one day to
the next, and the measurement adds noise to the increment.

\subsection{Observed correlation}

At the mesoscopic scale $\Delta t\gg\tau$ we observe the integrated increments, the lattice
increments~\eqref{eq:rs_increment} of Sec.~\ref{sec:gridding},
\begin{align}
\Delta\sigma_{\theta,j}(t)
=
\int_{t-\Delta t}^{t}{\rm d}\sigma_{\theta,j}(u),
\label{eq:iv_increment_def}
\end{align}
and, by Eq.~\eqref{eq:iv_diffusion}, $\Delta\sigma_{\theta,j}=\gamma_{\theta,j}\,\Delta
B_{\theta,j}/\sqrt{\mathcal{D}_{\theta,j,\theta,j}}$ for $\gamma$ constant over each interval.
Up to terms of relative order $\tau/\Delta t$, Eqs.~\eqref{eq:D_stencil} and~\eqref{eq:D_obs}
then give
\begin{align}
&\langle\Delta\sigma_{\theta,j}(t)\,\Delta\sigma_{\theta',j'}(t')\rangle
=
\left(\Delta t-|t-t'|\right)^+
\notag\\
&\qquad\times
\frac{\gamma_{\theta,j}\gamma_{\theta',j'}}{\sqrt{\mathcal{D}_{\theta,j,\theta,j}\,\mathcal{D}_{\theta',j',\theta',j'}}}
\mathcal{D}^{\mathbb{O}}_{\theta,j,\theta',j'}.
\label{eq:iv_increment_cov}
\end{align}
The equal-time Pearson correlation, the quantity we fit, is
a functional of the five parameters alone:
\begin{align}
\rho^{(\sigma)}_{\theta j\,\theta'j'}
=
\frac{
\mathcal{D}^{\mathbb{O}}_{\theta,j,\theta',j'}
}{
\sqrt{
\mathcal{D}^{\mathbb{O}}_{\theta,j,\theta,j}\,
\mathcal{D}^{\mathbb{O}}_{\theta',j',\theta',j'}
}}.
\label{eq:iv_corr}
\end{align}
\section{Data, scope and estimation}
\label{sec:data}

\subsection{Universe: what counts as enough data}
\label{sec:scope}

A test of universality needs a universe fixed by a rule stated in advance, not by inspection of
the fits. Ours is a data-availability criterion on the observed domain of
Sec.~\ref{sec:obs_lattice}.

We consider listed options on $23$ underlyings --- equity indices with their futures and ETFs,
major currency pairs, commodities and government bonds --- over 2012--2026, and require the grid
to be \emph{populated everywhere, every year}. For each underlying we bin the quotes by calendar
year from 2012 to 2026, maturity node and strike node of Sec.~\ref{sec:obs_lattice},
$15\times9\times17=2\,295$ cells, and compute the fraction of missing
observations in each cell. An observation counts as missing unless three implied volatilities are
available: that of the node on the day, that of the same contracts on the previous day, and that
of the node on the previous day, so that both the flow and the snapshot increments exist. An
underlying is retained if its \emph{worst} cell has at most $10\%$ missing data.

\begin{figure}[t]
\centering
\includegraphics[width=\linewidth]{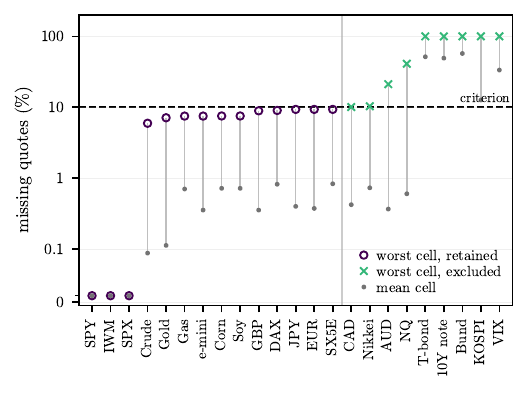}
\caption{Scope criterion, 2012--2026: fraction of missing observations in the worst cell of the observed domain
and on average over its cells, for the $23$ candidate underlyings. Those whose worst cell lies
below the $10\%$ threshold (dashed) are retained. The mean is below $1\%$ on every retained
underlying: it is the worst cell that decides.}
\label{fig:scope}
\end{figure}

Fourteen underlyings pass (Fig.~\ref{fig:scope}): six in the equity complex (the S\&P~500 index,
its e-mini future, the SPY and IWM ETFs, the Euro Stoxx~50 and the DAX), three currency pairs
(EUR/USD, GBP/USD, JPY/USD) and five commodities (gold, crude oil, natural gas, corn, soybean).
The flow increment is never missing where the snapshot one is present, so a rule on the snapshot
alone retains the same fourteen, each with its worst cell below $10\%$.

\subsection{Gridding}
\label{sec:gridding}

Listed options do not lie on a time-invariant $(\theta,j)$ grid: the maturity and the moneyness of a contract move every day (Sec.~\ref{sec:snapshot_vs_flow}), so the set of quoted $(\theta,x)$ pairs changes from date to date. To build time series
of increments at fixed nodes and pool daily moves over years, we interpolate each day onto the
fixed grid of Sec.~\ref{sec:obs_lattice} the change since the previous day of the implied
volatility of every quoted contract, with the weights of that day. Each listed expiry is first regressed onto the
strike nodes with a Gaussian kernel of width $\delta_x/2$, and the result is interpolated linearly
in time to expiry between the two listed expiries that bracket each maturity node. Where expiries are farther apart than the maturity step
(Sec.~\ref{sec:obs_lattice}), on a given date the nodes at, say, three, four and five months
on the DAX then all lie between the same two expiries and are weighted averages of the same two
smiles. A noise drawn independently for each quote comes out correlated at $0.62$ to $0.83$ between
neighbouring maturity nodes on these three, against $0.24$ to $0.60$ on the eleven others, and at
$0.37$ to $0.46$ between neighbouring strike nodes on all fourteen, whose kernels overlap.
This induced correlation fades within a few nodes: two strike nodes apart it is $0.02$ to $0.06$,
three maturity nodes apart at most $0.12$ except on the DAX ($0.23$), and six nodes apart
it is below $0.005$ on both axes.
These are not the correlations of the data, whose neighbouring nodes are correlated at $0.979$ to
$0.996$ beyond three months ($0.93$ on natural gas) and at $0.996$ to $0.998$ in strike: independent
noise per quote is at most a few percent of the variance beyond three months (ten on natural gas)
and below one percent in strike, so that the interpolation acts on a correlated field, which it
smooths, raising the correlation of neighbouring nodes.
The fits barely suffer from it. On $300$ dates drawn at random, we take the fitted kernel
\eqref{eq:bessel_main} as the true correlation between the changes of that day's quotes, all of
equal variance, compute the correlation of their interpolated changes with the weights of
Eq.~\eqref{eq:rs_increment}, which lies above the true one by $0.2$ to $1.0$ point on average,
and refit the model to the resulting matrix: on
every underlying the refit returns $R_\theta$ within $4\%$, $R_x$ within $5\%$ and the maturity
exponent of the ridge (Sec.~\ref{sec:stylized}) within $0.05$, and what it cannot absorb is $0.14$ to $0.29$
times $\Sigma$ on the DAX, corn and soybeans, at most $0.15$ on the others. In practice the
implied volatilities are European or American according to the convention of each market: each
is the volatility that reproduces the price of the option under its own exercise style.

With $w^c_{\theta,j}(t)$ the weight at the node $(\theta,j)$ on date $t$ of a listed contract $c$,
at $(\theta^c_t,x^c_t)$ on that date, the interpolated implied volatility is
$\sigma_{\theta,j}(t)=\sum_cw^c_{\theta,j}(t)\,\sigma(t,\theta^c_t,x^c_t)$, and the
increment~\eqref{eq:surface_increment} reads on the lattice
\begin{align}
\Delta\sigma_{\theta,j}(t)
:={}&\sum_cw^c_{\theta,j}(t)\,\Delta\sigma^c(t),
\label{eq:rs_increment}
\end{align}
each contract's change weighted as on date $t$.

\subsection{Estimation}
\label{sec:estimation}

For each underlying and estimation window we form the empirical $153\times153$ correlation matrix
of the daily increments \eqref{eq:rs_increment} over the grid nodes, corrected for the level
noise as in Sec.~\ref{sec:stylized}, the correlation matrix of $C_0+C_1+C_1^{\top}$ (Appendix~\ref{app:sampling_interval}). We fit the five
parameters $(\mu,\psi,\nu,\alpha,\chi)$ of \eqref{eq:iv_corr} by unweighted least squares on all
$23\,409$ entries. Each entry of $C_0$ and $C_1$ is estimated on the days on which both nodes are
quoted. Three preparations precede the correlation. First, $20$ trading days are removed, all
nodes at once, on four underlyings: three dislocations of a single market --- the negative
settlement of crude oil (20 April to 4 May 2020), the natural gas short squeeze (13 to 19
November 2018) and the sell-off of the soybean complex (17 and 18 June 2021) --- and a misprinted
IWM price on 24 December 2015, which shifts the whole surface and is reversed the next trading
day, 28 December (both days removed). On the full sample these days barely matter: without
the mask the widths $R_\theta$ and $R_x$ of Sec.~\ref{sec:results_stability} would move by $2\%$ at
most, and the error of fit $\Sigma$, defined in Eq.~\eqref{eq:sigma_def} below, would rise by
$15\%$ on crude oil and by $1\%$ at most on the other three. They matter within the window that
contains them: on crude oil in 2018--2020 they shift correlations by up to $75$ points and nearly
triple $\Sigma$; on the three others, by at most $4$ points. Market-wide shocks,
March 2020 included, are kept: they are part of what the model must describe. The other two
preparations are made within each window. Second, each node is demeaned by calendar month of the
window: the natural gas, corn and soybean surfaces follow a yearly cycle, a
seasonal drift that would otherwise enter the matrix as a persistent common move. Third, each
node is winsorized at its $2.5\%$ and $97.5\%$ quantiles over the window: an increment beyond
either quantile is set to it, so that no day is removed and the few largest increments of a node
do not dominate its correlations. The search is bounded at $\psi\ge0.05$ months, about one trading day,
$|\alpha|\le10$ and $|\chi|\le0.95$. No fit reaches the $\alpha$ or the $\chi$ bound; many stop on the $\psi$ bound, mostly on equity
indices and exchange rates.

The bound on $\psi$ is a modelling decision, not a failure of the search: as $\psi\to0$ at fixed $\kappa=\mu\psi$, the model tends to the four-parameter, scale-invariant model of Sec.~\ref{sec:logtime}. Fitted with the kernel
\eqref{eq:bessel_main} on the full sample, it does as well as the five-parameter
continuum fit on the nine underlyings whose continuum $\psi$ stops on the bound, with $\Sigma$ between $3.7\%$
lower and $0.3\%$ higher and $R_\theta$ of Eq.~\eqref{eq:R_theta} unchanged to $0.04\%$ at the median. It does
worse on the five whose $\psi$ the data resolve, $0.13$ to $8$ months: by $2$ to $12\%$, and by $69\%$ on
natural gas. At the bound only $\kappa$ is
determined, not $\mu$ and $\psi$ separately: the $\mu$ of Fig.~\ref{fig:results} is then
$\kappa/\psi$ at $\psi=0.05$, and fits are compared through $R_\theta$, which there depends on
$\kappa$ alone.

Goodness of fit is the root mean squared deviation of the residual correlation matrix about its
own mean,
\begin{align}
\Sigma^2:=\frac{1}{n^2}\sum_{i,j}
\left(E_{ij}-\bar{E}\right)^2,
\qquad
E:=\rho^{\rm model}-\rho^{\rm emp},
\label{eq:sigma_def}
\end{align}
with $n=153$, in percentage points. The mean residual $\bar E$ it leaves out, a common shift of
all correlations, is small: $|\bar E|$ is $0.09\,\Sigma$ at the median of the $84$ fits and
$0.22\,\Sigma$ at most, so that counting it would raise $\Sigma$ by $2.4\%$ at most. $\Sigma$ is read
against two scales. The first is the spread of the data, the standard deviation of the empirical
correlations off the diagonal. The second is the sampling noise of the empirical matrix, measured
on the data alone by a block bootstrap, on the same increments as the fit (mask, demeaning and
winsorization included). A resample draws as many calendar months as the window has, with
replacement, keeping the days of each month together, and $C_b$ is its matrix; the noise is the standard deviation of the off-diagonal entries of $C_b-\bar C$ about
their own mean, as in \eqref{eq:sigma_def}, averaged in quadrature over $200$ resamples, $\bar C$
being their mean. A model exact up to sampling would have $\Sigma$ close to that noise.

We estimate on the full sample 2012--2026 and on the five three-year windows that partition it,
2012--2014, 2015--2017, 2018--2020, 2021--2023 and 2024--2026, each made of whole calendar years, the last ending on 2 December 2026.
Every underlying has usable quotes on every window, so the design has $14\times6=84$ fits,
each independent, with no pooling and no shared parameters. Three years is about
the shortest window on which a $153\times153$ correlation matrix is worth estimating.
\section{Results}
\label{sec:results}

\subsection{Anti-diagonal profiles}
\label{sec:results_antidiag}

We now plot the anti-diagonals of Sec.~\ref{sec:stylized} in full, rather than only their
curvature at the centre. With $s$ the sum of the two lattice coordinates, the maturity sections
at fixed strike are $\{(\theta,\theta'):\theta+\theta'=s\}$ and the moneyness sections at fixed
maturity $\{(j,j'):j+j'=s\}$. Along a section the separation sweeps its whole range, zero at the
centre and maximal at the two ends, so a single curve traces the kernel \eqref{eq:bessel_main}
against separation around a fixed point of the diagonal.

Each section is symmetric about its own centre by construction, so the asymmetry of the surface
appears only \emph{between} sections centred at different points of the diagonal, at shorter or
longer maturities (lower or higher strikes). An inset in each panel therefore shows the two
neighbouring sections whose sum $s$ is two lattice units above and below that of the central one,
so that their centres lie one node on either side of it along the diagonal: $x+x'=+0.2$ and
$-0.2$ in moneyness, $\theta+\theta'=12$ and $8$ months in maturity; both are re-indexed from
zero so that they superpose on a common relative axis. Under a translation-invariant kernel
the two inset curves would coincide; their gap is the non-stationarity the theory must account
for.

\begin{figure*}[t]
\centering
\includegraphics[width=\linewidth]{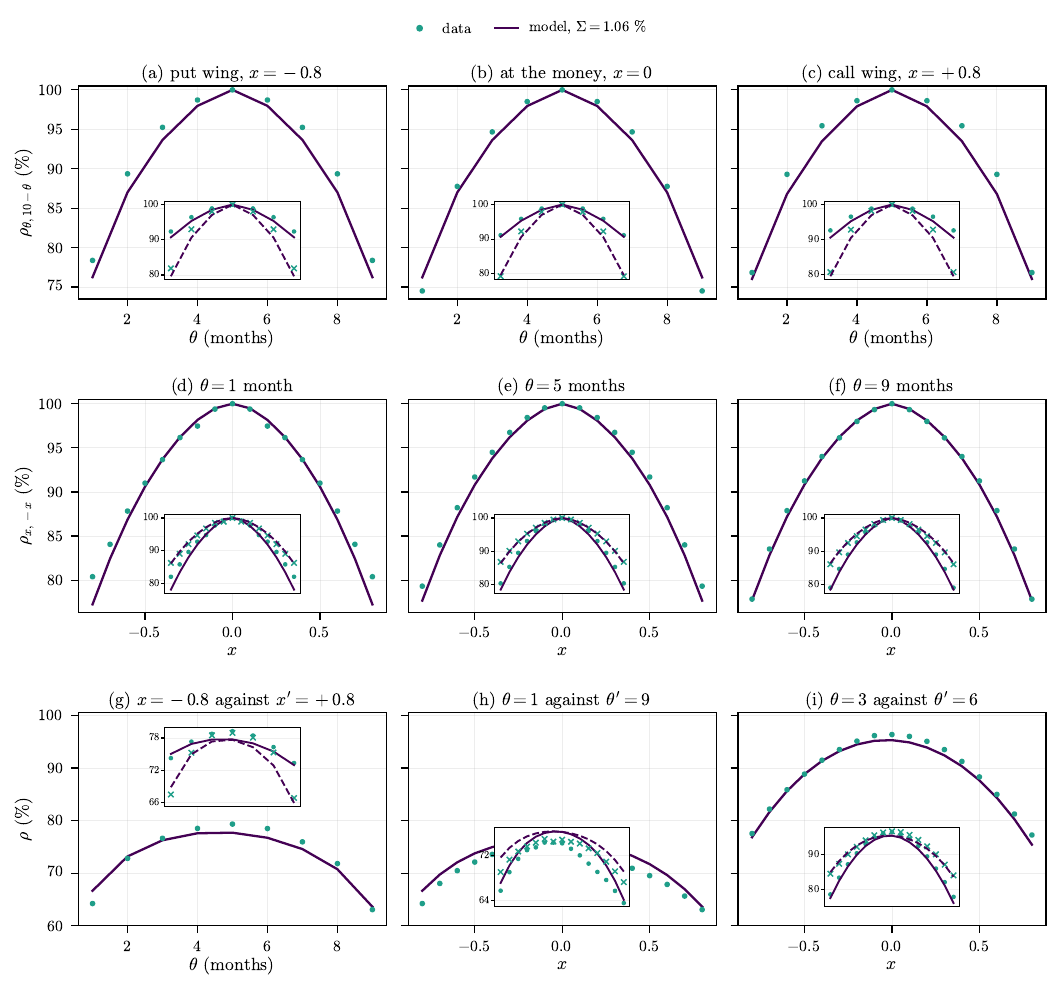}
\caption{Anti-diagonal sections of the correlation matrix, S\&P~500 index, 2012--2026. Top row:
maturity sections $\rho\bigl((\theta,x),(\theta',x)\bigr)$ with $\theta+\theta'=10$ months, on the
lower-strike wing, at the money and on the higher-strike wing. Middle row: moneyness sections
$\rho\bigl((\theta,x),(\theta,x')\bigr)$ with $x+x'=0$, at short, central and long maturity.
Bottom row: mixed sections, whose two legs differ in both maturity and strike,
$\rho\bigl((\theta,x),(\theta',x')\bigr)$ with $\theta+\theta'=10$ at $(x,x')=(-0.8,+0.8)$, and
with $x+x'=0$ at $(\theta,\theta')=(1,9)$ and $(3,6)$; unlike the six above, they are not
symmetric about their centre. Correlations in per cent; each ordinate is named after its
anti-diagonal. Model: Eq.~\eqref{eq:iv_corr}, five parameters for the whole matrix; $\Sigma$ is
its typical error over the whole surface. Insets: the two neighbouring sections, centred one node on
either side of the main one along the diagonal, $\theta+\theta'=12$ and $8$ months in (a)--(c)
and (g), $x+x'=\pm0.2$ in (d)--(f), (h) and (i), aligned on their first point so that they
superpose; solid line (model) and dots (data) for $12$ months or $+0.2$, dashed line and crosses
for $8$ months or $-0.2$. Their separation measures the departure from translation invariance.}
\label{fig:antidiag_showcase}
\end{figure*}

\begin{figure*}[p]
\centering
\includegraphics[width=\linewidth]{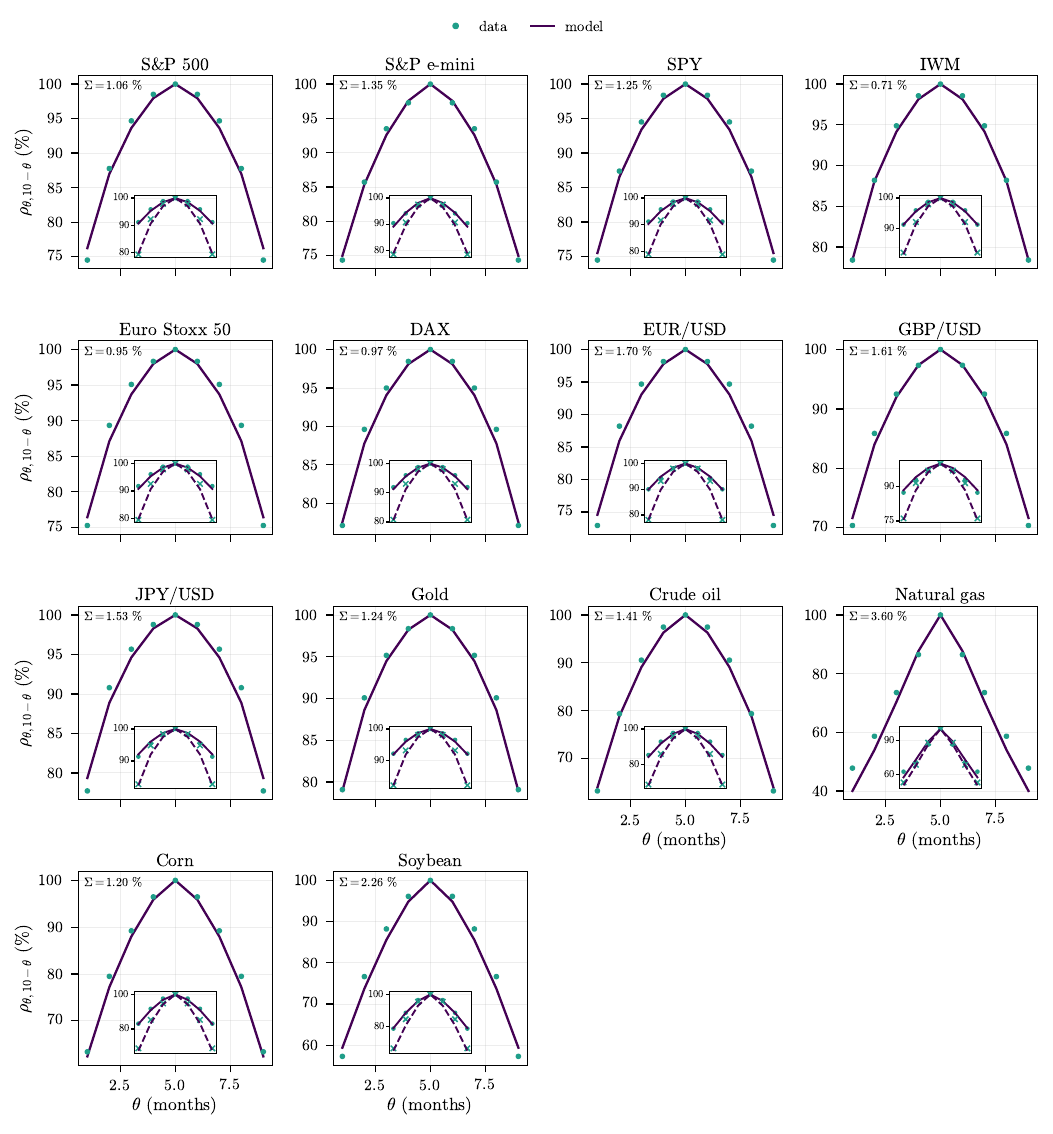}
\caption{Maturity anti-diagonals at the money, $\rho\bigl((\theta,0),(\theta',0)\bigr)$ with
$\theta+\theta'=10$, for the fourteen underlyings over 2012--2026; insets as in
Fig.~\ref{fig:antidiag_showcase}, sections $\theta+\theta'=12$ and $8$. The abscissa is the
maturity of the first leg: the centre of each panel is the diagonal $\theta=\theta'=5$, the ends
the extreme pair $(1,9)$. Each panel is autoscaled and gives the typical error $\Sigma$ over the
whole surface.}
\label{fig:antidiag_theta}
\end{figure*}

\begin{figure*}[p]
\centering
\includegraphics[width=\linewidth]{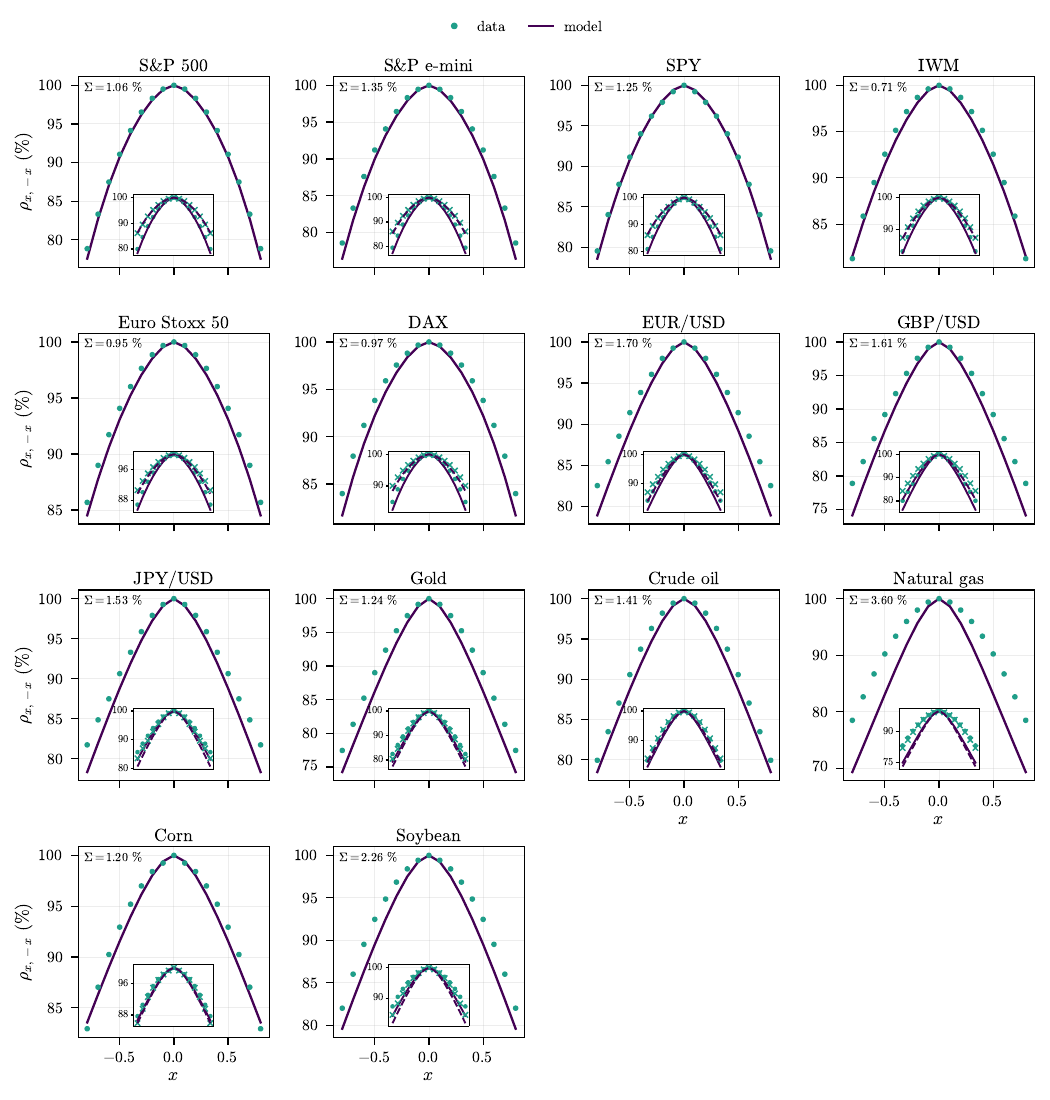}
\caption{Moneyness anti-diagonals at $\theta=3$ months, $\rho\bigl((3,x),(3,x')\bigr)$ with
$x+x'=0$; underlyings and conventions as in Fig.~\ref{fig:antidiag_theta}, insets the sections
$x+x'=\pm0.2$.}
\label{fig:antidiag_x}
\end{figure*}

Figure~\ref{fig:antidiag_showcase} shows nine sections of the S\&P~500 index, and
Figs.~\ref{fig:antidiag_theta} and \ref{fig:antidiag_x} the central section of each direction
for all fourteen underlyings. The decorrelation to be explained is large: at the money the extreme maturity pair $(1,9)$ is
correlated at $70$ to $78\%$ on the equity indices and the currency pairs, and down to $48\%$ on
natural gas. The insets
confirm on whole sections the two non-stationarities of Secs.~\ref{sec:logtime}
and~\ref{sec:logmoneyness}: with no parameter tuned to it, the model reproduces the sign of the
gap between the two inset sections on all fourteen underlyings in both directions. What the
model misses is small: in maturity the data stay above it at intermediate separations, on both
wings [Fig.~\ref{fig:antidiag_showcase}(a) and (c)]; in moneyness the misfit falls with maturity,
from $0.026$ to $0.012$ rms over the fourteen between one and nine months.

The mixed sections of the bottom row are those the cross term acts on; a model with $\chi=0$
makes each of them symmetric [Eq.~\eqref{eq:bessel_main}]. On the S\&P~500 their asymmetry is
small: the pairs whose shorter maturity sits on the lower strike exceed the mirror pairs by
$0.4$ to $1.9$ percentage points on average in panels~(g)--(i), and by $1.0$ to $2.0$ in the model,
whose $\chi$ is $+0.08$.

\subsection{Parameters, errors, and their stability}
\label{sec:results_stability}

\begin{figure*}[t]
\centering
\includegraphics[width=\linewidth]{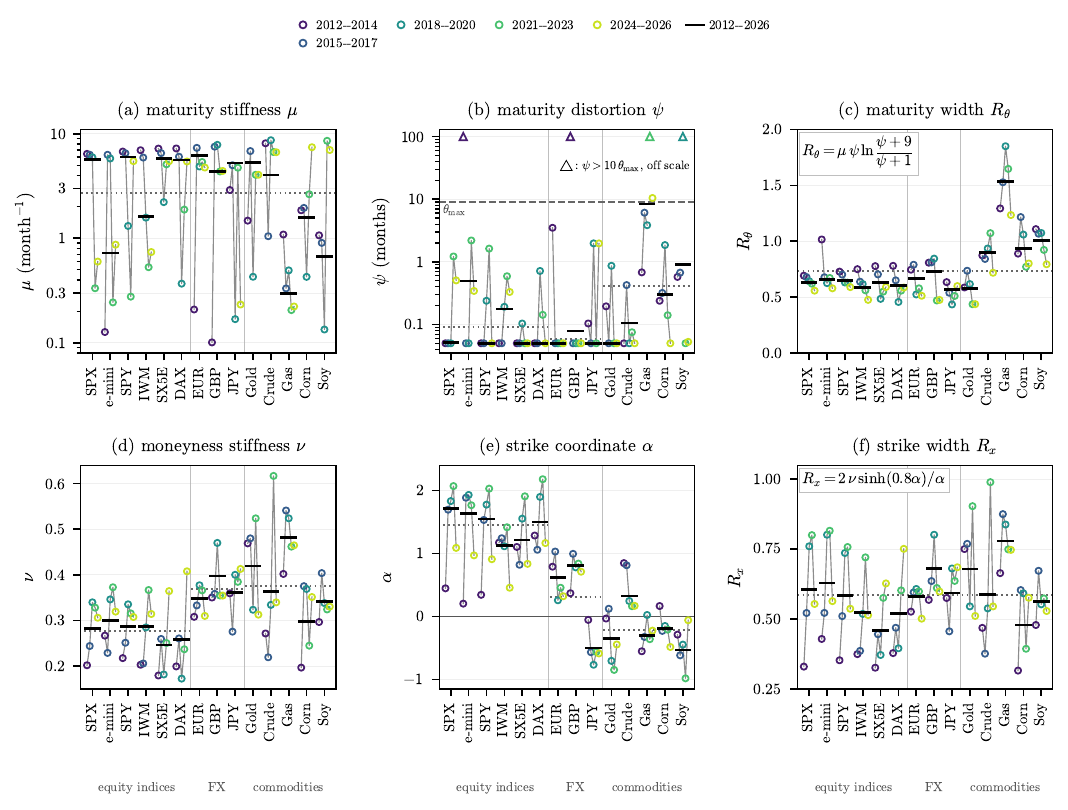}
\caption{Four of the five fitted parameters of the reference model \eqref{eq:iv_corr} and the
two widths they combine into, for the fourteen underlyings; top row the maturity direction, bottom
row the strike direction. The cross term $\chi$ is in Fig.~\ref{fig:chi}. Abscissa: the
underlying, with the labels of Fig.~\ref{fig:scope}, grouped by asset class. Coloured markers: the five disjoint three-year windows in
chronological order, so that a column reads as a short time series; black bar: the full-sample
fit; triangles in (b): $\psi>10\,\theta_{\max}$, off scale. Dotted lines: geometric mean of the
full-sample fits, over the fourteen in (a), (c), (f) and per class in (b), (d), (e)
(arithmetic in (e), where $\alpha$ changes sign); solid line:
$\alpha=0$ in (e), the log-moneyness. The width $R$ of an axis is that of the observed domain along it,
in correlation lengths, and measures how decorrelated the two ends of that axis are: their
correlation is close to $R\,K_1(R)$ [Eq.~\eqref{eq:app_rho_continuum}], $0.94$ at $R=0.25$,
$0.60$ at $R=1$, $0.28$ at $R=2$. The error of fit is in Fig.~\ref{fig:results_error}.}
\label{fig:results}
\end{figure*}

\begin{figure}[t]
\centering
\includegraphics[width=\linewidth]{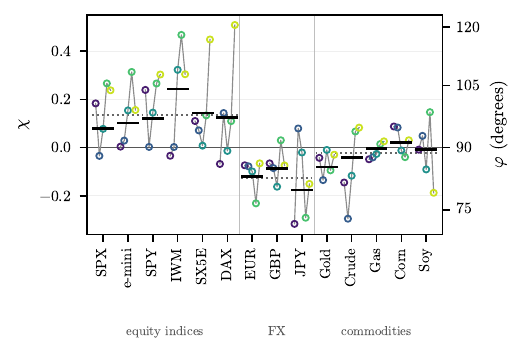}
\caption{The cross term $\chi$ of the reference fit, with the conventions of
Fig.~\ref{fig:results}: abscissa the underlying, coloured markers the five three-year windows in
chronological order, black bar the full-sample fit. Dotted lines: arithmetic mean of the
full-sample fits per class; solid line: $\chi=0$, perpendicular axes. Right axis: the angle
$\varphi=\arccos(-\chi)$ between the two axes, in degrees.}
\label{fig:chi}
\end{figure}

\begin{figure}[t]
\centering
\includegraphics[width=\linewidth]{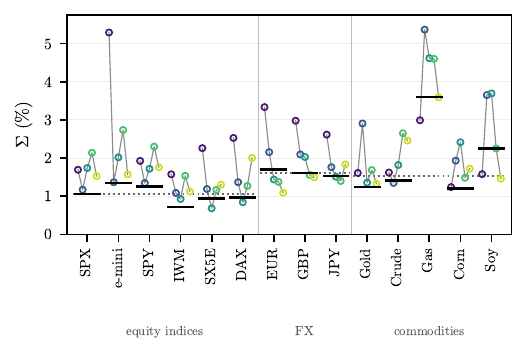}
\caption{Typical error $\Sigma$ of the reference fit, with the conventions of
Fig.~\ref{fig:results}: abscissa the underlying, coloured markers the five three-year windows in
chronological order, black bar the full-sample fit.
Dotted lines: arithmetic mean of the full-sample fits per class, natural gas excluded from the
commodities.}
\label{fig:results_error}
\end{figure}

Figures~\ref{fig:results} and~\ref{fig:chi} gather the five fitted parameters and the two widths they combine
into, for the fourteen underlyings, over the full sample and the five windows. The
cross-sectional question is read across the columns, the temporal one along each column.
Natural gas stays in the figures but is left out of the statistics below. It is the one surface
the model does not describe: its error of fit is $3.6\%$, against at most $2.3\%$ on the other
thirteen (Fig.~\ref{fig:results_error}), its seasonal term structure sends $\psi$ to $8$ months,
and its $\nu$ and $R_\theta$ lie above the range of the thirteen. In a cross-section of
fourteen, that one point would set the variance; its fits are discussed in their own right
below.

\paragraph{In maturity the data fix a width, not $\mu$ and $\psi$.} For $\theta\gg\psi$ the
operator depends on the pair only through $\kappa=\mu\psi$ (Sec.~\ref{sec:logtime}), so $\mu$ and
$\psi$ are sloppy: they slide along a valley of the fit, and across the six fits of each
underlying $\log\mu$ and $\log\psi$ are correlated at $-0.72$. What the data fix is the \emph{maturity width},
the span of the observed maturities in correlation lengths of the field,
\begin{equation}
R_\theta = \mu\,[z(\theta_{\max})-z(\theta_{\min})]
= \mu\psi\log\frac{\psi+\theta_{\max}}{\psi+\theta_{\min}},
\label{eq:R_theta}
\end{equation}
with $\theta_{\min}=1$ and $\theta_{\max}=9$ months. Unlike $\kappa$ it stays finite as
$\psi\to\infty$, tending to $(\theta_{\max}-\theta_{\min})\mu$, so no fit is discarded; unlike
$\mu$ it is stable in time, with a temporal dispersion of $17\%$ at the median against $67\%$.
Across the thirteen it varies by a factor of $1.8$ only [panel~(c)], the asset class accounting
for half of the cross-sectional variance of $\log R_\theta$. On every surface the nine observed months span between half a correlation length
and one, and the short and long ends partly decouple.

\paragraph{$\psi$ is the scale of the psychological time.} On thirteen of the fourteen full-sample fits
and on $56$ of the $70$ windows $\psi$ is below the first observed maturity, at its bound on
more than half of them: over the observed maturities, equal ratios of maturities are then equal
distances (Sec.~\ref{sec:logtime}). A large $\psi$ would mean the opposite, the absence of a psychological time: at
$\psi\gg\theta_{\max}$, $z$ is linear in $\theta$, and neighbouring maturities decorrelate by the
same amount at the short end and at the long end. This happens on five of the $70$ windows,
where $\psi$ exceeds ten months, two of them on natural gas. On natural gas the cause is
seasonality. The calendar month of delivery matters for this underlying even six months ahead: a
winter month and a spring month remain different contracts however far away both are, so that
the time that separates two maturities is the physical calendar of deliveries, which a logarithm
does not compress. The largest contribution comes from the first half of March, the boundary between the last
winter contract and the first of the injection season: on the days on which a pair of
neighbouring nodes straddles it, that pair decorrelates about two and a half times as much as on the
others. Fitted to the January and February increments alone, which see no such boundary inside
the grid, natural gas returns to $\psi=0.1$ months on the full sample and to $\psi<0.5$ months on
three of the five windows, and its error falls from $3.6$ to $2.8\%$. Of the
other windows with a large $\psi$, soybean in 2018--2020 plausibly shares this reading, through
the crop calendar of its contracts; on the e-mini and GBP/USD in 2012--2014 we find no
dated transition that accounts for it.

\paragraph{The strike direction is less sloppy.} $\nu$ and $\alpha$ are not traded against each
other as $\mu$ and $\psi$ are: across the six fits of each underlying $\log\nu$ and $\alpha$ are
uncorrelated ($-0.05$). Each is pinned by a different feature of the data: $\alpha$ by the
asymmetry between the two wings, which follows the skew (Sec.~\ref{sec:logmoneyness}), and $\nu$
by the level of correlation across strikes. Panel~(e) shows $\alpha$ on a linear axis, since its
sign indicates which wing the coordinate stretches. It lies between $+1.13$ and $+1.71$ on the six
equity instruments and within $0.81$ of zero on the eight currencies and commodities, and its sign is
constant across the five windows on eleven of the fourteen underlyings. $\nu$ [panel~(d)] varies
by a factor of $1.70$ across the thirteen, the asset class accounting for $70\%$ of the variance
of $\log\nu$, the equity surfaces being the softest; adjacent windows differ by $26\%$ at the
median. Panel~(f) closes the second row as panel~(c) closes the first, with the
\emph{strike width}, the span of the observed strikes in correlation lengths,
\begin{equation}
R_x = \nu\,[\,y(x_{\max})-y(x_{\min})\,] = 2\,\nu\,\frac{\sinh(0.8\alpha)}{\alpha},
\label{eq:R_x}
\end{equation}
over the observed strikes $x\in[-0.8,0.8]$, even in $\alpha$ and equal to $1.6\,\nu$ at
$\alpha=0$. $R_x$ depends even less on the class: it varies by a factor of $1.5$ across the thirteen, with a
temporal dispersion of $25\%$ at the median, and the geometric means of the classes differ by $12\%$
at most, against $33\%$ for $R_\theta$. The class enters $\nu$ and $\alpha$ separately and
balances in the product: on the equity surfaces the correlation length in strike is about a
third longer at the money, $\nu$ being smaller, but three times shorter at $x=0.8$ than at the
money, $\alpha\simeq1.5$. A typical surface is thus about $0.6$ correlation length wide in
strike, whatever its class, and the classes differ chiefly in maturity.

\paragraph{The two axes are close to perpendicular.} Figure~\ref{fig:chi} shows the cross term
$\chi$ and the angle $\varphi$ between the lines of constant maturity and of constant strike. On
the full sample $\chi$ lies between $-0.18$ and $+0.24$, so $\varphi$ between $80^\circ$ and
$104^\circ$. Its sign follows the class, positive on the equity instruments, negative on the
currencies, gold and crude oil, and close to zero on natural gas and the grains, and $56$ of
the $70$ windows share that of their full-sample fit, but its size moves as much in time as
across underlyings: its dispersion across the five windows of one underlying, $0.12$ at the
median, is that across the thirteen full-sample fits, $0.12$. Across the thirteen it is
correlated with $\alpha$ at $+0.69$, through the class only: within a class the correlation is
$-0.02$, so the cross term does not duplicate the strike coordinate. We treat $\chi$ as a
measured parameter of the field.

\paragraph{After 2020 the two directions drift apart.} $R_\theta$ is smaller over 2021--2026 than
over 2012--2020 on twelve of the thirteen underlyings, by about a sixth at the median: the
maturities move more together. On the six equity instruments $R_x$ instead grows, by $20$ to $63\%$.
A reading consistent with both, which our data cannot test, is more arbitrage across maturities
together with a more segmented demand between the two wings.

\paragraph{The error.} Over the full sample (Fig.~\ref{fig:results_error}) $\Sigma$ averages
$1.49\%$ over the fourteen underlyings ($1.32\%$ without natural gas): $1.0\%$ on the six equity
indices and ETFs, $1.6\%$ on the currencies and $1.5\%$ on the commodities other than natural gas. On
the three-year windows it is higher, $2.02\%$ on average ($1.85\%$ without natural gas), and above
the full-sample value on all fourteen underlyings, by about $40\%$ at the median, as
expected from a matrix estimated on five times fewer days.

The sampling noise of Sec.~\ref{sec:estimation} accounts for that rise. On the windows the fits are
at the noise: at the median of the $70$ window fits, $\Sigma$ is $1.01$ times the noise. Over the
full sample, whose noise is about half as large, $\Sigma$ is only $1.59$ times above it at the
median: $1.4$ on the equity underlyings, $1.5$ on the commodities but natural gas, and $2.1$ on the
exchange rates and on natural gas.

One residual misfit remains on the windows: natural gas, on every window,
with a residual spread over the whole surface rather than concentrated in a wing. One other
window exceeds $4\%$, the e-mini in 2012--2014, where $\psi$ also runs off scale. Apart
from them, a five-parameter model reproduces $11\,628$ distinct correlations to a couple of per
cent, with the same functional form on the thirteen other underlyings, across three asset
classes.

\paragraph{Without the level mode.} The level mode of Fig.~\ref{fig:modes_spectrum} could hide a poorer fit of the rest. Removing each day the component of
the increments on a fixed vector $v$ replaces the correlation matrix $C$ exactly by that of the
projected increments, ${\rm normalize}(PCP)$, with $P=I-vv^\top$ and
${\rm normalize}(A)_{ij}=A_{ij}/\sqrt{A_{ii}A_{jj}}$; the model matrix is projected in the same
way. We take for $v$ the first eigenvector of the data, and refit the model on the
projected matrix. Its correlations spread much more than those of the full matrix, with a
standard deviation of $0.5$ against $0.08$, so we compare $\Sigma$ with that standard deviation.
At the median over the fourteen full-sample fits, $\Sigma=1.3\%$ on the full matrix, $0.16$ times
the standard deviation of its correlations, and $\Sigma=7.5\%$ without the level mode, $0.14$
times; on the three-year windows the two ratios are $0.21$ and $0.17$. In relative terms, the
model thus describes the non-trivial part as well as the whole, and with parameters of the same order at
the median: $R_\theta$ is multiplied by $0.78$ and $R_x$ by $0.87$, $\alpha$ moves by $-0.03$ and
$\chi$ by less than $0.01$, although on a given underlying the two widths move together, by a factor
between $0.53$ and $2.1$. At the parameters fitted to the full matrix, without refit, $\Sigma$ on the projected
matrix is $9.0\%$, $0.17$ times the standard deviation.

\subsection{Two constants, up to sampling noise}
\label{sec:limitation}

\begin{figure*}[t]
\centering
\includegraphics[width=\linewidth]{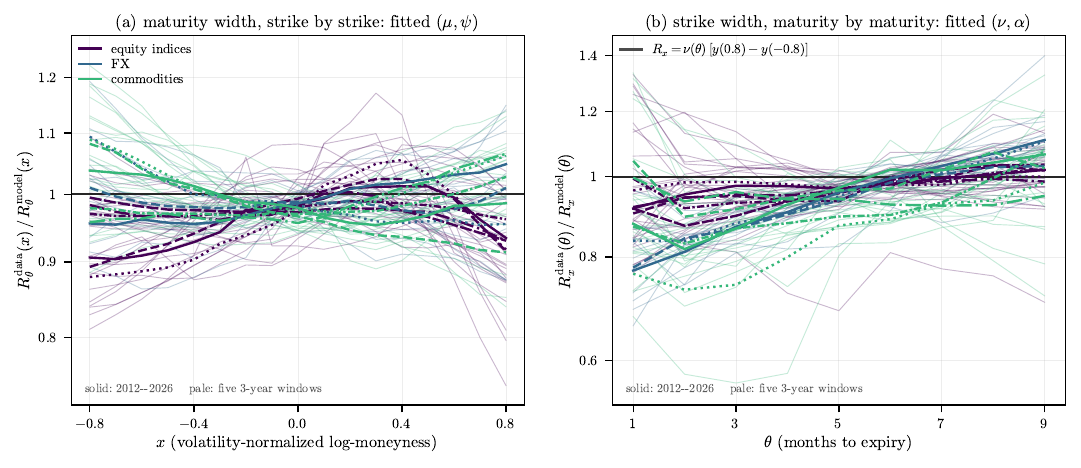}
\caption{Observed domain in correlation lengths, fitted one column or one row at a time and
divided by the reference model's prediction (Sec.~\ref{sec:limitation}): the model is the flat
line at $1$. The larger the width, the more the surface decorrelates across the domain.
(a) Maturity width $R_\theta(x)$, across the nine maturities at each strike. (b) Strike width
$R_x(\theta)$, across the seventeen strikes at each maturity. Solid: the full sample 2012--2026;
pale: the five three-year windows, each divided by its own window's model. Each panel has its
own logarithmic ordinate.}
\label{fig:single_axis}
\end{figure*}

\begin{figure*}[t]
\centering
\includegraphics[width=\linewidth]{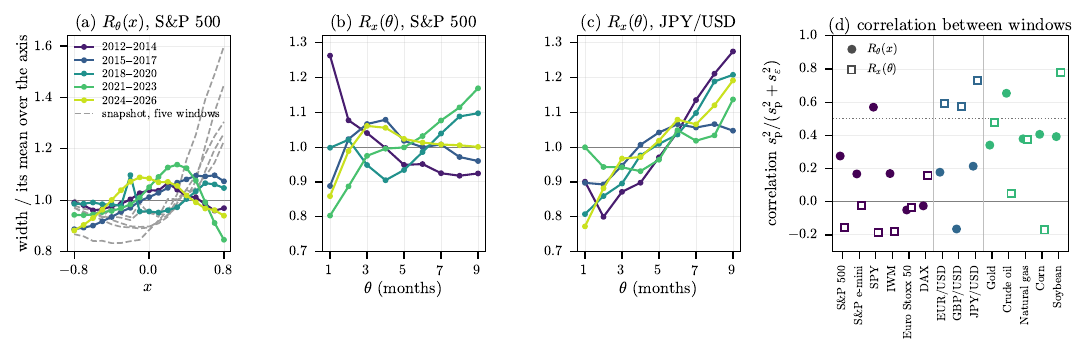}
\caption{Single-axis widths of Fig.~\ref{fig:single_axis} on the five three-year windows, each
divided by its mean over its axis. (a) $R_\theta(x)$ on the S\&P~500, with the snapshot increments
of Appendix~\ref{app:spot_vs_option_flow_snapshot} in grey; (b) $R_x(\theta)$ on the S\&P~500;
(c) $R_x(\theta)$ on JPY/USD. (d) Correlation $s_{\rm p}^2/(s_{\rm p}^2+s_\varepsilon^2)$ between the
profiles of two different windows, pooled over the nodes and the pairs of windows: $0$ for pure
noise, $1$ for a profile that every window repeats.}
\label{fig:profile_noise}
\end{figure*}

Every result above rests on a single set of parameters ($\mu,\psi,\nu,\alpha,\chi$) for the
whole surface.
This assumption makes the field homogeneous in $(z,y)$ and gives the closed form
\eqref{eq:bessel_main}. We close by testing it.

It suffices to switch one axis off. Keeping a single strike and setting $\nu=10^6$ removes strike diffusion: the
fit sees one column of maturities at a time and returns a $(\mu,\psi)$ \emph{per strike}. Keeping
a single maturity and setting $\mu=10^6$ removes maturity diffusion and returns a $(\nu,\alpha)$ \emph{per
maturity}. The metric parameter of the switched-off axis, $\alpha$ in the first case and $\psi$
in the second, is then inert, so both are two-parameter fits, both to the empirical
correlations, not to the model's output. A single column or row holds no mixed pair, so $\chi$
plays no part in either. The quantities to compare are the widths of
Eqs.~\eqref{eq:R_theta} and~\eqref{eq:R_x}, each read along the axis it does \emph{not} belong
to: $R_\theta(x)$, with $\mu$ fitted strike by strike, and $R_x(\theta)$, with $\nu$ and $\alpha$
fitted maturity by maturity. Their medians are $0.95$ and $0.88$, above the two-dimensional
widths because a single column or row decorrelates with the one-dimensional kernel
$(1+R)e^{-R}$, which falls more slowly than $R\,K_1(R)$: at equal end-to-end correlation they are
the widths $0.65$ and $0.59$, the medians of the full-sample fits. The observed domain is thus of order
one correlation length in each direction, so a variation of a few tens of per cent in either
stiffness is visible.

Figure~\ref{fig:single_axis} plots each divided by the reference model's prediction, the same
single-axis fit run on the fitted model's correlations. Both predictions are flat in the
continuum, where the kernel \eqref{eq:bessel_main} depends on $\Delta z$ alone at equal strike
and on $\Delta y$ alone at equal maturity; on the lattice, the non-uniform steps and the finite
buffers leave a variation of at most $1\%$ along the strike axis and $1.5\%$ along the maturity
axis (Appendix~\ref{app:production_lattice}). The measured widths vary more, by $11\%$ between
the extremes of $R_\theta(x)$ and $18\%$ of $R_x(\theta)$ at the median, so that the ratios are
close to the measured profiles themselves.

Most of this variation is sampling noise (Fig.~\ref{fig:profile_noise}). A profile of the
surface recurs on each of the five three-year windows; a sampling noise changes from one window
to the next. On window $b$, let $\ell_b(i)$ be the logarithm of the width at node $i$ of the
axis minus its mean over the axis, and write $\ell_b(i)=p(i)+\varepsilon_b(i)$, with $p$ the
profile common to the windows and $\varepsilon_b$ a noise independent from one window to the
next. Over the nodes, the covariance of two different windows keeps only the profile and the
variance of one window adds the noise:
\begin{equation*}
s_{\rm p}^2:=\bigl\langle\ell_b(i)\,\ell_{b'}(i)\bigr\rangle_{i,\,b\neq b'},\qquad
s_{\rm p}^2+s_\varepsilon^2:=\bigl\langle\ell_b(i)^2\bigr\rangle_{i,\,b},
\end{equation*}
averaged over the ten pairs and the five windows. Their ratio
$s_{\rm p}^2/(s_{\rm p}^2+s_\varepsilon^2)$ is the correlation between the profiles of two
windows: $0$ for pure noise, $1$ for a profile that every window repeats, negative values being
sampling noise.

For the maturity width $R_\theta(x)$, $s_{\rm p}=2.7\%$ and $s_\varepsilon=4.4\%$ at the median
[panel~(a)]: the noise exceeds the profile, and the correlation is below one half on twelve of the
fourteen underlyings [panel~(d)]. The test does find a profile where there is one. The snapshot
increments of Appendix~\ref{app:spot_vs_option_flow_snapshot}, on the same data and lattice,
carry $\mathcal{R}$ rather than $\mathcal{R}-1$ times the forward's move. Their noise is about the
same, $s_\varepsilon=4.6\%$, but their profile is as large, $s_{\rm p}=4.6\%$ [grey in panel~(a)], and
the correlation exceeds one half on seven underlyings. For the strike width $R_x(\theta)$,
$s_{\rm p}=3.0\%$ against $s_\varepsilon=7.8\%$ [panel~(b)]. What the windows share is a mild rise
with maturity: $R_x$ is larger at nine months than at one on $53$ of the $70$ windows, by $11\%$ at
the median over the full sample. It dominates the profile only on the three currency pairs and
soybeans, the underlyings whose correlation exceeds one half: there it rises on $19$ of their $20$
windows [panel~(c)].

\clearpage
\section{Conclusion}
\label{sec:conclusion}

This paper models the daily evolution of the option surface as a whole, extending the classical
principal-component analyses \citep{ContDaFonseca-2002,FenglerEtAl-2003,Gatheral-2008}, through
the correlation between the moves of any two of its nodes. Unlike a factor model,
HJM \citep{HeathEtAl-1992} on the yield curve or a stochastic-volatility model
\citep{Heston-1993} on options, the field leaves no direction of the surface without risk: its
covariance has full rank. A stiff Gaussian field on
the (maturity, moneyness) surface, driven by white noise and read at stationarity, reproduces the
entire $153\times153$ correlation matrix --- $11\,628$ distinct pairs --- of fourteen liquid
underlyings over 2012--2026 with five parameters and a typical error of $1.5\%$ ($1.3\%$ without
natural gas). The same five numbers reproduce the three stylized facts of
Sec.~\ref{sec:stylized}, none of which is targeted: a surface that moves as one piece, with the
principal modes of an elastic membrane, the first three of the model overlapping those of the
data by more than $0.98$; eigenvalues that fall as a power law of their rank, on average as $r^{-2.3}$
in the model against $r^{-2.4}$ in the data, though the slope varies across underlyings in the
data (standard deviation $0.40$) and hardly in the model ($0.06$); and a diagonal ridge whose sharpness is a power law of
maturity and of strike, with an exponent of $-1.84$ against $-1.99$ along maturity and a slope of
$2.73$ against $1.95$ along strike on the S\&P~500 index, model and data being correlated at
$0.77$ and $0.99$ across the fourteen underlyings on the two axes.

Seen from a distance, the model is a statement about geometry. The field is isotropic and
translation invariant on a plane, and maturity and strike are oblique curvilinear coordinates on
that plane, as polar coordinates are on an ordinary one. The operator $\mathcal{P}$ of
Eq.~\eqref{eq:P_general} is the Laplacian of the plane written in $(\theta,x)$, the
Laplace--Beltrami operator of the metric
${\rm d}s^2=\mu^2(1+\theta/\psi)^{-2}{\rm d}\theta^2
-2\chi\mu\nu(1+\theta/\psi)^{-1}e^{\alpha x}{\rm d}\theta\,{\rm d}x+\nu^2e^{2\alpha x}{\rm d}x^2$,
and the factors of Eq.~\eqref{eq:eta_jacobian_full} are the inverse of its area element. Two parameters, $\psi$
and $\alpha$, fix the coordinates, two, $\mu$ and $\nu$, the scales, and $\chi$ the angle at
which the coordinate lines cross, within $15^\circ$ of a right angle on every full-sample fit.
The correlation of two nodes
then depends only on their distance in the plane [Eq.~\eqref{eq:bessel_main}], and the power
laws of the ridge are the curvilinear coordinates seen from $\theta$ and $x$.

The three modelling choices of the introduction do most of the work. First, the field describes
implied volatilities rather than prices, free of the deterministic dependence of a price on its
maturity and strike. Second, it lives on a grid fixed in maturity, as the forward curve is read
at fixed tenors, and in volatility-normalized log-moneyness; this makes the surface a stationary
medium on a fixed domain. Its increments follow the listed contracts, which
keeps out most of the move of the forward read through the skew, three quarters of the daily
change at a fixed node at the money of the equity surfaces (Sec.~\ref{sec:snapshot_vs_flow}).
Third, and this is the
departure from the field models of the forward curve
\citep{BaaquieBouchaud-2004,LeCozEtAl-2024,LeCozBouchaud-2024a}, the field carries \emph{no}
boundary condition at the short end (Sec.~\ref{sec:free_boundary}): on a forward curve the short
end is the spot rate and pinning it is structural, whereas the volatility surface has no such
anchor, its loading profile is not identifiable, and a closure would not remain on the maturity
axis (Appendix~\ref{app:bc_breaks_x}).

The dynamics settles a question left open on the forward curve. The cusp at zero separation that
first called for a fourth derivative in the action \citep{BaaquieBouchaud-2004} is that of the
equal-time kernel $\mathcal{L}^{-1}$. Daily increments integrate the field over the day and have
the kernel $\mathcal{L}^{-2}$, $(1+r)e^{-r}$ on a line and $R\,K_1(R)$ on the plane, with zero
slope at the origin: the fourth derivative is that of $\mathcal{L}^2$, generated by the
aggregation with no parameter of its own (Sec.~\ref{sec:dynamics}).

The fitted parameters are, above all, stable, provided they are read through the widths
$R_\theta$ and $R_x$ rather than one at a time. Within an underlying their dispersion across
three-year windows is $17$ and $25\%$ at the median, that of $R_\theta$ about four times smaller
than that of $\mu$. Across underlyings, natural gas left aside, they vary by a
factor of $1.8$ and $1.5$ only. The asset class accounts for half of the cross-sectional variance
of $\log R_\theta$ and for $70\%$ of that of the moneyness stiffness, but hardly for the strike
width $R_x$, $12\%$ at most between classes. Stable is not
constant: after 2020 the maturity width falls on most surfaces, whose maturities move more
together, and the strike width grows on the equity surfaces, whose two wings move less together.
The exceptions have a reading: on natural gas, whose seasonality leaves no
psychological time, $\psi$ reaches eight months on the full sample and exceeds ten months on two of its
three-year windows, and the maturity structure becomes linear
rather than logarithmic in $\theta$.

Over three-year windows the error of fit is at the sampling noise, and over the full sample, whose
noise is half as large, only $1.6$ times above it at the median. The two stiffnesses are held constant over the surface, and within three-year windows
the data do not ask for more: the profile of each width along the axis it does not control changes
from one window to the next, but for a rise of
the strike width with maturity, $11\%$ at the median and dominant only on the currencies and
soybeans (Sec.~\ref{sec:limitation}).

The asymmetry of the ridge in strike is a success of geometry rather than of an added term. No
field stationary in the strike variable can make the curvature rise exponentially across the
observed strikes; the deformed coordinate of Eq.~\eqref{eq:y_strike} does it with a single parameter,
$\alpha$. Its sign is that of the skew: the more rigid wing is the one toward which the smile
rises, so that $\alpha$ is large and positive on the equity indices, where the leverage effect is
strongest, and small, of either sign, on currencies and commodities. Little of the asymmetry on
the equity indices, about an eighth, follows from the proportionality of volatility changes to the
level of the smile; the rest is a roughness that grows toward the calls (Sec.~\ref{sec:stylized}),
whose origin remains open.

Two extensions of the same field are natural. The first is in time: below the daily horizon the
tensor acquires a frequency dependence, the Epps effect \citep{Epps-1979}, of
which the stationary state of this paper would be the low-frequency limit. The second is in the
observable: written on option \emph{prices} rather than implied volatilities, the field acquires
at the short end the boundary condition the volatility surface lacks, the expiring payoff
pinning the profile at $\theta=0$.

\begin{acknowledgments}
We thank Matteo Smerlak for fruitful discussions.
\end{acknowledgments}

\bibliographystyle{apsrev4-2}
\bibliography{references}

\newpage
\appendix

\section{Table of notations}
\label{app:notations}

Table~\ref{tab:notations} lists the symbols of the paper, grouped by role, with the equation or
section that defines each.

\begin{table*}[t]
\caption{Notations, grouped by role, with the equation or section that defines each.}
\label{tab:notations}
\footnotesize
\begin{ruledtabular}
\begin{tabular}{lll}
Symbol & Meaning & Defined in \\
\hline
\multicolumn{3}{l}{\emph{Surface and coordinates}}\\
$t$, $\Delta t$ & Calendar time; increment horizon, one day & Sec.~\ref{sec:notations}\\
$S(t)$, $F(t,T)$ & Spot; futures for delivery at $T$ & Sec.~\ref{sec:notations}\\
$T$, $\theta=T-t$ & Maturity; tenor, in months of $21$ days & Secs.~\ref{sec:notations}, \ref{sec:obs_lattice}\\
$K$, $k=K/F$ & Strike; forward moneyness & Sec.~\ref{sec:notations}\\
$p$, $p^{\rm BSM}$ & Call price; Black--Scholes--Merton price & Eq.~\eqref{eq:iv_def}\\
$\sigma(t,\theta,k)$, $\sigma_{\theta,j}$ & Implied volatility; at node $(\theta,j)$ & Eq.~\eqref{eq:iv_def}\\
$(\theta^c_t,x^c_t)$, $k^c_t$ & Position of a listed contract $c$ on date $t$; its forward moneyness $K/F_t$ & Eq.~\eqref{eq:surface_increment}, Sec.~\ref{sec:snapshot_vs_flow}\\
$\Delta\sigma^c$, $\Delta\sigma_{\theta,j}$ & Increment over $\Delta t$ along contract $c$; at node $(\theta,j)$ & Eqs.~\eqref{eq:surface_increment}, \eqref{eq:rs_increment}\\
$\Delta^{\rm flow}\sigma$, $\Delta^{\rm snap}\sigma$ & Increment along the contract ($=\Delta\sigma^c$); at a fixed point of the surface & Eq.~\eqref{eq:drift_roll_down}\\
$\Delta^{\rm slide}\sigma$, $\Delta^{\rm age}\sigma$ & Move of the contract along the previous smile; along the term structure & Eq.~\eqref{eq:drift_roll_down}\\
$\delta\!\ln F_t$ & Daily log-return of the forward of the contract's expiry & Sec.~\ref{sec:snapshot_vs_flow}\\
$\mathcal{S}_t$, $\mathcal{R}$ & Skew $\partial\sigma/\partial\ln k$ of the previous smile; skew stickiness ratio & Eqs.~\eqref{eq:drift_roll_down}, \eqref{eq:ssr_split}\\
$\sigma_{\rm var}(t,\theta)$ & Variance-swap level, annualized & Eq.~\eqref{eq:x_def}\\
$\Sigma_{\rm var}(t,\theta)$ & Total implied move $\sigma_{\rm var}\sqrt{\theta/12}$, read daily & Eq.~\eqref{eq:x_def}\\
$x$ & Normalized log-moneyness $\ln k/\Sigma_{\rm var}$ & Eq.~\eqref{eq:x_def}\\
$z$ & Psychological time $\psi\ln(1+\theta/\psi)$ & Sec.~\ref{sec:logtime}\\
$y$ & Strike coordinate $(e^{\alpha x}-1)/\alpha$ & Eq.~\eqref{eq:y_strike}\\
\multicolumn{3}{l}{\emph{Lattices}}\\
$N_\theta=9$, $N_x=8$ & Observed lattice, $n=153$ nodes & Sec.~\ref{sec:obs_lattice}\\
$\delta_x=0.1$ & Observed strike step, $x=j\,\delta_x$ & Sec.~\ref{sec:obs_lattice}\\
$\theta_{\min,\max}$, $x_{\min,\max}$ & Observed bounds, $1$, $9$ months; $\mp0.8$ & Eqs.~\eqref{eq:R_theta}, \eqref{eq:R_x}\\
$\mathbb{L}$, $\mathbb{O}$ & Latent lattice in $(z,y)$; observed subset & Sec.~\ref{sec:latent_lattice}\\
$L_z^\pm$, $L_y$ & Buffer depths in $z$ and $y$ & Sec.~\ref{sec:latent_lattice}\\
$N_{\rm buf}=64$, $D=5$ & Nodes per buffer; depth in correlation lengths & Sec.~\ref{sec:latent_lattice}\\
\multicolumn{3}{l}{\emph{Field and dynamics}}\\
$A$, $A_{\theta,j}$ & Correlated field driving the implied volatilities & Eq.~\eqref{eq:options-prices-diffusion}\\
$B$, $\Delta B$ & Cumulated field $\int_0^tA\,{\rm d}t'$; its increment over $\Delta t$ & Sec.~\ref{sec:stationary}\\
$\gamma$, $\sigma_A$ & Increment amplitude; s.d.\ of $\Delta B/\sqrt{\Delta t}$ & Eq.~\eqref{eq:options-prices-diffusion}\\
$\eta$ & Langevin noise, white in $(z,y)$ & Eq.~\eqref{eq:app_white_noise}\\
$\tau$ & Relaxation time of the field & Eq.~\eqref{eq:master}\\
$\mathcal{S}$; $\mathcal{S}_{\rm dyn}$; $\mathcal{S}_{\Delta t}$ & Action at a fixed time; of a path; of the increments & Eqs.~\eqref{eq:action}, \eqref{eq:action_path}, \eqref{eq:action_increments}\\
$L(\bm{q})$; $G$, $C_{\Delta t}$ & Fourier transform of $\mathcal{L}$; covariance of a mode of $A$; variance of a mode of $\Delta B$ & Eqs.~\eqref{eq:app_symbol}, \eqref{eq:app_field_cov}, \eqref{eq:app_increment_cov}\\
$\mathcal{L}$, $\mathcal{P}$ & Stiffness in $(z,y)$; in $(\theta,x)$ & Eqs.~\eqref{eq:L_zy}, \eqref{eq:P_general}\\
$\Delta_z$, $\Delta_y$; $\Delta_{zy}$ & Discrete Laplacians on $\mathbb{L}$; mixed difference & Eqs.~\eqref{eq:nonuniform_laplacian}, \eqref{eq:mixed_stencil}\\
$\mathcal{T}$ & Discrete stiffness $I-(1-\chi^2)^{-1}(\mu^{-2}\Delta_z+2\chi\Delta_{zy}/\mu\nu+\nu^{-2}\Delta_y)$ & Eq.~\eqref{eq:T_stencil}\\
$Q$ & Noise covariance, inverse areas of the node cells & Eq.~\eqref{eq:Q_stencil}\\
$\mathcal{D}$, $\mathcal{D}^{\mathbb{O}}$ & Covariance per unit time of $\Delta B$; on $\mathbb{O}$ & Eqs.~\eqref{eq:D_stencil}, \eqref{eq:D_obs}\\
$R\,K_1(R)$ & Free-plane kernel, $R$ in correlation lengths & Eq.~\eqref{eq:bessel_main}\\
\multicolumn{3}{l}{\emph{Parameters}}\\
$\mu$ & Inverse correlation length in $z$, per month & Eq.~\eqref{eq:T_stencil}\\
$\nu$ & Inverse correlation length in $y$, per unit of $x$ & Eq.~\eqref{eq:T_stencil}\\
$\psi$ & Psychological-time scale, months & Sec.~\ref{sec:logtime}\\
$\kappa=\mu\psi$ & Maturity stiffness at $\theta\gg\psi$ & Sec.~\ref{sec:logtime}\\
$\alpha$ & Strike geometry; $0$ is the log-moneyness & Eq.~\eqref{eq:y_strike}\\
$\chi$, $\varphi$ & Cross term; angle between the two axes, $\cos\varphi=-\chi$ & Eqs.~\eqref{eq:L_zy}, \eqref{eq:bessel_main}\\
\multicolumn{3}{l}{\emph{Measurements}}\\
$C_0$, $C_1$ & Covariance and lag-one cross-covariance of the daily increments & Appendix~\ref{app:sampling_interval}\\
$\rho$ & Correlation of the increments at two nodes & Eq.~\eqref{eq:iv_corr}\\
$\rho^{\rm emp}$, $\rho^{\rm model}$, $E$ & Matrices; their difference & Eq.~\eqref{eq:sigma_def}\\
$\Sigma$ & Fit error, rms of $E$ about its mean, in percentage points & Eq.~\eqref{eq:sigma_def}\\
$R_\theta$, $R_x$ & Span of the observed domain along each axis, in correlation lengths & Eqs.~\eqref{eq:R_theta}, \eqref{eq:R_x}\\
\end{tabular}
\end{ruledtabular}
\end{table*}

\section{The level noise and the lag-one corrected matrix}
\label{app:sampling_interval}

Write the daily increments~\eqref{eq:rs_increment} at the nodes, gathered in a vector
$\Delta\bm{\sigma}(t)$, as the increments of a random walk plus those of a level noise of the
quotes,
\begin{align}
\Delta\bm{\sigma}(t)=\Delta\bm{B}(t)+\bm{e}(t)-\bm{e}(t-\Delta t),
\end{align}
with $\Delta\bm{B}$ the vector of the increments $\gamma\,\Delta B/\sigma_A$ of
Sec.~\ref{sec:stationary} at the nodes, $\bm{e}$ independent from one day to the next and
independent of the walk, $C_D$ the covariance across nodes of $\Delta\bm{B}$ and $C_N$ that of
$\bm{e}$. The daily increment then has
the covariance and lag-one cross-covariance
\begin{align}
C_0&=C_D+2C_N,
\nonumber\\
C_1&=\mathrm{Cov}\bigl(\Delta\bm{\sigma}(t),\Delta\bm{\sigma}(t-\Delta t)^{\top}\bigr)=-C_N,
\end{align}
so that
\begin{align}
C_0+C_1+C_1^{\top}=C_D.
\label{eq:lr1}
\end{align}
The noise cancels whatever its covariance across nodes, and the correlation matrix of
\eqref{eq:lr1} is that of the walk alone; it is the matrix fitted in
Sec.~\ref{sec:estimation}. Equivalently, $C_0+C_1+C_1^{\top}=C(2)-C(1)$, with $C(M)$ the
covariance of the $M$-day sums: the two-day increment carries the same $2C_N$ as the daily one.
The same combination counts in full a move spread over two consecutive days, for which $C_1$ is
positive.

On a unit vector $\bm u$ of the nodes, a mode for instance, the daily increment
$\bm u^{\top}\Delta\bm\sigma$ has the variance $d+2n$, with $d=\bm u^{\top}C_D\bm u$ and
$n=\bm u^{\top}C_N\bm u$, and the lag-one autocovariance $-n$, the draw $\bm e(t-\Delta t)$
entering the increments of two consecutive days with opposite signs. Its lag-one autocorrelation
is therefore
\begin{align*}
\rho_1=-\frac{n}{d+2n}=-\frac f2,\qquad f=\frac{2n}{d+2n},
\end{align*}
with $f$ the share of the noise in its daily variance, $0$ for the walk alone and $1$ for the
noise alone. The correction keeps the share $1-f=1+2\rho_1$ of that variance.

The correction removes only a noise that reverts within a day; a slower one remains
[Fig.~\ref{fig:spectrum_noise}(b)]. Longer increments would reduce it, but the
$3750$ days of the sample give about $3750/M$ independent $M$-day increments, fewer than
the $153$ nodes beyond $M\simeq24$ days. The corrected matrix is not positive semi-definite,
which the fit, entry by entry, does not require.

\section{The volatility scale is not stationary}
\label{app:vol_scale_time}

\begin{figure}[t]
\centering
\includegraphics[width=\columnwidth]{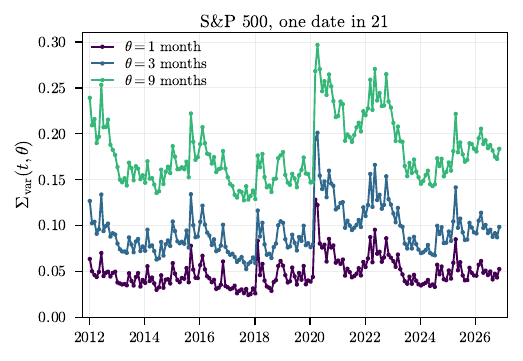}
\caption{The volatility scale $\Sigma_{\rm var}(t,\theta)$ of Eq.~\eqref{eq:x_def} of the
S\&P~500 index over time, at $\theta=1$, $3$ and $9$ months, one date in twenty-one over
2012--2026. Same samples as Fig.~\ref{fig:vol_scale}.}
\label{fig:vol_scale_time}
\end{figure}

Figure~\ref{fig:vol_scale} shows only the median over dates of the scale
$\Sigma_{\rm var}(t,\theta)$ of Eq.~\eqref{eq:x_def}, read every day (Sec.~\ref{sec:logmoneyness});
Fig.~\ref{fig:vol_scale_time} shows how much it moves. On the S\&P~500 index the one-month scale varies by a factor of $5$,
from its low of October 2017 to its high of March 2020, and the nine-month one by about $2$. The short end moves
most on all fourteen underlyings.

These are the variations that the date-by-date normalization of Sec.~\ref{sec:logmoneyness}
removes from the coordinate. In a fixed range of $\ln k$ a given node would be far out of the
money on a calm day and near the money in a crisis; at fixed $x$ it is always the same number of
implied moves away from the forward, and the range of observed strikes keeps the same width in
every regime. Whether the correlation structure in $x$ is itself stable across
regimes is a separate question, answered for the fitted parameters by the five disjoint windows
of Fig.~\ref{fig:results} (Sec.~\ref{sec:results_stability}).

\section{Covariance of the field and of the increments}
\label{app:increment_covariance}

This appendix shows, from the Langevin equation~\eqref{eq:master} alone, that the increments
over an interval $\Delta t$ have the covariance kernel of $\Delta t\,\mathcal{L}^{-2}$ when
$\Delta t\gg\tau$, and of $\Delta t^2\mathcal{L}^{-1}/(2\tau)$ when $\Delta t\ll\tau$. On the
whole plane $(z,y)\in\mathbb{R}^2$ of Sec.~\ref{sec:final_form}, the operator~\eqref{eq:L_zy}
has constant coefficients and the noise is white,
\begin{align}
\langle \eta(t,z,y)\,\eta(t',z',y')\rangle
=
\delta(t-t')\,\delta(z-z')\,\delta(y-y').
\label{eq:app_white_noise}
\end{align}
The modes then decouple in Fourier space. With the wavevector $\bm{q}=(q,\omega)$ and the
transform $\hat A(t,\bm{q}):=\int{\rm d}z\,{\rm d}y\,e^{-i(qz+\omega y)}A(t,z,y)$,
Eq.~\eqref{eq:master} becomes
\begin{align}
\tau\,\partial_t\hat A(t,\bm{q})&=-L(\bm{q})\,\hat A(t,\bm{q})+\hat\eta(t,\bm{q}),
\notag\\
\langle\hat\eta(t,\bm{q})\,\hat\eta(t',\bm{q}')^*\rangle
&=(2\pi)^2\,\delta(t-t')\,\delta(\bm{q}-\bm{q}'),
\label{eq:app_mode_equation}
\end{align}
where the Fourier transform of $\mathcal{L}$,
\begin{align}
L(\bm{q})=1+\frac{1}{1-\chi^2}\left(\frac{q^2}{\mu^2}+\frac{2\chi q\omega}{\mu\nu}
+\frac{\omega^2}{\nu^2}\right),
\label{eq:app_symbol}
\end{align}
is at least $1$ for $|\chi|<1$. Each mode is an Ornstein--Uhlenbeck process of relaxation time
$\tau/L(\bm{q})$, independent of the others. Below, the wavevector is fixed and $L$ stands for
$L(\bm{q})$. On a bounded domain the same formulas hold in each eigenmode of $\mathcal{L}$, with
its eigenvalue in place of $L$; it is also at least $1$, since with the free edge of
Sec.~\ref{sec:free_boundary} $\mathcal{L}$ is symmetric and
$\int A\,\mathcal{L}[A]=-2\mathcal{S}[A]\ge\int A^2$, by Eq.~\eqref{eq:action}.

\subsection{The field}

The stationary solution of Eq.~\eqref{eq:app_mode_equation} is the sum of the past shocks, each
damped since its arrival,
\begin{align}
\hat A(t,\bm{q})=\frac{1}{\tau}\int_{-\infty}^{t}{\rm d}s\,e^{-L(t-s)/\tau}\,
\hat\eta(s,\bm{q}),
\notag
\end{align}
any initial condition being forgotten in a time $\tau/L\le\tau$. The dates $t$ and $t+u$, with
$u\ge0$, share the shocks of $s<t$, and
$\tau^{-2}\int_{-\infty}^t{\rm d}s\,e^{-L(t-s)/\tau}e^{-L(t+u-s)/\tau}=e^{-Lu/\tau}/(2\tau L)$:
\begin{align}
\langle\hat A(t,\bm{q})\,\hat A(t+u,\bm{q}')^*\rangle
&=(2\pi)^2\,\delta(\bm{q}-\bm{q}')\,G(u),
\notag\\
G(u)&:=\frac{e^{-L|u|/\tau}}{2\tau L}.
\label{eq:app_field_cov}
\end{align}
At equal times, $G(0)=1/(2\tau L)$: the field has the covariance kernel of
$\mathcal{L}^{-1}/(2\tau)$, that of the stationary law~\eqref{eq:stationary_law}. In real space
this kernel is $\mu\nu\sqrt{1-\chi^2}\,K_0(R)/(4\pi\tau)$ at the distance $R$ of
Eq.~\eqref{eq:bessel_main} (Appendix~\ref{app:continuous_fourier}), and it diverges
logarithmically at $R=0$.

\subsection{The increments}

\emph{One interval.} Over the interval $[t-\Delta t,t]$, the cumulated field $B$ of
Sec.~\ref{sec:stationary} changes, in the mode $\bm{q}$, by
\begin{align}
\Delta\hat B(t,\bm{q}):=\int_{t-\Delta t}^t{\rm d}s\,\hat A(s,\bm{q}),
\notag
\end{align}
where $s$ runs over the interval. The variance is the mean of a product of two such integrals, a
double integral over two dates $s$ and $s'$ of the interval. By Eq.~\eqref{eq:app_field_cov},
\begin{align}
&\langle\Delta\hat B(t,\bm{q})\,\Delta\hat B(t,\bm{q}')^*\rangle
\notag\\
&\quad=\int_{t-\Delta t}^t\!{\rm d}s\int_{t-\Delta t}^t\!{\rm d}s'\,
\langle\hat A(s,\bm{q})\,\hat A(s',\bm{q}')^*\rangle
\notag\\
&\quad=(2\pi)^2\,\delta(\bm{q}-\bm{q}')\,C_{\Delta t},
\notag
\end{align}
with
\begin{align}
C_{\Delta t}&:=\int_{t-\Delta t}^t\!{\rm d}s\int_{t-\Delta t}^t\!{\rm d}s'\,G(s'-s)
\notag\\
&\phantom{:}=2\int_0^{\Delta t}{\rm d}v\,(\Delta t-v)\,G(v)
\notag\\
&\phantom{:}=\frac{\Delta t}{L^2}-\frac{\tau}{L^3}\left(1-e^{-L\Delta t/\tau}\right).
\label{eq:app_increment_cov}
\end{align}
$G$ depends only on the lag $v=|s'-s|$. In the square of side $\Delta t$, the pairs $(s,s')$
whose lag lies between $v$ and $v+{\rm d}v$ have the measure $2(\Delta t-v)\,{\rm d}v$.
$C_{\Delta t}$ does not depend on $t$. A mode fast against the interval, $L\Delta t\gg\tau$, has
$C_{\Delta t}\simeq\Delta t/L^2$, up to a relative correction $\tau/(L\Delta t)\le\tau/\Delta t$.
A slow mode, $L\Delta t\ll\tau$, does not move during the interval,
$\Delta\hat B(t,\bm{q})\simeq\Delta t\,\hat A(t,\bm{q})$, and, the exponential expanded to
second order, $C_{\Delta t}\simeq\Delta t^2/(2\tau L)=\Delta t^2G(0)$.

\emph{Daily data, $\Delta t\gg\tau$.} Since $L\ge1$, every mode is then fast: the increments of
one interval have the covariance kernel of $\Delta t\,\mathcal{L}^{-2}$, and those of successive
intervals are independent, up to terms of relative order $\tau/\Delta t$. This is the covariance of
the white-in-time field $\mathcal{L}^{-1}[\eta]$, the approximation behind
Eq.~\eqref{eq:D_stencil}: once integrated, the left-hand side of Eq.~\eqref{eq:master} is
negligible.

\emph{Short intervals, $\Delta t\ll\tau$.} The modes with $L\ll\tau/\Delta t$ are then slow, and
over these modes the increments of one interval have the covariance kernel of
$\Delta t^2\mathcal{L}^{-1}/(2\tau)$, $\Delta t^2$ times that of the field: as $\Delta t$
decreases through $\tau$, the kernel of the increments passes from $\mathcal{L}^{-2}$ to
$\mathcal{L}^{-1}$, each mode crossing over at $L\simeq\tau/\Delta t$. Since the kernel $K_0$ of
$\mathcal{L}^{-1}$ diverges at $R=0$, the variance of the increments of a node, cut off at
$L\simeq\tau/\Delta t$ by the fast modes, is of order $(\Delta t^2/\tau)\ln(\tau/\Delta t)$,
while their covariance at a fixed distance is $\Delta t^2$ times that of the field: the
correlation of two distinct nodes vanishes as $1/\ln(\tau/\Delta t)$ when $\Delta t\to0$.

\section{The three actions of the dynamics}
\label{app:three_actions}

This appendix derives the stationary law~\eqref{eq:stationary_law}, the
law~\eqref{eq:action_increments} of the increments and the action of a path of the field. For
simplicity it is written on a single axis. The field $A(t,x)$ depends on one coordinate
$x\in\mathbb{R}$, the stiffness operator is $\mathcal{L}[A]=A-\nu^{-2}\partial_x^2A$, the noise
has $\langle\eta(t,x)\,\eta(t',x')\rangle=\delta(t-t')\,\delta(x-x')$, and the
action~\eqref{eq:action} reads
\begin{align}
\mathcal{S}[A]=-\frac12\int{\rm d}x\,\bigg[A^2+\frac{1}{\nu^2}\Big(\frac{\partial A}{\partial
x}\Big)^2\bigg]=-\frac12\int{\rm d}x\,A\,\mathcal{L}[A],
\label{eq:app_action_1d}
\end{align}
the second form by an integration by parts, the field vanishing at $|x|\to\infty$. The same
integration by parts makes $\mathcal{L}$ symmetric:
$\int{\rm d}x\,U\,\mathcal{L}[V]=\int{\rm d}x\,V\,\mathcal{L}[U]$ for any two fields $U$ and
$V$. The derivation uses only this symmetry, the linearity of Eq.~\eqref{eq:master} and the
whiteness of the noise. It therefore holds unchanged for the two-dimensional operator of
Sec.~\ref{sec:dynamics}, which the conormal condition of the free edge $\theta=0$
(Sec.~\ref{sec:free_boundary}) keeps symmetric, with the eigenmodes of $\mathcal{L}$ in place of
the Fourier modes used below, and on the $(z,y)$ plane of Sec.~\ref{sec:final_form}.

\subsection{At a fixed time}
\label{app:three_actions_fixed}

After a time of order $\tau$ the field has the law~\eqref{eq:stationary_law}. In Fourier
space, with $\hat A(t,q):=\int{\rm d}x\,e^{-iqx}A(t,x)$, $\mathcal{L}$ becomes the multiplication
by its Fourier transform $L(q)=1+q^2/\nu^2\ge1$, and Eq.~\eqref{eq:master} splits into independent Ornstein--Uhlenbeck processes, one per
wavenumber,
\begin{align}
\tau\,\partial_t\hat A(t,q)=-L(q)\,\hat A(t,q)+\hat\eta(t,q),
\notag
\end{align}
with $\langle\hat\eta(t,q)\,\hat\eta(t',q')^*\rangle=2\pi\,\delta(q-q')\,\delta(t-t')$. The
solution is the sum of the past shocks,
\begin{align}
\hat A(t,q)=\frac1\tau\int_{-\infty}^t{\rm d}s\,e^{-L(q)(t-s)/\tau}\,\hat\eta(s,q),
\notag
\end{align}
any initial condition being forgotten in a time $\tau/L\le\tau$. It is linear in the noise, hence
Gaussian, with the variance $\tau^{-2}\int_0^\infty{\rm d}s\,e^{-2Ls/\tau}=1/(2\tau L)$, i.e.\
$\langle\hat A(t,q)\,\hat A(t,q')^*\rangle=2\pi\,\delta(q-q')/(2\tau L(q))$. The modes being
independent and Gaussian, each weighted by the inverse $2\tau L(q)$ of its variance, the field has
the weight, by the Parseval identity and Eq.~\eqref{eq:app_action_1d},
\begin{align}
\mathbb{P}[\{A(t)\}]&\propto\exp\Big[-\tau\int\frac{{\rm d}q}{2\pi}\,L(q)\,|\hat A(t,q)|^2\Big]
\notag\\
&=\exp\Big[-\tau\int{\rm d}x\,A\,\mathcal{L}[A]\Big]=e^{2\tau\mathcal{S}[A(t)]},
\notag
\end{align}
which is Eq.~\eqref{eq:stationary_law}.

\subsection{The increments}

At $\Delta t\gg\tau$, the increments $\Delta B=\int_{t-\Delta t}^tA\,{\rm d}t'$ of successive
intervals are independent, each with the law~\eqref{eq:action_increments}. Integrated over the
interval, with $\xi:=\int_{t-\Delta t}^t\eta\,{\rm d}t'$, Eq.~\eqref{eq:master} gives
\begin{align}
\mathcal{L}[\Delta B]=\xi-\tau\,[A(t)-A(t-\Delta t)].
\notag
\end{align}
The integrated noise $\xi$ is Gaussian, white in space, of variance $\Delta t$, and independent
from one interval to the next, since $\eta$ is white in time. The last term does not grow with
$\Delta t$: in the mode $q$, both ends have the variance $1/(2\tau L)$ of
Sec.~\ref{app:three_actions_fixed}, so that its variance is at most $2\tau/L\le2\tau$. Against
the variance $\Delta t$ of $\xi$, it is negligible at $\Delta t\gg\tau$, which leaves
$\mathcal{L}[\Delta B]=\xi$. This is the only approximation; its corrections are of relative order
$\tau/\Delta t$ (Appendix~\ref{app:increment_covariance}). The increments therefore have the
Gaussian weight $\exp[-\frac{1}{2\Delta t}\int{\rm d}x\,\xi^2]$ of the noise, with $\xi$ replaced
by $\mathcal{L}[\Delta B]$, the Jacobian of this linear map being a constant:
\begin{align}
\mathbb{P}[\{\Delta B\}]&\propto e^{\mathcal{S}_{\Delta t}[\Delta B]},
\notag\\
\mathcal{S}_{\Delta t}[\Delta B]&=-\frac{1}{2\Delta t}\int{\rm d}x\,
\big(\mathcal{L}[\Delta B]\big)^2,
\notag
\end{align}
which is Eq.~\eqref{eq:action_increments} on a single axis. Like $\xi$, they are independent
from one interval to the next.

In derivatives, the square is
\begin{align}
\big(\mathcal{L}[\Delta B]\big)^2={}&(\Delta B)^2-\frac{2}{\nu^2}\,\Delta B\,
\frac{\partial^2\Delta B}{\partial x^2}
\notag\\
&+\frac{1}{\nu^4}\Big(\frac{\partial^2\Delta B}{\partial x^2}\Big)^2,
\notag
\end{align}
and, since $-\int{\rm d}x\,\Delta B\,\partial_x^2\Delta B=\int{\rm d}x\,(\partial_x\Delta B)^2$
by an integration by parts, its integral is
\begin{align}
\int{\rm d}x\,\big(\mathcal{L}[\Delta B]\big)^2={}&\int{\rm d}x\,\bigg[(\Delta B)^2
+\frac{2}{\nu^2}\Big(\frac{\partial\Delta B}{\partial x}\Big)^2
\notag\\
&+\frac{1}{\nu^4}\Big(\frac{\partial^2\Delta B}{\partial x^2}\Big)^2\bigg],
\label{eq:app_L2_1d}
\end{align}
or, in Fourier, $L(q)^2=1+2q^2/\nu^2+q^4/\nu^4$. The action of the
increments thus contains the square of the second derivative, with a line tension $2/\nu^2$ and
a fourth-derivative coefficient $1/\nu^4$, as in Sec.~\ref{sec:dynamics}.

\subsection{The path}

The probability of a whole path of the field follows from that of the noise that drives it. Fix
the field at $t_1$, $A(t_1)=A_1$. Over $[t_1,t_2]$, Eq.~\eqref{eq:master} maps the noise one
to one onto the path of the field: the path determines $\eta=\tau\,\partial_tA+\mathcal{L}[A]$,
and $\eta$ determines the path from $A_1$. A path therefore has the Gaussian weight of its noise,
$\exp[-\frac12\int{\rm d}t\int{\rm d}x\,\eta^2]$, times the Jacobian of the map. With time
discretized by the midpoint rule, under which the chain rule of ordinary calculus holds, the map is
linear and its Jacobian does not depend on $A$ \citep[see, e.g.,][]{ZinnJustin-2002}. Hence
\begin{align}
\mathbb{P}[\{A\}\,|\,A_1]&\propto e^{\mathcal{S}_{\rm dyn}[A]},
\notag\\
\mathcal{S}_{\rm dyn}[A]&:=-\frac{1}{2}\int_{t_1}^{t_2}{\rm d}t\int{\rm d}x\,
\big(\tau\,\partial_tA+\mathcal{L}[A]\big)^2.
\label{eq:action_path}
\end{align}
Expanded, the square has three terms, $\tau^2(\partial_tA)^2$, $(\mathcal{L}[A])^2$ and the cross
term $2\tau\,\partial_tA\,\mathcal{L}[A]$. The cross term is a total time derivative: by
Eq.~\eqref{eq:app_action_1d}, and an integration by parts of the second term,
\begin{align}
-2\frac{{\rm d}\mathcal{S}[A(t)]}{{\rm d}t}
&=\int{\rm d}x\,\Big(2A\,\partial_tA+\frac{2}{\nu^2}\,\partial_xA\,\partial_x\partial_tA\Big)
\notag\\
&=2\int{\rm d}x\,\partial_tA\,\mathcal{L}[A].
\notag
\end{align}
Integrated from $t_1$ to $t_2$ and multiplied by the $-\frac12$ of Eq.~\eqref{eq:action_path},
it gives $\tau\mathcal{S}[A_2]-\tau\mathcal{S}[A_1]$, with $A_2:=A(t_2)$. The term
$(\mathcal{L}[A])^2$ is written in derivatives by Eq.~\eqref{eq:app_L2_1d}, with $A$ in place of
$\Delta B$, and
\begin{align}
\mathcal{S}_{\rm dyn}[A]
={}&\tau\mathcal{S}[A_2]-\tau\mathcal{S}[A_1]
-\frac{1}{2}\int_{t_1}^{t_2}{\rm d}t\int{\rm d}x\,
\bigg[\tau^2\Big(\frac{\partial A}{\partial t}\Big)^2
\notag\\
&+A^2+\frac{2}{\nu^2}\Big(\frac{\partial A}{\partial x}\Big)^2
+\frac{1}{\nu^4}\Big(\frac{\partial^2A}{\partial x^2}\Big)^2\bigg].
\label{eq:action_path_expanded}
\end{align}

The three actions thus differ by the highest strike derivative they contain. The action at a
fixed time, Eq.~\eqref{eq:app_action_1d}, has $\mathcal{L}$ once and the square of the first
derivative only. The action of the increments, Eq.~\eqref{eq:action_increments}, has
$\mathcal{L}^2$ and the square of the second derivative as well. The action of a path,
Eq.~\eqref{eq:action_path_expanded}, has both: the action at a fixed time at its two ends, and
$\mathcal{L}^2$, with the square of the time derivative, in its bulk.

\section{Stationary solution in the continuum in \texorpdfstring{$z$ and $y$}{z and y}}
\label{app:continuous_fourier}

The continuum problem is posed on the whole plane $(z,y)\in\mathbb{R}^2$
(Sec.~\ref{sec:final_form}), with the constant-coefficient operator~\eqref{eq:L_zy}. At
$\Delta t\gg\tau$ the increments of one interval have the covariance
$\langle\Delta B(t,z,y)\,\Delta B(t,z',y')\rangle=\Delta t\,\mathcal{D}_\infty(z-z',y-y')$
(Appendix~\ref{app:increment_covariance}), with $\mathcal{D}_\infty$ the kernel of
$\mathcal{L}^{-2}$, whose Fourier representation is
\begin{align}
\mathcal{D}_\infty(\Delta z,\Delta y)
&=
\int_{\mathbb{R}^2}
\frac{{\rm d}q\,{\rm d}\omega}{(2\pi)^2}\,
e^{iq\Delta z+i\omega\Delta y}
\notag\\
&\quad\times
\left[1+\frac{1}{1-\chi^2}\left(\frac{q^2}{\mu^2}+\frac{2\chi q\omega}{\mu\nu}
+\frac{\omega^2}{\nu^2}\right)\right]^{-2}.
\label{eq:app_fullspace_cov_fourier}
\end{align}
It evaluates to
\begin{align}
\mathcal{D}_\infty(\Delta z,\Delta y)
&=
\frac{\mu\nu\sqrt{1-\chi^2}}{4\pi}\,
R\,K_1(R),
\notag\\
R&:=\sqrt{\mu^2\Delta z^2-2\chi\mu\nu\,\Delta z\,\Delta y+\nu^2\Delta y^2},
\label{eq:app_fullspace_cov_bessel}
\end{align}
where
\begin{align}
K_1(R)=\int_0^\infty e^{-R\cosh s}\cosh s\,{\rm d}s
\end{align}
is the modified Bessel function of the second kind \citep[Sec.~10.32]{OlverEtAl-2010}. The
result is classical: $R\,K_1(R)$ is the Mat\'ern correlation of smoothness one
\citep{Matern-1986,Stein-1999}, that of a field in the plane solving $(1-\Delta)A=$ white noise
\citep{Whittle-1954,LindgrenRueLindstrom-2011}. Since this kernel is the benchmark for every
lattice artefact of Appendix~\ref{app:curvature}, the derivation is given below.

\subsection{Reduction to an isotropic radial integral}

The operator is anisotropic, and oblique when $\chi\neq0$, but a linear change of variables
removes both. With $q=\mu(\sqrt{1-\chi^2}\,u-\chi v)$ and $\omega=\nu v$ in
\eqref{eq:app_fullspace_cov_fourier}, ${\rm d}q\,{\rm d}\omega=\mu\nu\sqrt{1-\chi^2}\,{\rm
d}u\,{\rm d}v$, the bracket becomes $(1+u^2+v^2)^{-2}$ and the phase
$i[u\,\mu\sqrt{1-\chi^2}\,\Delta z+v\,(\nu\Delta y-\chi\mu\Delta z)]$. In terms of the rescaled
wavevector $\bm{v}=(u,v)$ and the rescaled displacement
$\bm{R}:=(\mu\sqrt{1-\chi^2}\,\Delta z,\,\nu\Delta y-\chi\mu\Delta z)$, of norm $|\bm{R}|=R$,
\begin{align}
\mathcal{D}_\infty
=
\frac{\mu\nu\sqrt{1-\chi^2}}{(2\pi)^2}
\int_{\mathbb{R}^2}{\rm d}^2\bm{v}\,
\frac{e^{i\bm{v}\cdot\bm{R}}}{\bigl(1+|\bm{v}|^2\bigr)^2}.
\label{eq:app_isotropized}
\end{align}
The covariance depends on $(\Delta z,\Delta y)$ only through $R$: with distances measured in the
flat metric of Eq.~\eqref{eq:bessel_main}, the problem is rotationally invariant.

\subsection{The Bessel kernel, and why it is finite}

The squared denominator is the derivative of a screened propagator with respect to its mass,
\begin{align}
\frac{1}{(1+p^2)^2}
=-\frac{\partial}{\partial m^2}\frac{1}{m^2+p^2}\bigg|_{m^2=1},
\end{align}
and the two-dimensional Yukawa kernel --- the propagator of a free massive field in the plane
\citep{ItzyksonDrouffe-1989,ZinnJustin-2002}, or the Green function of the modified Helmholtz
equation \citep{MorseFeshbach-1953} --- is tabulated \citep{GradshteynRyzhik-2007}:
\begin{align}
\int{\rm d}^2\bm{v}\,
\frac{e^{i\bm{v}\cdot\bm{R}}}{m^2+|\bm{v}|^2}=2\pi K_0(mR).
\end{align}
Differentiating and using $K_0'=-K_1$ \citep[Sec.~10.29]{OlverEtAl-2010},
\begin{align}
\int{\rm d}^2\bm{v}\,
\frac{e^{i\bm{v}\cdot\bm{R}}}{\bigl(m^2+|\bm{v}|^2\bigr)^2}
&=-\frac{\partial}{\partial m^2}\,2\pi K_0(mR)
\notag\\
&=\frac{\pi R}{m}K_1(mR),
\end{align}
which at $m=1$ gives \eqref{eq:app_fullspace_cov_bessel} through \eqref{eq:app_isotropized}.
The squared denominator turns the propagator $K_0$, logarithmically divergent at coincident
points, into the finite kernel $RK_1(R)$: since
$K_1(R)=R^{-1}+\tfrac{R}{2}\log(R/2)+O(R)$ \citep[Sec.~10.31]{OlverEtAl-2010},
\begin{align}
R\,K_1(R)=1+\frac{R^2}{2}\log\frac{R}{2}+O(R^2)
\xrightarrow[R\to0]{}1,
\end{align}
so $\mathcal{D}_\infty(0,0)=\mu\nu\sqrt{1-\chi^2}/4\pi$ is finite and the continuum \emph{correlation} is
\begin{align}
\rho_\infty(\Delta z,\Delta y)
=\frac{\mathcal{D}_\infty(\Delta z,\Delta y)}{\mathcal{D}_\infty(0,0)}
=R\,K_1(R).
\label{eq:app_rho_continuum}
\end{align}
This is the curve, with no free normalization, drawn as dashed lines in
Figs.~\ref{fig:disc_buffer_depth} and \ref{fig:disc_granularity}. At large separation
$R\,K_1(R)\simeq\sqrt{\pi R/2}\,e^{-R}$ \citep[Sec.~10.40]{OlverEtAl-2010}: the field
decorrelates exponentially, at unit rate in $R$, which is $\mu|\Delta z|$ or $\nu|\Delta y|$
along an axis, so $1/\mu$ and $1/\nu$ are correlation lengths in the strict sense, not mere
scale factors.

At fixed $z=z_0$ the covariance along $y$,
\begin{align}
\mathcal{D}_\infty^{(y)}(\Delta y)
&:=
\mathcal{D}_\infty(0,\Delta y)
\notag\\
&=
\frac{\mu\nu\sqrt{1-\chi^2}}{4\pi}\,
\nu |\Delta y|\,K_1\!\left(\nu |\Delta y|\right),
\label{eq:app_fullspace_slice_y}
\end{align}
does not depend on $z_0$: in the homogeneous model a parameter extracted from fixed-$z$ slices
along $y$ is the same at every $z$.

\section{The anti-diagonal curvature estimator}
\label{app:antidiag_estimator}

\begin{figure*}[t]
\centering
\includegraphics[width=\linewidth]{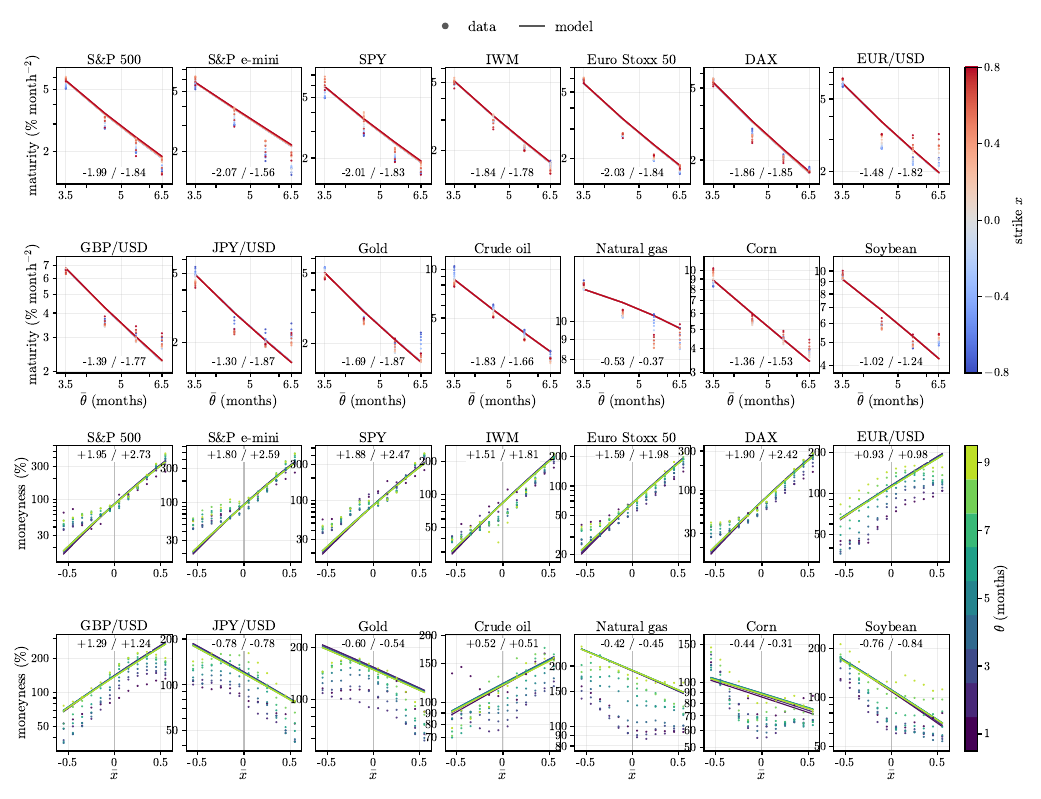}
\caption{Curvature of Fig.~\ref{fig:curvature_antidiag} on each of the fourteen underlyings,
2012--2026, data (dots) and reference model (lines). Top two rows:
the maturity axis, one series per strike from $x=-0.8$ to $+0.8$, against the centre
$\bar\theta=(\theta+\theta')/2$ of the anti-diagonal on logarithmic axes; bottom two rows: the
moneyness axis, one series per maturity from $\theta=1$ to $9$ months, against $\bar x=(x+x')/2$.
Both are read on six points, on the anti-diagonals centred between two nodes.
Each panel has its own vertical range; the curvature is in
$\%\,\mathrm{month}^{-2}$ (top) and in $\%$ (bottom). The two numbers are the data and model exponents of the power law
(top) and slopes of the logarithm (bottom), fitted series by series as in
Fig.~\ref{fig:curvature_antidiag} and averaged over the series.}
\label{fig:curvature_assets}
\end{figure*}

The ridge sharpness of Figs.~\ref{fig:curvature_antidiag} and~\ref{fig:curvature_assets},
$-\partial^2\rho/\partial u^2$ at $u=0$ along an anti-diagonal (Sec.~\ref{sec:stylized}), is read
off a least-squares parabola through six points of the anti-diagonal, three on each side of its
centre.

The kernel $R\,K_1(R)=1+\tfrac{R^2}{2}\log\tfrac{R}{2}+\dots$ has no finite curvature at $R=0$
(Appendix~\ref{app:continuous_fourier}), so the parabola returns a number that depends on the
points it is fitted on, and every anti-diagonal must be read on the same ones. When the centre
falls between two nodes ($\theta+\theta'$ odd), the six points sit at
$u=\pm\tfrac12,\pm\tfrac32,\pm\tfrac52$ steps; when it is a node, the centre is the diagonal, where
$\rho=1$, and they sit at $u=\pm1,\pm2,\pm3$. We use the anti-diagonals centred between two nodes
that hold six points: $\bar\theta=3.5,4.5,5.5,6.5$ months in maturity, and the twelve with
$\bar x$ from $-0.55$ to $+0.55$ in moneyness.

The estimator does not return the continuum laws exactly. On the fitted model of the S\&P~500
index it gives an exponent of $-1.84$ in maturity instead of the $-2\bar\theta/(\psi+\bar\theta)\simeq-1.98$
of Sec.~\ref{sec:logtime},
and a slope of $2.73$ in moneyness instead of $2\alpha=3.42$. The continuum kernel of
Eq.~\eqref{eq:bessel_main} read on the same points gives $-1.83$ and $2.72$: the gap is the
estimator's, the lattice adding less than $0.01$ to either. Through the cusp, the curvature the parabola returns grows as the logarithm of the
inverse spacing of its points in correlation lengths. In moneyness that spacing grows as
$e^{\alpha\bar x}$ across the observed strikes, which compresses the slope, while the span of the six points,
$y(\bar x+u)-y(\bar x-u)=2e^{\alpha\bar x}\sinh(\alpha u)/\alpha$, scales out: the gap is the cusp
alone. In maturity the one-month step shrinks from $0.083$ correlation lengths at $\bar\theta=3.5$
to $0.045$ at $6.5$, and with $z$ linearized about $\bar\theta$ the cusp alone flattens the law to
$-1.44$; with a kernel of finite curvature, the span of the six points alone steepens it to
$-2.55$, $z(\theta)$ bending over the $\pm2.5$ months they cover. The two nearly cancel. Data and
model are read with the same estimator, so the comparison between them is like for like.

Figure~\ref{fig:curvature_assets} applies the estimator to the fourteen underlyings. The model
follows the data across them: their maturity exponents are correlated at $0.77$ and their
moneyness slopes at $0.99$, with the sign of the data on all fourteen. In maturity the model is
within $0.2$ of the data on nine of the fourteen, flatter than the data
on the S\&P~500 instruments and steeper on the currency pairs. Natural gas is the flattest, the
maturity structure of a seasonal curve (Sec.~\ref{sec:results_stability}).

\section{Static no-arbitrage constraints on the implied-volatility surface}
\label{app:no_arb}

Absence of static arbitrage is classically stated on call prices: non-increasing and convex in
strike, the latter equivalent to a non-negative risk-neutral density
\citep{BreedenLitzenberger-1978}, and non-decreasing in maturity at fixed strike
\citep{CarrMadan-2005}. In implied volatility the conditions are known in closed form
\citep{Roper-2010} and bear on the total implied variance $\theta\sigma^2$ at fixed
log-forward-moneyness $\ln k$. It must be non-decreasing in maturity (calendar spreads); in
strike it must satisfy a second-order condition, the positivity of Durrleman's function
(butterflies, \citealp{Durrleman2008,GatheralJacquier-2014}); and in the wings it is at most
$2|\ln k|$ \citep{Lee-2004}. Arbitrage-free interpolation schemes enforce them
\citep{Fengler-2009,GatheralJacquier-2014}, and generative models of the surface keep them along
simulated paths, approximately \citep{ContVuletic-2023,VuleticCont-2024} or exactly
\citep{WieseEtAl-2026}. These three conditions constrain the level and shape of the
surface at a given date, and say nothing about the covariance of its increments.

One result does bear on comovements. \citet{RogersTehranchi-2010} show that an arbitrage-free
implied-volatility surface cannot move by a non-trivial parallel shift, the same increment
$\xi_t$ added to every point of the surface. In the language of this paper a parallel shift is
an increment whose correlation is one between every pair of nodes, not only on the diagonal, and
whose variance is the same at every node. Its correlation matrix is the limit of the field's when
the correlation lengths $1/\mu$ and $1/\nu$ become large against the observed domain, all widths $R$ going to
zero. Absence of arbitrage excludes that limit: the leading mode may be near-uniform, as
principal-component analyses find \citep{ContDaFonseca-2002}, but not exactly uniform. Neither
the data, whose off-diagonal correlations are all below one (Fig.~\ref{fig:stylized_3d}), nor
the model at finite $\mu$ and $\nu$ reaches that limit. The constraint does not bind on the
fits; it only requires the correlation lengths to be finite.

\section{The lattice and its continuum limit}
\label{app:curvature}

The fits of Sec.~\ref{sec:results} use the observed steps and fixed-count buffers
(Sec.~\ref{sec:free_boundary}). This appendix measures, against the closed form
\eqref{eq:bessel_main} at the fitted parameters, what that lattice does to the correlations. Two
departures add up. The truncation of the lattice is a numerical artefact, which depth removes.
The step is part of the model (Sec.~\ref{sec:obs_lattice}): it sets the gap to the continuum
discussed in Sec.~\ref{sec:free_boundary}, and it distorts the correlations read along one axis at
a fixed position on the other, by far less than the data do. Refining the step recovers the
closed form, a consistency check of the solver rather than a correction of the fits.

\subsection{Diagnostic}

In $(z,y)$ the operator $\mathcal{L}$ has constant coefficients, so its whole-plane correlation
$R\,K_1(R)$ depends on the separations only. Written in $\theta$ it only looks non-stationary,
through $\Delta z=\psi\log[(\psi+\theta')/(\psi+\theta)]$, a property of the parametrization, not
of the theory. On the lattice, any dependence of a correlation on position rather than on
separation is therefore an artefact. The probe is the full-span correlation at a fixed position on
the other axis,
\begin{align}
\rho_{\rm wing}(\theta^*)
&:=\rho\bigl((\theta^*,x_1),(\theta^*,x_{10})\bigr),
\notag\\
\rho_{\rm wing}(x^*)
&:=\rho\bigl((\theta_1,x^*),(\theta_{10},x^*)\bigr),
\label{eq:app_rho_wing}
\end{align}
on a diagnostic domain wider than the observed one, maturities $\theta_i=i$ months, $i=1,\ldots,10$,
and strikes $x_j=j/10$, $j=-10,\ldots,10$; each pair spans nine grid intervals, which a lattice
faithful to the continuum leaves flat. The full
span is used because the nearest-neighbour correlation averages a symmetric edge effect away. We
call \emph{level} the mean of a profile and \emph{tilt} its range. A control on one axis, the depth
of its closure or its step, is read on the profile along that axis: the maturity buffer on
$\rho_{\rm wing}(\theta^*)$, the strike buffer on $\rho_{\rm wing}(x^*)$.

The lattice of the fits is not flat. On the fitted S\&P~500 model, the correlation between the two
extreme strikes of a slice of the observed lattice, $x=\pm0.8$, rises with maturity: it is lower
by $0.60\%$ at the shortest observed maturity than at the longest. The empirical correlation also depends on
maturity, by more and with another shape (Sec.~\ref{sec:limitation}).

\subsection{Truncation}

\begin{figure*}[t]
\centering
\includegraphics[width=\linewidth]{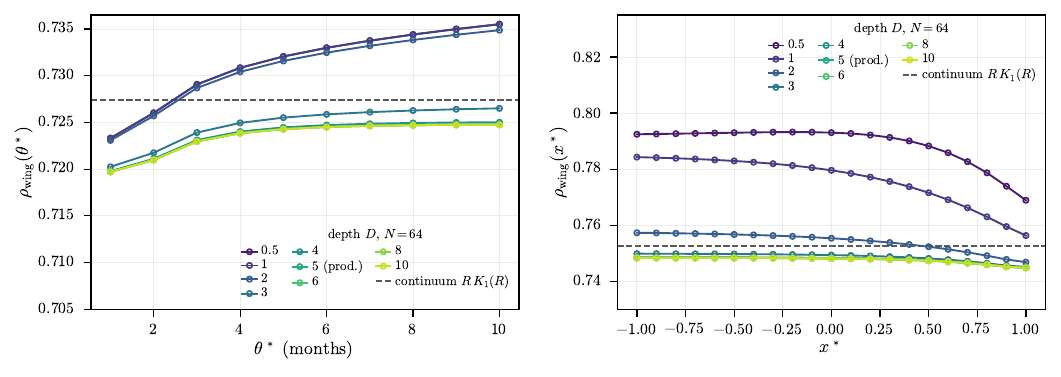}
\caption{Buffer convergence at the fitted S\&P~500 parameters
$(\mu,\psi,\nu,\alpha,\chi)=(5.673,0.052,0.282,1.711,0.079)$, with the operator of the fits
(Sec.~\ref{sec:free_boundary}), against the continuum kernel \eqref{eq:bessel_main} (dashed). Each
buffer has $N_{\rm buf}=64$ nodes, its first step the adjacent observed interval and its steps
growing geometrically to a depth of $D$ correlation lengths (Sec.~\ref{sec:latent_lattice}); below
the first maturity, $64$ steps of the first interval already reach $12.5$, so that the sweep moves
the long-end buffer only.
Left: maturity buffers swept, $\rho_{\rm wing}(\theta^*)$; right: strike buffer swept,
$\rho_{\rm wing}(x^*)$; the other axis at the buffer of the fits, $N_{\rm buf}=64$ and $D=5$, so
that the curve $D=5$ is the lattice of the fits. Depths are counted beyond the observed domain in $z$ and in $y$. The surviving residuals are set by the
step (Fig.~\ref{fig:disc_granularity}).}
\label{fig:disc_buffer_depth}
\end{figure*}

Closing the operator with a zero-flux edge, the closure \eqref{eq:one_sided}, acts as a mirror,
oblique when $\chi\neq0$ (Appendix~\ref{app:bc_breaks_x}). Each source acquires an image, which
raises the covariance of every pair close enough to see it, with a weight $e^{-2D}$ in the depth
$D$ of the buffer in correlation lengths measured perpendicular to the edge, the image lying $2D$
away.
Depth removes it (Fig.~\ref{fig:disc_buffer_depth}): a buffer half a correlation length deep
lifts the profiles by $10^{-2}$ to $5\times10^{-2}$, and from $D=4$ on the effect is of order
$10^{-4}$. At the depth of the fits, $D=5$, extending every buffer to $200$ nodes and $D=10$ moves the
correlations of the $84$ fits by $1.1\times10^{-4}$ at most. The closure actually implemented is
thus a zero flux placed five correlation lengths from the data: it is a numerical device, not a
boundary condition of the field, which it leaves free on the observed domain by pushing the edge
out of range, its images weighing $e^{-2D}\approx5\times10^{-5}$.

What depth does not remove is set by the step (Fig.~\ref{fig:disc_granularity}), a gap of
order $5\times10^{-3}$ of the opposite sign to the mirror. A shallow buffer can therefore offset
it: where the curves of Fig.~\ref{fig:disc_buffer_depth} cross the continuum, the two cancel by accident, and a deeper buffer takes the curve back
to the level set by the step.

\subsection{Step}

Measured in correlation lengths, the maturity step shrinks by a factor of $5.7$ from the
first interval to the last, and the strike step grows by a factor of $26$ from the put edge to the
call edge. The coarsest interval is the first, from one month to two, with about five nodes per
correlation length; the strike axis has about thirty-five at the money. On a step $h$, the second difference multiplies a
wave $e^{iqx}$ by $-4h^{-2}\sin^2(qh/2)$ instead of $-q^2$: it sees only part of the curvature of a
wave a few steps long, down to $4/\pi^2\approx40\%$ for the shortest, $q=\pi/h$, two nodes per
wavelength. The lattice damps these waves less than the continuum, and their excess variance makes
it decorrelate faster. The gap, of order the square of the step in correlation lengths, follows
the step along each axis, and a fit reads it as a stiffness that changes with position. Both pairs fall below the continuum, and a correlation read along
one axis changes with the position along the other: the strike pair across maturities, the
maturity pair across strikes.

\begin{figure*}[t]
\centering
\includegraphics[width=\linewidth]{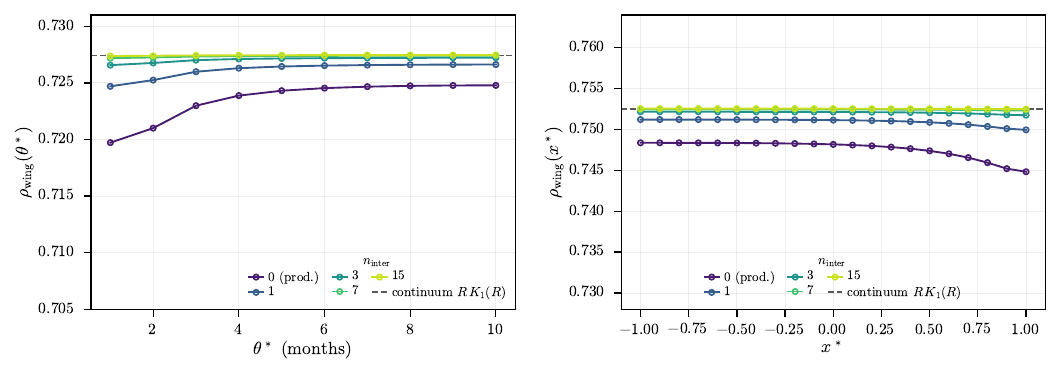}
\caption{Refinement at constant depth, on the diagnostics and fitted S\&P~500 parameters of
Fig.~\ref{fig:disc_buffer_depth}. Each rung inserts $n_{\rm inter}=0,1,3,7,15$ intermediate
nodes per observed interval on \emph{both} axes at once. Every buffer keeps its depth, $D=5$
correlation lengths, with $N_{\rm buf}=64\,(n_{\rm inter}+1)$ nodes from the refined edge
interval, so that the five parameters and the truncation are fixed and only the resolution
changes. The first rung, $n_{\rm inter}=0$, is the lattice of the fits.}
\label{fig:disc_granularity}
\end{figure*}

Refinement confirms that these residuals come from the step (Fig.~\ref{fig:disc_granularity}).
With fifteen intermediate nodes per interval, the maturity-pair gap falls from
$5\times10^{-3}$ to $5\times10^{-6}$. The first halvings of the step divide it by $3.1$ and $3.4$,
less than second order, since $K_0$ is singular at coincident points. Refining one axis at a time
shows that each pair's gap is set by the step of its own axis: with three intermediate nodes per
interval, refining the maturity axis alone takes the maturity-pair gap from $0.65\%$ to $0.13\%$, refining the strike axis alone the
strike-pair gap from $0.54\%$ to $0.18\%$.

\subsection{The lattice of the fits}
\label{app:production_lattice}

The sparse solve makes refinement affordable, but a refined lattice would fit another model: the
steps are those of the listed contracts, and the fitted parameters are lattice values. At equal
parameters the lattice decorrelates faster than the continuum along maturity: the correlation of
the most separated maturity pair is lower by $0.63\%$ at the median of the $84$ fits, and
on every one of them ($0.01$ to $2.0\%$), the more so as the first maturity interval is wide in
correlation lengths; that interval spans $0.10$ to $0.36$ of a correlation length. Along strike
the gap is smaller, $0.22\%$ at the median on the most separated strike pair. A continuum
model would need a $\mu$ higher by $1.4\%$ at the median and by $1.9\%$ at most, and a $\nu$
higher by $1.1\%$ at the median. The conversion leaves the ordering of the fitted $\mu$ intact on
the full sample and within every window but one, where it swaps two underlyings whose $\mu$ differ
by $0.1\%$, so comparisons across underlyings hold on the lattice values.

What the step does to the shape of the fixed-axis profiles is small against the data. The
departure from flatness of the fitted model's same-strike profile is at most $5.1\times10^{-4}$ in
its even part and $7.3\times10^{-4}$ in its odd part, some $15$ and $4.0$ times below the
median of the data. The departures measured in the data are therefore not lattice effects.

\section{What a boundary condition at \texorpdfstring{$\theta=0$}{theta=0} does to the
moneyness axis}
\label{app:bc_breaks_x}

A boundary condition at $\theta=0$ would be expected to break translation invariance along the
maturity axis only; through the full radius $R$ it also makes the moneyness correlation, hence
$\nu$, depend on the maturity (Secs.~\ref{sec:field_theory}, \ref{sec:latent_lattice}). We prove
it in the continuum and quantify it at the fitted values.

\subsection{The half-space covariance is an image kernel}

Consider the same stationary problem on the half-space $z\ge0$, $y\in\mathbb{R}$,
\begin{align}
\mathcal{L}A=\eta,
\qquad
\langle\eta\eta'\rangle=\delta(t-t')\delta(z-z')\delta(y-y'),
\end{align}
closed at $z=0$ by one of the two homogeneous conditions
\begin{align}
\Bigl(\partial_z+\chi\frac{\mu}{\nu}\partial_y\Bigr)A(t,0,y)=0
\quad\text{or}\quad
A(t,0,y)=0,
\label{eq:app_bc_two}
\end{align}
respectively Neumann, in the conormal form of Sec.~\ref{sec:free_boundary}, and Dirichlet, the weakest forms a short-end condition can take. By the method of images, the stationary
equal-time covariance is then exactly
\begin{align}
\mathcal{D}_\pm\bigl((z,y),(z',y')\bigr)
&=
\mathcal{D}_\infty(z-z',\,y-y')
\notag\\
&\quad\pm
\mathcal{D}_\infty\Bigl(z+z',\,y-y'+2\chi\frac{\mu}{\nu}z'\Bigr),
\label{eq:app_image_kernel}
\end{align}
with the upper sign for Neumann and the lower for Dirichlet, and $\mathcal{D}_\infty$ the
whole-plane kernel \eqref{eq:app_fullspace_cov_bessel}: the whole-plane covariance plus its image
in the boundary, with the sign of the condition. The mirror is the reflection that keeps the
line $z=0$ and the metric of Eq.~\eqref{eq:bessel_main}, $(z,y)\mapsto(-z,y-2\chi\mu z/\nu)$,
oblique when $\chi\neq0$.

\subsection{The image term couples the two axes}

Homogeneity in $y$ survives: the right-hand side depends on $y$ and $y'$ through $y-y'$ only, so the
full-maturity-span correlation $\rho_{\rm wing}(x^*)$ of \eqref{eq:app_rho_wing} is exactly
flat and any tilt in it is a lattice artefact, as Appendix~\ref{app:curvature} assumes.

The image term, however, couples the two axes. It is the whole-plane covariance between $(z,y)$
and the mirror of the second point, at a distance $R'$ in the metric that grows with $z+z'$, so
that, by \eqref{eq:app_fullspace_cov_bessel}, it equals $\pm(\mu\nu\sqrt{1-\chi^2}/4\pi)\,f(R')$
with $f(R):=R\,K_1(R)$. On the equal-maturity slice $z=z'$ the shear cancels,
\begin{align}
R'=\sqrt{4\mu^2(1-\chi^2)z^2+\nu^2\Delta y^2},
\end{align}
and the variance at a point is $\mathcal{D}_\pm\bigl((z,y),(z,y)\bigr)=(\mu\nu\sqrt{1-\chi^2}/4\pi)[1\pm
f(2\mu\sqrt{1-\chi^2}\,z)]$. Dividing, the moneyness correlation observed at maturity $z$ is
\begin{align}
\rho_z(\Delta y)
=
\frac{f\bigl(\nu|\Delta y|\bigr)\pm f(R')}
     {1\pm f\bigl(2\mu\sqrt{1-\chi^2}\,z\bigr)},
\label{eq:app_rho_z}
\end{align}
which depends on $z$, whereas the whole-plane theory predicts $f(\nu|\Delta y|)$ at every
maturity [Eq.~\eqref{eq:app_fullspace_slice_y}]: the strike profile changes along the maturity
axis. As $z\to\infty$ the image
terms vanish and $\rho_z\to\rho_\infty$; at $z=0$ with a Neumann closure the image coincides
with the source and $\rho_0=\rho_\infty$ exactly, so the Neumann distortion vanishes at both
ends of the half-line and cannot be detected at the boundary itself.

\subsection{Size at the fitted parameters}

At the fitted S\&P~500 values $(\mu,\psi,\nu,\chi)=(5.673,0.052,0.282,0.079)$ the observed maturities $\theta=1,\dots,9$ months
occupy $z\in[0.16,0.27]$, so the first observed maturity lies only $0.88$ correlation lengths
from a closure at $\theta=0$. There, by \eqref{eq:app_rho_z}, a Dirichlet closure lowers the
correlation between two strikes nine steps apart from $0.935$ to $0.909$, and a Neumann closure
raises it to $0.948$. At $\theta=9$ the two are still $0.007$ below and $0.006$ above the
whole-plane value.

\section{Flow and snapshot increments}
\label{app:spot_vs_option_flow_snapshot}

Both increments carry part of the forward's move, $\mathcal{R}$ times
$\mathcal{S}_t\,\delta\!\ln F_t$ for the snapshot and $\mathcal{R}-1$ times for the flow
(Table~\ref{tab:ssr_14}). This appendix derives Eqs.~\eqref{eq:drift_roll_down}
and~\eqref{eq:ssr_split}, in the notation of Sec.~\ref{sec:snapshot_vs_flow}, and gives the
measurements.

\paragraph{Three parts.} With $\sigma(t,\theta,k)$ the implied volatility at date $t$, maturity
$\theta$ and forward moneyness $k$ of Eq.~\eqref{eq:iv_def}, and $(\theta^c_t,k^c_t)$ the
position of a contract $c$ at date $t$, adding and subtracting two values of the surface of the previous date
gives, exactly,
\begin{align}
\Delta^{\rm snap}\sigma
&=\sigma(t,\theta^c_t,k^c_t)-\sigma(t-\Delta t,\theta^c_t,k^c_t)
\nonumber\\
&=\Delta^{\rm flow}\sigma-\Delta^{\rm slide}\sigma-\Delta^{\rm age}\sigma,
\label{eq:app_three_parts}
\end{align}
with the flow, the slide and the age
\begin{align}
\Delta^{\rm flow}\sigma
&=\sigma(t,\theta^c_t,k^c_t)-\sigma(t-\Delta t,\theta^c_{t-\Delta t},k^c_{t-\Delta t}),
\nonumber\\
\Delta^{\rm slide}\sigma
&=\sigma(t-\Delta t,\theta^c_{t-\Delta t},k^c_t)-\sigma(t-\Delta t,\theta^c_{t-\Delta t},k^c_{t-\Delta t}),
\nonumber\\
\Delta^{\rm age}\sigma
&=\sigma(t-\Delta t,\theta^c_t,k^c_t)-\sigma(t-\Delta t,\theta^c_{t-\Delta t},k^c_t)
\nonumber\\
&\simeq-\Delta t\,\partial_\theta\sigma(t-\Delta t,\theta^c_t,k^c_t).
\label{eq:app_parts}
\end{align}
The skew $\mathcal{S}_t:=-\Delta^{\rm slide}\sigma/\delta\!\ln F_t$ is the mean slope in $\ln k$
of the previous smile between the two positions of the contract,
$\simeq\partial\sigma(t-\Delta t,\theta^c_t,k^c_t)/\partial\ln k$.

\paragraph{The skew stickiness ratio.} $\mathcal{R}$ is the slope of the regression
\begin{align}
\Delta^{\rm snap}\sigma=\mathcal{R}\,\mathcal{S}_t\,\delta\!\ln F_t+\varepsilon_t,
\qquad{\rm cov}(\varepsilon_t,\mathcal{S}_t\,\delta\!\ln F_t)=0.
\label{eq:app_ssr}
\end{align}
At a fixed expiry \citep{Bergomi-2015} the regressand is
$\Delta^{\rm snap}\sigma+\Delta^{\rm age}\sigma$, with the same slope for an age uncorrelated
with $\mathcal{S}_t\,\delta\!\ln F_t$. Since
$\Delta^{\rm flow}\sigma-\Delta^{\rm age}\sigma=\Delta^{\rm snap}\sigma+\Delta^{\rm slide}\sigma$,
Eq.~\eqref{eq:app_ssr} gives the second line of Eq.~\eqref{eq:ssr_split}, in which the age is
neglected (Sec.~\ref{sec:snapshot_vs_flow}); removing it moves the correlation matrices beyond
their bootstrap noise only on natural gas. The flow carries the smaller part of the forward's move if and
only if $|\mathcal{R}-1|<|\mathcal{R}|$, that is $\mathcal{R}>1/2$.

\paragraph{The node.} At a node of the grid Eq.~\eqref{eq:app_three_parts} is a
simplification, for $x$ is not $\ln k$ and the increments are interpolated from the listed
contracts: the snapshot increment at a node is ${\rm flow}-{\rm slide}-{\rm age}+{\rm scale}+{\rm grid}$,
with a scale part that vanishes at the money and a gridding part.

\begin{table}[t]
\caption{\label{tab:ssr_14}Skew stickiness ratio $\mathcal{R}$, Eq.~\eqref{eq:app_ssr}, and the
$R^2$ of the time-series regressions, maturity by maturity, of the snapshot and of the flow on
$\mathcal{S}_t\,\delta\!\ln F_t$, at the money, 2012--2026, medians over the nine maturities;
$\delta\!\ln F_t$ is the return of the forward of the same maturity and $\mathcal{S}_t$ the slope
in $\ln k$ of the smile at the node, $(\partial\sigma/\partial x)/\Sigma_{\rm var}$, averaged over
the five previous dates; the increments are not winsorized.}
\begin{ruledtabular}
\begin{tabular}{lccc}
 & $\mathcal{R}$ & $R^2_{\rm snap}$ & $R^2_{\rm flow}$\\
\hline
S\&P~500 & 1.35 & 0.75 & 0.18\\
e-mini & 1.32 & 0.77 & 0.14\\
SPY & 1.33 & 0.77 & 0.21\\
IWM & 1.29 & 0.71 & 0.12\\
Euro Stoxx~50 & 1.35 & 0.79 & 0.20\\
DAX & 1.31 & 0.77 & 0.15\\
\hline
EUR/USD & 1.21 & 0.20 & 0.01\\
GBP/USD & 1.01 & 0.26 & 0.00\\
JPY/USD & 1.21 & 0.19 & 0.00\\
\hline
Gold & 1.43 & 0.16 & 0.02\\
Crude oil & 1.74 & 0.46 & 0.13\\
Natural gas & 1.33 & 0.31 & 0.04\\
Corn & 1.23 & 0.23 & 0.01\\
Soybean & 1.04 & 0.20 & 0.00\\
\end{tabular}
\end{ruledtabular}
\end{table}

\begin{figure}[t]
\includegraphics[width=\columnwidth]{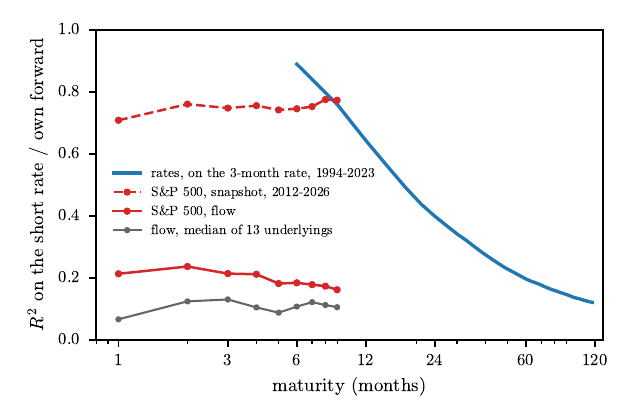}
\caption{\label{fig:spot_share}$R^2$ of the daily increments on the short rate or on the
forward, against maturity. Rates (blue): the forward rate on the three-month rate, forward curve
of \citet{LeCozBouchaud-2024a}, 1994--2023. Option surface (red): the regressions of
Table~\ref{tab:ssr_14} maturity by maturity on the S\&P~500 index, at the money, 2012--2026,
snapshot dashed and flow solid; grey, the median of the flow over the thirteen underlyings other
than natural gas.}
\end{figure}

\paragraph{Measurements.} The forward's move read through the skew explains a much smaller part
of the variance of the flow than of that of the snapshot: at the money, $R^2=0.09$
against $0.48$ on average over the thirteen underlyings other than natural gas
(Table~\ref{tab:ssr_14}), and on the S\&P~500 index at every maturity
(Fig.~\ref{fig:spot_share}). The reference model fits the correlations of the snapshot, on the same
data and lattice, as well as those of the flow. Over the same thirteen underlyings, 2012--2026,
$\Sigma$ averages $0.95\%$ on the snapshot and $1.32\%$ on the flow: it is
$1.47$ and $1.62$ times the bootstrap noise, and $0.17$ and $0.16$ times the standard deviation of the
correlations,
so that the fit explains the same $97\%$ of their variance. The forward's part makes the
parameters less universal: across the thirteen, $R_\theta$ varies by a factor of $3.3$ instead of
$1.8$, $R_x$ by $2.0$ instead of $1.5$ and $\nu$ by $2.1$ instead of $1.7$. The reason is that
the forward's part is read through the skew, and the skew is a distinctive feature of each asset
class: steep and negative on the equity indices, flatter on the other underlyings. With that part,
the asset class accounts for $91\%$ of the variance of $\ln R_\theta$ across the thirteen instead of
$47\%$, and the equity surfaces stand apart along maturity: the geometric mean of their $R_\theta$
falls from $0.63$, close to the $0.75$ of the seven other underlyings, to $0.30$.
Projecting each node's flow increment on the forward return of its maturity takes out the part
$(\mathcal{R}-1)\,\mathcal{S}_t\,\delta\!\ln F_t$ of Eq.~\eqref{eq:ssr_split} and brings the
strike structure of the flow close to that of the snapshot, with the same quality of fit. The
correlation of the one-month and nine-month contracts at the same strike, which rises towards the
call wing on the raw flow, falls there as on the snapshot, and the strike width $R_x$ goes from
$0.59$ to $0.43$, against $0.39$ on the snapshot, at the median; in a continuum refit, $\Sigma$ is
$1.52$ times the noise on the raw flow and $1.51$ on the projected flow. We keep the raw flow,
the increment of the surface itself: the projection needs a coefficient per node, estimated on
the sample.

\end{document}